\documentclass[10pt]{article}
\usepackage[utf8]{inputenc}
\usepackage{amsfonts}
\usepackage{xfrac}
\usepackage{tikz-cd}
\usepackage{amsmath}
\usepackage{amssymb}
\usepackage{amsthm}
\usepackage{stmaryrd}
\usepackage{mathrsfs}
\usepackage[inline]{enumitem}
\makeatletter
\newcommand{\citem}[1]{%
  \item[#1]\protected@edef\@currentlabel{#1}%
}
\makeatother
\usepackage[bibliography=common]{apxproof}
\usepackage{ragged2e}

\newcommand{\last}{\mathbf{last}}

\newcommand{\GLogic}{\normalfont\textsf{J}}
\newcommand{\GCLogic}{\normalfont\textsf{JC}}
\newcommand{\As}{\mathcal{A}}
\newcommand{\Bs}{\mathcal{B}}
\newcommand{\Cs}{\mathcal{C}}

\newcommand{\Pw}{\mathcal{P}}
\newcommand{\setn}{\{1,\dots,n\}}

\newcommand{\emptyseq}{\epsilon}

\newcommand{\Logick}{\mathcal{LG}^k}
\newcommand{\Guarded}{\textsf{Guarded}}
\newcommand{\id}{\textsf{id}}
\newcommand{\Sf}{\mathcal{S}}

\newcommand{\Tr}{\textsf{Tr}}
\newcommand{\GTr}{\textsf{GTr}}
\newcommand{\hw}{\textsf{hw}}
\newcommand{\shw}{\textsf{shw}}
\newcommand{\ghw}{\textsf{ghw}}

\newcommand{\apair}[2]{\langle #1,#2 \rangle}
\newcommand{\bpair}[2]{\llparenthesis #1,#2 \rrparenthesis}
\newcommand{\cvr}{\prec}
\newcommand{\psk}{\mathscr{P}_k}
\newcommand{\quo}{\mathscr Q}
\newcommand{\emb}{\mathscr M}

\newcommand{\pos}{\mathsf{pos}}

\newcommand{\HW}{\text{HW}}
\newcommand{\SHW}{\text{SHW}}
\newcommand{\HD}{\text{HD}}
\newcommand{\SHD}{\text{SHD}}

\newcommand{\Fraisse}{Fra\"{i}ss\'{e}}
\newcommand{\Lovasz}{Lov\'{a}sz}

\newcommand{\Rsig}{\mathfrak{R}(\sigma)}
\newcommand{\HGrph}{\textsf{HGrph}}
\newcommand{\Kl}{\mathcal{K}}
\newcommand{\EM}{\mathcal{EM}}
\newcommand{\kcirc}{\circ_{Kl}}

\newcommand{\GF}{\mathcal{GF}}

\newcommand{\Var}{{\normalfont\text{Var}}}
\newcommand{\free}{{\normalfont\text{free}}}

\newcommand{\gd}{{\normalfont\text{gd}}}
\newcommand{\im}{{\normalfont\text{im}}}
\newcommand{\dom}{{\normalfont\text{dom}}}

\newcommand{\T}{\mathbb{T}}
\newcommand{\LH}{\mathbb{LH}}
\newcommand{\LHS}{\sharp\mathbb{LH}}
\newcommand{\LGS}{\sharp\mathbb{LG}}
\newcommand{\LG}{\mathbb{LG}}
\newcommand{\Ck}{\mathbb{C}_k}
\newcommand{\LHk}{\mathbb{LH}^{k}}
\newcommand{\LGk}{\LG^{k}}

\newcommand{\g}{\mathfrak{g}}
\newcommand{\Gg}{\mathbb{G}^{\g}}
\newcommand{\Hg}{\mathbb{H}}
\newcommand{\Ga}{\mathbb{G}^{\mathfrak{a}}}
\newcommand{\Gl}{\mathbb{G}^{\mathfrak{l}}}

\newcommand{\Hgk}{\Hg_k}
\newcommand{\DHc}{\mathbb{DH}}
\newcommand{\DHcS}{\sharp\mathbb{DH}}
\newcommand{\DGc}{\mathbb{DG}}

\newcommand{\Pk}{\mathbb{P}_k}
\newcommand{\En}{\mathbb{E}_n}

\newcommand{\Inc}{\mathit{Inc}}

\newcommand{\DPeb}{\normalfont\text{DPeb}}
\newcommand{\BDPeb}{\normalfont\text{BDPeb}}
\newcommand{\GPeb}{\normalfont\text{GPeb}}
\newcommand{\BGPeb}{\normalfont\text{BGPeb}}

\newcommand{\BPeb}{\normalfont\text{BPeb}}
\newcommand{\GS}{\mathbf{GS}}
\newcommand{\BGS}{\mathbf{BGS}}

\newcommand{\Sgame}{\mathbf{SG}}
\newcommand{\BSgame}{\mathbf{BSG}}

\newcommand{\GC}{\normalfont\textsf{GC}}
\newcommand{\EGC}{\normalfont\textsf{EGC}} % "extended" GC

\theoremstyle{plain}
\newtheorem{theorem}{Theorem}[section]
\newtheorem{proposition}[theorem]{Proposition}
\newtheorem{lemma}[theorem]{Lemma}
\newtheorem{corollary}[theorem]{Corollary}

\theoremstyle{definition}
\newtheorem{definition}[theorem]{Definition}

\theoremstyle{remark}
\newtheorem{remark}[theorem]{Remark}

\newtheoremrep{theoremr}[theorem]{Theorem}
\newtheoremrep{propositionr}[theorem]{Proposition}

\title{Comonadic Approach to Hypertree Parameters and Loosely-Guarded Logics}
\author{Elias Percy and Nihil Shah}

\begin{document}
\maketitle
\begin{abstract}
Game comonads organise the tacit connections between tree-like decompositions, combinatorial parameters, logical equivalences, and their associated Spoiler-Duplicator games.
In work by Abramsky and Marsden, game comonads were constructed for the various guarded fragments of first-order logic.
The coalgebras for these comonads correspond to guarded tree decompositions that are ``acyclic witnesses''.
In this paper, we modify their construction to obtain comonads whose coalgebras are strong hypertree decompositions yielding a characterisation of strong hypertree width for hypergraphs and relational structures.
For the comonad over hypergraphs, we demonstrate that the coKleisli category characterises equivalences in variants of a 2-sorted bounded edge variable logic.
For the comonad over relational structures, we demonstrate that the coKleisli category characterises equivalence in a positive-existential fragment of bounded conjunct loosely-guarded logic, as well as a variant of the aforementioned 2-sorted logic for relational structures.
Applying these characterisations, we prove homomorphism-counting results relating hypertree-width with these logics. 
We then modify these constructions to obtain coalgebraic definitions of elimination forests and hypertree-depth.
Consequently, we obtain categorical characterisations of equivalence in the bounded depth fragments of these logics, and 
we obtain homomorphism-counting results relating hypertree-depth with these bounded depth fragments.
Additionally, we demonstrate that these comonads have non-arboreal Eilenberg-Moore categories of coalgebras.
\end{abstract}

\section{Introduction}
Model theory views mathematical structures through the restricted observational power of their definable properties in some logic $\GLogic$.
That is, given two mathematical structures $\As$ and $\Bs$ of the same signature, model theory is often concerned with equivalence relations of the form:
\[ \As \equiv^{\GLogic} \Bs := \forall \text{ sentences } \phi \in \GLogic, \As \vDash \phi \Leftrightarrow \Bs \vDash \phi. \]
Providing syntax-free definitions of $\equiv^{\GLogic}$ for a given logic $\GLogic$ is a central theme in both finite and unrestricted model theory.
Such characterisations provide methods for proving inexpressibility in $\GLogic$.
Typically, these $\equiv^{\GLogic}$ relations are characterised by Spoiler-Duplicator games. 
In the case of finite structures, bounding some resource in such a game corresponds to a grading on some syntactic resource of the logic captured by the game.
For instance, the Ehrenfeucht-{\Fraisse} game captures equivalence in first-order logic, and bounding the number of rounds of the game by $n$ captures fragments of first-order logic with quantifier rank at most $n$.
Another example is the $k$-pebble game introduced by Immerman in~\cite{immerman1982} where the $k$ pebble bound corresponds to capturing the $k$-variable fragment of infinitary logic.
For positive-existential fragments, these graded equivalences coincide with approximations to homomorphism, while for logics extended with counting quantifiers these yield increasingly fine approximations to isomorphism.

In a seminal paper~\cite{abramsky2017} by Abramsky, Dawar, and Wang, the pebbling comonad $\Pk$ was constructed to capture essential features of $k$-pebble games.
Morphisms in the coKleisli category of $\Pk$ correspond to Duplicator winning strategies in the one-sided $k$-pebble game, thus characterise equivalence in the positive-existential fragment of $k$-variable logic, while coKleisli isomorphisms correspond to Duplicator winning strategies in Hella's bijective $k$-pebble game, thus characterise equivalence in $k$-variable counting logic.
Strikingly, the coalgebras of $\Pk$ correspond to tree decompositions of width $< k$, hence giving a coalgebraic definition of treewidth.
In the paper~\cite{abramskyResources2018}, a comonad $\En$ was constructed for the $n$-round Ehrenfeucht-{\Fraisse} game, exhibiting similar characterisations for bounded quantifier rank variants of first-order logic.
$\En$ coalgebras correspond to forest covers of height $\leq n$, thus provide a coalgebraic definition of tree-depth.
A myriad of comonads have since been constructed capturing resource-graded equivalences for many logics relevant to theoretical computer science such as modal logic~\cite{abramskyResources2018}, logics with generalised quantifiers~\cite{oconghaile2020}, hybrid logics~\cite{abramskyHybrid}, and logics with non-branching conjunction~\cite{montacute2024}.
Each of these game comonads exhibit a common pattern of results, including: a coalgebra characterisation theorem where coalgebras capture some tree-like decomposition, a morphism power theorem capturing equivalence in the positive-existential fragment of the associated logic, and an isomorphism power theorem capturing equivalence in the counting quantifier extension of the associated logic.
In short, these game comonads organise the tacit connections between tree-like decompositions, combinatorial parameters, logical equivalences, and their corresponding Spoiler-Duplicator games.

The primary motivation of this paper is to construct game comonads whose coalgebras capture hypertree-width and hypertree-depth, and whose morphisms capture variants of loosely-guarded logic.
Most of the current work on game comonads has moved beyond finding such additional examples.
One strand of the game comonads program evolved into the study of arboreal categories~\cite{arborealHPT,Abramsky2023} which endeavours to axiomatically capture the commonalities shared between the coalgebra categories of game comonads.
Another strand involves utilising the comonadic semantics to prove properties of the logic, e.g.\ preservation theorems~\cite{abramskyHybrid,arborealHPT}, Feferman-Vaught-Mostowski theorems~\cite{jakl2023}, and homomorphism counting theorems~\cite{dawar2021}.
Thus, the secondary motivation of this paper is to use the new game comonads we construct as a way of testing the fruitfulness in applying these developments to proving results relating hypertree parameters to logic.

\textbf{Outline.} 
In Section~\ref{sec:background}, we introduce the relevant concepts and the corresponding notation. 
In Section~\ref{sec:comonad-width}, we modify the construction from~\cite{abramsky2020} to obtain comonads $\LHk$ and $\LHS^k$ over hypergraphs whose coalgebras correspond to hypertree decompositions of width $\leq k$.
Guided by these comonadic formulations, we define new Spoiler-Duplicator simulation games which correspond to (iso)morphisms in the coKleisli category and capture equivalence in two-sorted bounded edge-variable logics, answering an open problem in~\cite{scheidt2023}.
We then construct similar comonads $\LGk$ and $\LGS^k$ which capture hypertree decompositions of width $\leq k$ for relational structures.
We relate $\LGk$ and $\LHk$ via an Eilenberg-Moore law, and $\LGk$ to guarded comonads introduced in~\cite{abramsky2020} via comonad morphisms.
We demonstrate that, contrary to other game comonads, $\EM(\LGk)$ is not an arboreal category in the sense of~\cite{Abramsky2023} or~\cite{jakl2026}.

In Section~\ref{sec:comonad-depth}, we construct comonads $\DHc_d$ and $\DHcS_d$ whose coalgebras correspond to (strict) elimination forests of height $\leq d$.  
We follow the usual script in proving that coKleisli categories of these comonads capture equivalence in the bounded depth variants of two-sorted edge variable logic. 
As a corollary, we discover a novel homomorphism counting result relating a two-sorted edge-variable logic with hypertree-depth extending a result of~\cite{scheidt2024} on strict hypertree-depth.

%\textbf{Related work} For this paper, we extend work by Abramsky and Marsden~\cite{abramsky2020} which constructed a Spoiler-Duplicator game comonad capturing equivalence in the guarded fragment of first-order logic.
%The guarded fragment of first-order logic consists of the sentences where each quantifier is guarded by either atomic formulas (called the atom-guarded fragment) or conjunctions of atomic formulas (called the loosely-guarded fragment).
%The corresponding decomposition captured by the coalgebras of these guarded comonads are guarded tree decompositions, i.e.\ tree decompositions where the bags consist of only guarded subsets.
%These decompositions provide a coalgebraic witness to acyclicity of the structure.
%The primary motivation of our paper was to find comonad whose coalgebras correspond to hypertree decompositions.
%Whereas guarded tree decompositions witness acyclicity, hypertree decompositions measure its degree.
%Thus, such a comonad would provide a coalgebraic definition of hypertree-width.

\section{Preliminaries}
\label{sec:background}
Given a set $A$, we denote the set of finite sequences of its elements by $A^{*}$, non-empty finite sequences by $A^{+}$, and sequences of length $\leq k$ by $A^{\leq k}$. We write sequence as lists, e.g. $[a_1,\dots,a_n]$, with $\emptyseq$ being the empty sequence. We write $|s| = n$ for the length of sequence $s = [a_1,\dots,a_n]$. Given $s,t \in A^{*}$, we denote the concatenation of $s$ followed by $t$ by $st$. If $s$ is such that there exists a (possibly empty) sequence $s'$ where $ss' = t$, then we write $s \sqsubseteq t$. Observe $\sqsubseteq$ defines a relation on sequences and tree-orders $A^{*}$ and $A^{+}$. In particular, $(A^{*},\sqsubseteq)$ is a tree and $(A^{+},\sqsubseteq)$ is a forest. We use standard set notation for functions and partial functions. Given a partial function $f$, we write $f[a/x]$ for the function $f\backslash\{(x,f(x))\}\cup\{(x,a)\}$ if $x\in\dom(f)$, or $f\cup\{(x,a)\}$ if $x\not\in\dom(f)$. For two sets $A$ and $B$, we write $A\Delta B$ for their symmetric difference, i.e. $(A\cup B)\backslash(A\cap B)$.

\subsection{Category theory}
\sloppy We assume familiarity with the standard category-theoretic notions of category, functor and natural transformation.
Given a \mbox{category $\mathfrak{C}$}, we denote its class of objects by $\mathfrak{C}_0$ and its class of morphisms by $\mathfrak{C}_1$.
We define the notion of a relative comonad, the dual of the \emph{relative monad} introduced in \cite{altenkirch2014}, which weakens the endofunctor requirement of the standard comonad.
We use the notation $X \rightarrow_{\mathfrak{C}} Y$ and $X \cong_{\mathfrak{C}} Y$ to denote existence of a morphism and isomorphism, respectively between objects $X,Y \in \mathfrak{C}_0$ (we may suppress the the category $\mathfrak{C}$ is clear from context).
Given a functor $J\colon\mathfrak{J} \rightarrow \mathfrak{C}$, a \textit{relative comonad on $J$} is a triple $(\mathbb{T},\varepsilon,(\cdot)^{*})$, where $\T\colon \mathfrak{J}_0 \rightarrow \mathfrak{C}_0$ is an object mapping, $\varepsilon_{X}\colon \T X \rightarrow J X \in \mathfrak{C}_1$ is defined for every object $X \in \mathfrak{J}_0$ and $f^{*}\colon\T X \rightarrow \T Y \in \mathfrak{C}_1$ is a coextension map, for each $f:\T X \rightarrow J Y \in \mathfrak{C}_1$, satisfying the following equations:
\[ \varepsilon_{X}^* = \id_{\T X}; \qquad \varepsilon \circ f^* = f; \qquad (g \circ f^*)^* = g^* \circ f^* . \]
These equations allow us to extend the object mapping $\T$ to a functor, where $\T f = (Jf \circ \varepsilon_{X})^{*}$ for $f\colon X \rightarrow Y$.
Every relative comonad $(\T,\varepsilon,(\cdot)^{*})$ over $J\colon\mathfrak{J} \rightarrow \mathfrak{C}$ has an associated \textit{coKleisli category} $\Kl(\T)$ - the objects are those of $\mathfrak{J}$, morphisms in $\Kl(\T)_{1}$ are those of type $f:\T X \rightarrow J Y$ in $\mathfrak{C}$, the composition $g \kcirc f\colon\T X \rightarrow J Z$ of two morphisms $f\colon \T X \rightarrow J Y$ and $g\colon \T Y \rightarrow J Z$ is given by $\T X \xrightarrow{f^{*}} \T Y \xrightarrow{g} J Z$, and identity morphisms are given by the counit $\varepsilon_{X}\colon \T X \rightarrow J X$.

The ordinary notion of a \textit{comonad in coKleisli form} \cite{manes1976} and the corresponding coKleisli category can be recovered when $\mathfrak{J} = \mathfrak{C}$ and $J = \textsf{id}_{\mathfrak{C}}$.
Observe that given a comonad $(\T:\mathfrak{C} \rightarrow \mathfrak{C},\varepsilon,(\cdot)^{*})$ and a functor $J\colon \mathfrak{J} \rightarrow \mathfrak{C}$, the functor $\T^{J} = \T \circ J$ can be made into a relative comonad $(\T^{J},\varepsilon',(\cdot)')$ on $J$, where $\varepsilon'_{X} = \varepsilon_{J X}$ and the coextension mapping $()^{'}$ is defined for $f\colon \T^{J} X \rightarrow J Y$ to be the same as $f^{*}$, i.e.\ $f^{'} = f^{*}\colon \T^{J} \rightarrow \T^{J} Y$. 
Given an ordinary comonad in coKleisli form, we can define a comultiplication morphism $\delta_{X}\colon\T X \rightarrow \T \T X$, where $\delta_{X} = (\textsf{id}_{\T X})^{*}$, satisfying the equations:
\[ \T \delta_{X} \circ \delta_{X} = \delta_{\T X} \circ \delta_{X}; \qquad \T \varepsilon_{X} \circ \delta_{X} = \varepsilon_{\T X} \circ \delta_{X} = \id_{\T X}. \]
The triple $(\T\colon\mathfrak{C} \rightarrow \mathfrak{C},\varepsilon,\delta)$, where $\T$ is a functor, and $\varepsilon$, $\delta$ are natural transformations is a \textit{comonad in standard form}.
Its coKleisli form can be recovered by defining the coextension $(\cdot)^{*}$ as $f^{*} = \T f \circ \delta$.

Given a comonad $(\T\colon \mathfrak{C} \rightarrow \mathfrak{C},\varepsilon,\delta)$, a \textit{coalgebra} over $\T$ is defined as a pair $(A,\alpha \colon A \rightarrow \T A)$, where $A \in \mathfrak{C}_0$ and $\alpha \in \mathfrak{C}_1$, satisfying the following equations:
\[ \delta_{A} \circ \alpha = \T \alpha \circ \alpha; \qquad \varepsilon_{A} \circ \alpha = \id_{A}.  \]
The \textit{Eilenberg-Moore category} (of coalgebras), for a comonad $\T\colon\mathfrak{C} \rightarrow \mathfrak{C}$, denoted by $\EM(\T)$, has objects 
    which are coalgebras $(A,\alpha\colon A \rightarrow \T A)$, morphisms $h\colon (A,\alpha) \rightarrow (B,\beta) \in \EM(\T)_1$ which are given by morphisms $h\colon A \rightarrow B \in \mathfrak{C}$ such that $\T h \circ \alpha = \beta \circ h$, and identity and composition are defined as in $\mathfrak{C}$.
    
\subsection{Finite model theory and hypergraphs}
We will work with a fixed signature $\sigma$ of relation symbols $R$, each with a positive integer identity $m = \rho(R)$.
A \textit{$\sigma$-structure} $\As$ is specified by a universe of elements $A$ and interpretations $R^{\As} \subseteq A^{m}$ of each $m$-ary relation $R \in \sigma$.
A \textit{$\sigma$-morphism} $h\colon \As \rightarrow \Bs$ from $\As$ to $\Bs$ is a function $h\colon A \rightarrow B$ such that $R^{\As}(a_1,\dots,a_m) \Rightarrow R^{\Bs}(h(a_1),\dots,h(a_n))$ for every $m$-ary relation $R \in \sigma$.
For a $m$-tuple $\vec{a} \in A^{m}$, the \textit{support of $\vec{a}$}, denoted $[\vec{a}]$, is the set of elements occurring in $\vec{a}$.
For a $\sigma$-structure $\As$, let $\Guarded(\As) := \{[\vec{a}] \mid \vec{a} \in R^{\As} \text{ for some $R \in \sigma$}\}$ denote the set of guarded sets of $\As$.
We denote the category of $\sigma$-structures with $\sigma$-morphisms as $\Rsig$.
A \textit{hypergraph} $H = (V,E)$ is a set of vertices $V$ equipped with a set of subsets $E \subseteq \Pw(V)$ called \textit{hyperedges}.
We only consider hypergraphs $H$ with no isolated vertices, i.e. for every $v \in V$, there exists a hyperedge $e \in E$ such that $v \in e$.
A \textit{hypergraph homomorphism} $f\colon H \rightarrow H'$ from $H = (V,E)$ to $H' = (V',E')$ is a function $f:V \rightarrow V'$ such that $e \in E \Rightarrow f(e) \in E'$.
We denote the category of hypergraphs (with no isolated vertices) and hypergraph homomorphisms $\HGrph$.
For every $\sigma$-structure $\As$, we can map to the Gaifman Hypergraph $H(\As) = (\As,\Guarded(\As) \cup \{a \mid a \in A\})$.
It is evident from the definitions of $\sigma$-homomorphism and hypergraph morphism, that the object mapping $H$ extends to a functor $H\colon \Rsig \rightarrow \HGrph$.

\subsection{Bounded edge-variable logics}\label{sec:bounded-edge-variable-logics}

We use variants of the hypergraph logic $\GC^k$ from \cite{scheidt2023}, including versions for relational structures. See, e.g., \cite[Definition 5.1]{scheidt2024} for a complete definition. 
The logic involves two sorts of variables, $\text{Var}_x=\{x_1,x_2,\dots\}$ for addressing vertices of a hypergraph, and $\text{Var}_e=\{e_1,\dots,e_k\}$ for addressing hyperedges. 
The atomic formulas are $x_i=x_j$, $e_i=e_j$, and $E(e_j,x_i)$. There are the usual boolean connectives, as well as negation and counting quantification of variables of both sorts, which is only permitted in the following way: let $\chi\equiv E(e_{j_1},x_{i_1})\land\dots\land E(e_{j_m},x_{i_m})\land\psi$ with $\psi\in\GC^k$, such that $\{x_{i_1},\dots,x_{i_m}\}\supseteq\free_x(\psi)$. Then, $\exists^{\ge m}\vec{x}\,\chi$ and $\exists^{\ge m}\vec{e}\,\chi$ are formulas of $\GC^k$, for every $\vec{x}$ with $[\vec{x}]\subseteq\free_x(\chi)$, and any $\vec{e}$. We define the guard depth $\text{gd}(\phi)$ of a formula $\phi\in\GC^k$ inductively as follows. \begin{itemize}
    \item If $\phi$ is atomic, then $\gd(\phi)=0$.
    \item If $\phi\equiv\psi\land\psi'$ or $\phi\equiv\psi\lor\psi'$, then $\gd(\phi)=\max\{\gd(\psi),\gd(\psi')\}$.
    \item If $\phi\equiv\exists^{\ge m}\vec{x}\,\psi$, then $\gd(\phi)=\gd(\psi)$.
    \item If $\phi\equiv\exists^{\ge m}\vec{e}\,\psi$, then $\gd(\phi)=n+\gd(\psi)$ where $\textbf{e}=e_1e_2 \dots e_n$.
\end{itemize}
We write $\GC^k_d$ for the set of $\GC^k$ formulas of guard depth $\le d$, and $\GC_d$ for $\GC^d_d$.

Given interpretations $\alpha_x\colon\Var_x\rightharpoonup V$ and $\alpha_e\colon\Var_e\rightharpoonup E$, %\text{Rel}(\As)$,
and hypergraph $H=(V,E)$, we define the satisfaction relation $(\As,\alpha_e,\alpha_x)\models\phi$ in the usual inductive way. For the atomic formulas $E(e_j,x_i)$ with $x_i\in\dom(\alpha_x)$ and $e_j\in\dom(\alpha_e)$, we have $(\As,\alpha_e,\alpha_x)\models E(e_j,x_i)$ iff $\alpha_x(x_i)\in\alpha_e(e_j)$. To extend the semantics for $\sigma$-structures $\As$, we interpret the variables from $\Var_x$ as elements of the universe of $\As$, and the variables from $\Var_e$ are interpreted in $\Guarded(\As)$.

We discuss variations of $\GC^k_d $ as we encounter them, including `Extended $\GC^k_d$' $\EGC^k_d$ (Definition \ref{def:EGC}), and for any relational signature $\sigma$, $\sigma\GC^k_d$ (Definition \ref{def:sigmaGC}) and $\sharp\sigma\GC^k_d$ (Definition \ref{def:strict-sigmaGC}). 
For any of these logics $L$, we write $\exists^+L$ for the positive-existential fragment which does not have counting quantifiers, and $\exists^+_e\pos_xL$ for the extension of $\exists^+L$ with guarded universal quantification on first-order (vertex) variables, but only guarded existential quantification for edge-variables.

% [also remark that in \cite{scheidt2023} they talk about quantifying tuples of variables rather than individuals, but that this is equivalent to just single variables at a time and we do the latter for simplicity]

\subsection{Spoiler-Duplicator game comonads}\label{sec:sd-game-comonads}
The larger research program to which this paper is contributing associates to an indexed family of comonads $\Ck$ a resource-graded logic $\GLogic_k$ and tree-like decomposition with parameter $\leq k$.
While Spoiler-Duplicator game comonads have no general definition, each exhibit essentially the same pattern of results: a coalgebra characterisation theorem, morphism power theorem, and isomorphism power theorem.
We will now summarise the general form of these results by stating them as protoypical theorems parametric in the choice of comonad (as in the way completeness and soundness theorems are prototypical theorems parameteric in the choice of logic).
There are other prototypical theorems associated to game comonads, see e.g.\ \cite{comonadsSurvey} for details, but these will be the only ones we will discuss. 

A natural inquiry regarding any comonad $\T$ is to obtain a concrete understanding the category of coalgebras $\EM(\T)$.
For a game comonad $\Ck$, the coalgebras usually correspond to some tree-like decomposition or forest cover.
\begin{theorem}[Coalgebra characterisation theorem]
TFAE:
\begin{itemize}
    \item $\As$ has tree-like decomposition of parameter $\leq k$
    \item There exists a coalgebra $\As \rightarrow \Ck \As$
\end{itemize}
\end{theorem}
In the case of the pebbling comonad $\Pk$, the coalgebras $\As \rightarrow \Pk\As$ are in bijective correspondence with $k$-pebble forest covers $\As$, a normal form for tree decompositions for $\As$ of width $< k$~\cite[Theorem 6]{abramsky2017},~\cite{abramskyResources2018}.
Similarly, for the Ehrenfeucht-{\Fraisse} comonad $\En$, the coalgebras $\As \rightarrow \En\As$ are in bijective correspondence with forest covers of height $\leq n$.
For every game comonad $\Ck$, we define the $\mathbb{C}$-coalgebra number of $\As$, denoted $\kappa^{\mathbb{C}}(\As)$ to be the least $k$ such that there exists a coalgebra $\As \rightarrow \Ck \As$.
Thus, given the coalgebraic definitions yielded by $\Pk$ and $\En$, $\kappa^{\mathbb{P}}(\As)$ is the treewidth of $\As$ and $\kappa^{\mathbb{E}}(\As)$ is the tree-depth of $\As$.

For the game comonad $\Ck$, we have an associated logic $\GLogic_k$ graded by some syntactic resource $k$ (e.g.\ number of variables, quantifier rank) and corresponding Spoiler-Duplicator game capturing equivalence in $\GLogic_k$.
The morphisms in the coKleisli category $\Kl(\Ck)$ characterise Duplicator winning strategies in a one-sided simulation variant of the game $\Sgame_k$, thus provide a proof that the structures satisfy the relation $\Rrightarrow^{\exists^{+}\GCLogic_k}$.
The isomorphisms in the coKleisli category $\Kl(\Ck)$ characterise Duplicator winning strategies in a bijective variant of the game $\BSgame_k$ and thus provide a proof that the structures are $\equiv^{\GCLogic_k}$-equivalent, i.e.\ satisfy the same sentences in the logic $\GLogic_k$ extended with some counting quantifiers.
\begin{justify}
\begin{minipage}{0.48\textwidth}
\begin{theorem}[Morphism power]
\label{protothm:morphism}\, 
 For all $\sigma$-structures $\As$ and $\Bs$, \\TFAE: 
\begin{enumerate}[label=(\arabic*)]
\item \label{item:morphism-proto-arrow} $\Ck(\As) \rightarrow \Bs$
\item \label{item:morphism-proto-game} Duplicator wins $\Sgame_k(\As,\Bs)$.
\item \label{item:morphism-proto-logic} $\As \Rrightarrow^{\exists^{+}\GCLogic_k} \Bs$
\item \label{item:morphism-proto-hom} For every $\Cs$ with $\kappa^{\mathbb{C}}(\Cs) \leq k$, $\hom(\Cs,\As) \rightarrow \hom(\Cs,\Bs)$
\end{enumerate}
\end{theorem}
\end{minipage}
\begin{minipage}{0.49\textwidth}
\begin{theorem}[Isomorphism power]
\label{protothm:isomorphism}
 For all finite $\sigma$-structures $\As$ and $\Bs$, TFAE: 
 \begin{enumerate}[label=(\arabic*)]
    \item \label{item:iso-proto-arrow}  $\As \cong_{\Kl(\Ck)} \Bs$
    \item \label{item:iso-proto-game} Duplicator wins $\BSgame_k(\As,\Bs)$
    \item \label{item:iso-proto-logic} $\As \equiv^{\GCLogic_k} \Bs$
    \item \label{item:iso-proto-hom} For all $\Cs$ where $\kappa^{\mathbb{C}}(\Cs) \leq k$, $|\hom(\Cs,\As)| = |\hom(\Cs,\Bs)|$
 \end{enumerate}
\end{theorem}
\end{minipage}
\end{justify}
For the pebbling comonad $\Pk$, a coKleisli morphism $\Pk(\As) \rightarrow \Bs$ characterises $\As \Rrightarrow^{\exists^+\text{FO}^k} \Bs$ where $\exists^+ \text{FO}^k$ is postive-existential $k$-variable logic. A coKleisli isomorphism $\As \cong_{\Kl(\Pk)} \Bs$ corresponds to a winning strategy in Hella's bijective $k$-pebble game, thus proves $\As \equiv^{C^k} \Bs$ where $C^k$ is $k$-variable counting logic.

The equivalence of items~\ref{item:morphism-proto-arrow} and~\ref{item:morphism-proto-hom} in the morphism power theorem is an actual theorem that holds for all indexed families of comonads.
This theorem, which really amounts to abstract observation, is \cite[Proposition 7.1]{abramskyResourcesExtended}.
The equivalence between items~\ref{item:iso-proto-arrow} and~\ref{item:iso-proto-hom} in the isomorphism theorem holds for any indexed family of comonads satisfying some axioms.
This theorem, up to some technical details, is \cite[Theorem 16]{dawar2021} which is a categorical generalisation of {\Lovasz}'s celebrated homomorphism counting result applied to game comonads.

%Item~\ref{item:morphism-proto-hom} of the morphism power theorem~\ref{protothm:morphism}, might seem trivial, as every function whose codomain is non-empty always exists.
%However, by contraposition, we see that the non-existence of coKleisli morphism is in fact witnessed by a structure $\Cs$ bounded by the parameter $k$.
%This structure $\Cs$ is the Chandra-Merlin database (equipped with a decomposition) for a separating sentence demonstrating that $\As \not\Rrightarrow^{\exists^+ \GCLogic} \Bs$.
%Another way to interpret item~\ref{item:morphism-proto-hom} is as a one-side non-bijective version of a homomorphism-counting result, i.e.\ item~\ref{item:iso-proto-hom} of the isomorphism power theorem.
To reduce the notational burden in presenting these homomorphism existence/counting results, given a class $\text{W}_k$ of hypergraphs or structures indexed by parameter $k$, we write $A \rightarrow_{\text{W}_k} B$ to denote $\forall C \in \text{W}_k, \hom(C,A) \rightarrow \hom(C,B)$ and $A \cong_{\text{W}_k} B$ to denote $\forall C \in \text{W}_k$, $|\hom(C,A)| = |\hom(C,B)|$.

\section{Comonads for hypertree-width}\label{sec:comonad-width}
We now define the comonad $\LHk$ over the category of hypergraphs $\HGrph$.
This construction mirrors that of the guarded comonad over hypergraphs $\Hgk$ given in \cite[Section 6]{abramsky2020}, but with the crucial move from hyperedges to \textbf{sets} of hyperedges.
We begin with the ungraded comonad $\LH$.
Given a hypergraph $H = (V,E)$, we construct the set $\Tr(H)$ of \textit{simulation traces}:
\[ \Tr(H) := \{\apair{[\Sf_1,\dots,\Sf_n]}{v} \mid \Sf_i \subseteq E, \Sf_i \not= \varnothing, v \in \cup \Sf_n \subseteq V\} \]
We quotient $\Tr(V)$ by an equivalence relation: $\apair{p}{a} \sim \apair{q}{a'}$ iff
\begin{enumerate*}[label=($\sim$\arabic*)]
\item $a = a'$ \label{cond:sim1},
\item the greatest common prefix of $p$ and $q$, denoted $p \sqcap q$ is non-empty, and\label{cond:sim2}
\item for every family of subsets $\Sf_i$ in the unique path connecting $\textsf{last}(p)$ to $\textsf{last}(q)$, $a \in \cup \Sf_i$. \label{cond:sim3}
\end{enumerate*}
We denote the equivalence class containing the pair $\apair{p}{v}$ by $\bpair{p}{v}$. We can then obtain the \textit{$\LH$-cover hypergraph} $\LH H = (\sfrac{\Tr(V)}{\sim},\LH E)$ 
\begin{equation}
\label{eq:lh-hyperedge}
\LH E = \{\{\bpair{p}{a} \mid a \in h\} \mid \text{for some } p = [\Sf_1,\dots,\Sf_n], a \in h \subseteq \cup \Sf_n \} 
\end{equation}
For the counit, we define the map $\varepsilon_{H} \colon \LH(H) \rightarrow H$ by $\varepsilon_{H}(\bpair{p}{v}) = v$.
% \begin{toappendix}
% \begin{proposition}
% $\varepsilon_{H}$ is a well-defined hypergraph homomorphism.
% \end{proposition}
% \end{toappendix}
Given a homomorphism $f\colon \LH(H) \rightarrow H'$, we define its \textit{Kleisli coextension} $f^{*}\colon \LH(H) \rightarrow \LH(H')$. Suppose $p = [\Sf_1,\dots,\Sf_n]$, then
\begin{align*}
f^{*}(\bpair{p}{v}) &= \bpair{q}{f(\bpair{p}{v})} \text{ where} \\
q &= [\Sf'_1,\dots,\Sf'_n] \text{ where} \\
\Sf'_i &= \{ \{f(\bpair{[\Sf_1,\dots,\Sf_i]}{v_i}) \mid v_i \in e_i\} \mid e_i \in \Sf_i \}
\end{align*}

For each $k > 0$, we obtain the resource-bounded comonads $\LHk$ by restricting to sets of hyperedges of size $k$, i.e., $|\Sf| \leq k$, when forming the vertices of $\LHk(H)$.
The definition of counit and coextension for $\LH$ clearly restricts to $\LHk$. 

\begin{theorem}
$(\LHk,\varepsilon,(\cdot)^{*})$ is a comonad in coKleisli form.
\end{theorem}
\begin{proof}
It's easy to check that the definitions of the counits and coKleisli extensions give well-defined hypergraph homomorphisms. Next, we need to argue that the following equations hold for any homomorphisms $f,g \in \HGrph$ of type $\LH^k(H) \rightarrow H'$:
    \[ \varepsilon_{H}^{*} = \id_{\LH(H)}, \qquad \varepsilon \circ f^{*} = f, \qquad (g \circ f^{*})^{*} = g^{*}\circ f^{*} , \]
    and similarly for $\sharp\LH^kH$. This is also easy to check.
\end{proof}
% \begin{toappendix}
Using the standard facts about comonads \cite{manes1976}, we can define a functorial action on hypergraph morphisms $g:H \rightarrow H'$ as $\LH g := (g \circ \varepsilon_{H})^{*}$ and a comultiplication $\delta_{H}:\LH(H) \rightarrow \LH^{2}(H)$ as $\delta_{H} = (\id_{\LH(H)})^{*}$. Explicitly, for $p = [\Sf_1,\dots,\Sf_n]$
\begin{align*}
\delta_{H}(\bpair{p}{v}) &= \bpair{\hat{p}}{\bpair{p}{v}} \text{ where} \\
\hat{p} &= [\hat{\Sf_1},\dots,\hat{\Sf_n}] \text{ where} \\
\hat{\Sf_i} &= \{ \{\bpair{[\Sf_1,\dots,\Sf_i]}{v_i} \mid v_i \in e_i\} \mid e_i \in \Sf_i\}
\end{align*}
% \end{toappendix}

This is akin to the resource grading of $\Hg$ to obtain the comonads $\Hgk$ from~\cite[Section 6]{abramsky2020}. %; the key shift from hyperedges to sets of hyperedges means that the cardinality restriction on the non-empty sets expresses the width not of a guarded tree decomposition but of a hypertree decomposition. %, i.e.\ cardinality restriction on the non-empty sets in the sequences forming the universe.
However, the $\Sf$ are not hyperedges, but sets of hyperedges.
This key change means the cardinality bound $\leq k$ does not express the width of a guarded tree decomposition as in~\cite{abramsky2020}, but the width of a hypertree decomposition. 

\begin{remark}
We may also grade $\LH^k$ further to obtain comonads $\LH^k_d$ for each $d>0$, where the lists appearing in the simulation traces when forming the vertices of $\LH^k_d(H)$ are at most $d$ in length. This is necessary for showing that \Lovasz-type meta-theorem \cite[Theorem 16]{dawar2021} is satisfied by $\LH^k$, since the object map of $\LH^k_d$ sends finite structures to finite structures. 
All other comonads introduced in this paper may also be graded in this way. 
\end{remark}

\subsection{Coalgebra characterisation theorem}\label{sec:LH-coalgebra-characterisation}
% \begin{toappendix}
%     \subsection{Proofs for section \ref{sec:LH-coalgebra-characterisation}}
% \end{toappendix}
In this section, we show that coalgebras over $\LHk$ correspond to strong hypertree decompositions of width $\leq k$ partially fulfilling the paper's original motivation. 
\begin{definition}
\label{def:hypertree-decomp}
Given a hypergraph $H = (V,E)$ a \textit{generalised hypertree decomposition of $H$} is a $4$-tuple $(T,\leq,\chi,\lambda)$ where $(T,\leq)$ is a rooted tree, $\chi\colon T \rightarrow \Pw(V)$ is a vertex-labelling function, and $\lambda \colon T \rightarrow \Pw(E)$ is hyperedge-labelling function satisfying the following conditions:
\begin{enumerate}[label=(HD\arabic*)]
\item For every hyperedge $h \in E$, there exists a node $x \in T$ such that $h \subseteq \chi(x)$, $x$ \textit{covers} $h$. \label{hd1}
\item For each $v \in V$, the set $\{x \in T \mid v \in \chi(x)\}$ induces a connected subtree of $T$. \label{hd2}
\item For each $x \in T$, $\cup \lambda(x) \supseteq \chi(x)$. \label{hd3} 
\end{enumerate}
where $T_{x}$ is the connected subtree of $T$ rooted at $x \in T$.
The \textit{width} of a generalised hypertree decomposition ${(T,\leq,\chi,\lambda)}$ is $\max_{x \in T} |\lambda(x)|$.
\end{definition}

As is standard for these graph parameters, we minimize over all decompositions to obtain our definition of hypertree width.
\begin{definition}
The \textit{generalised hypertree width of a hypergraph $H$}, denoted $\ghw(H)$, is the minimal width of generalised hypertree decompositions of $H$.
\end{definition}

From conditions~\ref{hd1}-\ref{hd2} of Definition~\ref{def:hypertree-decomp}, it is evident that a generalised hypertree decomposition is in fact a tree decomposition with an additional labelling function for the hyperedges covered by node.
The third condition~\ref{hd3} relates the hyperedge labels $\lambda$ with the vertex labels $\chi$.
There are a few options for relating the these two different labels on a node. 
Each option yields a different notion of decomposition which has been mentioned in the previous literature.
In particular, if we strengthen the subset relation in \ref{hd3} to equality, i.e.\ 
\begin{enumerate}
    \citem{(HD3*)} \label{hd3*} For each $x \in T$, $\cup \lambda(x) = \chi(x)$, 
\end{enumerate}
then we obtain a notion of \textit{strong hypertree decomposition} and \textit{strong hypertree width $\shw(H)$ of a hypergraph $H$}.
Alternatively, we could add the condition 
\begin{enumerate}
    \citem{(HD4)} \label{hd4} For each $x \in T$, $\cup \lambda(x) \cap \chi(T_x) \subseteq \chi(x)$ \label{hd4}
\end{enumerate}
to Definition~\ref{def:hypertree-decomp} and obtain the ordinary notion of \textit{hypertree decomposition} and \textit{hypertree width $\hw(H)$ of a hypergraph $H$}.
Hypergraphs of generalised hypertree width $1$ are exactly the acyclic hypergraphs, which equivalently are those hypergraphs that can be reduced to the empty hypergraph via the GYO algorithm \cite{graham1980,yu1979}.
We can now prove the coalgebra characterisation theorem for the comonad $\LH^k$.

\begin{theorem}%[Coalgebra Characterisation Theorem for $\LHk$]
\label{thm:lhk-coalgebra}
If $H$ is a hypergraph $H = (V,E)$ such that every vertex is in some hyperedge, then the following are equivalent:
\begin{enumerate}[label=(\arabic*)]
\item \label{item:lhk-coalgebra-decomp} $H$ has a strong hypertree decomposition of width $\leq k$
\item \label{item:lnk-coalgebra-object} There exists a coalgebra $\alpha\colon H \rightarrow \LHk H$
\end{enumerate}
\end{theorem}
\begin{proof}
$\ref{item:lhk-coalgebra-decomp} \Rightarrow \ref{item:lnk-coalgebra-object}$. Suppose $(T,\leq,\lambda,\chi)$ is a strong hypertree decomposition of width $\leq k$ for $H$.
We will let $x \cvr x'$ denote that $x'$ is an immediate child of $x$ in the tree-order $\leq$. We define a map $\alpha\colon V \rightarrow \LHk V$.
Suppose $v \in V$, by the assumption that every vertex is in some hyperedge and \ref{hd1}, there exists an $x \in T$ such that $v \in \chi(x)$. Let $x_1 \cvr \dots \cvr x_n$ be the unique path from $x_1 = r$ (the root of $T$) to $x_n = x$.
Define $p_{x} = [\lambda(x_1),\dots,\lambda(x_n)]$. By \ref{hd3}, we have that $v$ is in some hyperedge of $\lambda(x_n) = \lambda(x)$, so $\bpair{p_x}{v} \in \LHk V$. Define $\alpha(v) = \bpair{p_x}{v}$.

To verify $\alpha$ is well-defined, suppose $\alpha(v) = \bpair{p_x}{v} = \bpair{p_y}{v}$. It follows from the construction of $\alpha$, that $v \in \chi(x)$ and $v \in \chi(y)$. By \ref{hd2}, all of the nodes containing $v$ as a vertex-label form a connected subtree $S$ of $T$. Hence, $x$ and $y$ have a common ancestor $z \in S$. By construction, $p_z = p_x \sqcap p_y$. Moreover, by the definition of $S$, for every $w$ in the path connecting $x$ to $y$ via $z$, $v \in \chi(w)$. In particular, for every such $w$, $v \in \bigcup \lambda(w)$ by \ref{hd3}. Therefore, by the definition of the equivalence relation $\sim$ defining $\LHk V$, $\apair{p_x}{v} \sim \apair{p_y}{v}$, so $\bpair{p_x}{v} = \bpair{p_y}{v}$, and $\alpha$ is well-defined.

To verify $\alpha$ is a hypergraph morphism, suppose $h = \{v_1,\dots,v_n\} \in E$, then by \ref{hd1}, there exists an $x \in T$ such that $h \subseteq \chi(x)$. Hence, from the definition of $\alpha$, $\alpha(h) = \{\bpair{p_x}{v_1},\dots,\bpair{p_x}{v_n}\} \in \LHk E$.

To verify $\alpha$ satisfies the coalgebra-counit axiom, we see that $\varepsilon_H \circ \alpha(v) = \varepsilon_H(\bpair{p_x}{v}) = v = \id_{H}(v)$

To verify $\alpha$ satisfies the coalgebra-comultiplication axiom, suppose $\alpha(v) = \bpair{[\lambda(x_1),\dots,\lambda(x_n)]}{v}$. 
We must show that for every $v_i \in \cup \lambda(x_i)$, $\alpha(v_i) = \bpair{[\lambda(x_1),\dots,\lambda(x_i)]}{v_i}$. 
Suppose $v_i \in \cup \lambda(x_i)$, by \ref{hd3*}, $v_i \in \chi(x_i)$.
For every $i \in \setn$, the path $r = x_1 \cvr \dots \cvr x_i$ is unique.
By construction of $\alpha$, we have that for all $v_i \in \chi(x_i)$, $\alpha(v_i) = \bpair{[\lambda(x_1),\dots,\lambda(x_i)]}{v_i}$.

$\ref{item:lhk-coalgebra-decomp} \Leftarrow \ref{item:lnk-coalgebra-object}$ 
Conversely, we observe that the sequences $p$ appearing in representatives of the equivalence class $\bpair{p}{v} \in \LHk H$ are tree ordered by the prefix order on sequences.
Let $\alpha^{\dagger}(v)$ denote the least element $q$ in the prefix order on sequences $p$ which appear in the representatives of $\alpha(v) = \bpair{p}{v}$. 
Let $\alpha^+(v)$ be the last element in the sequence $\alpha^{\dagger}(v)$.
The notation $\alpha^{+}(v)$ can be seen as defining a map $\alpha^{+}\colon V \rightarrow \Pw_k(E)$.
The set $T$ has nodes in bijection $b\colon T \rightarrow \im(\alpha^+)$ with the image of $\alpha^{+}$.
We define the order $\leq$, such that for all $t,t' \in T$, $\bot < t$ and $t \leq t'$ iff there exists $u,v,p,q$ such that $\alpha^{+}(u) = b(t), \alpha^{+}(v) = b(t'), \alpha(u) = \bpair{p}{u},\alpha(v) = \bpair{q}{v}$, and $\alpha^{\dagger}(u) \sqsubseteq \alpha^{\dagger}(v)$.
The relation $\leq$ is tree order by the definition of $\Tr(H)$ and $\alpha$ satisfying the comultiplication axiom of coalgebras.
The hyperedge labelling function $\lambda\colon  T \cup \{\bot\} \rightarrow \Pw_k(E)$ is the extension of the bijection $b$ so that $\lambda(t) = b(t) \in \im(\alpha^{+}) \subseteq \Pw_k(E)$ and $\lambda(\bot) = \varnothing$.
The vertex labelling function $\chi\colon T \cup \{\bot\} \rightarrow \Pw(V)$ where $\chi(t) = \bigcup \lambda(t)$ for $t \in T \cup \{\bot\}$. 

To verify that $\leq$ is indeed a tree order, note that it suffices to check that $\leq$ is a forest order on $T$ since $\bot$ was placed as a shared root.
Suppose $t \in T$ then since the nodes of $T$ are in bijection with elements in the image of $\alpha^+$, the $b(t) = \Sf = \alpha^{+}(v)$ for some $v \in V$. 
That is $\Sf$ is the last element $\Sf_n$ of the minimal length sequence $p = [\Sf_1,\dots,\Sf_n]$ in the equivalence class $\alpha(v) = \bpair{p}{v}$.
Unpacking the coalgebra-comultiplication axiom, for every $i \in \setn$, there are $v_i \in \Sf_i$, such that $\alpha^{\dagger}(v_i) = [\Sf_1,\dots,\Sf_i]$
Therefore, $b^{-1}(\Sf_1) \prec \dots b^{-1}(\Sf_n) = b^{-1}(\Sf) = t$ is a finite chain in the $\leq$ order.
This chain is precisely the down set of $t$.

To verify that $(T,\leq,\lambda,\chi)$ satisfies \ref{hd1}, suppose $h = \{u_1,\dots,u_m\} \in E$.
By the edge preservation property of morphisms in $\HGrph$, $\alpha(h) \in \LHk(E)$.
By definition of the set $\LHk(E)$, there exists some sequence $p = [\Sf_1,\dots,\Sf_n]$ such that $\alpha(h) = \{\bpair{p}{u_1},\dots,\bpair{p}{u_m}\}$ and $h \subseteq \cup \Sf_n$.
Without loss of generality, assume that $p$ is the minimal such sequence.
We claim that there exists some $u_* \in h$ such that $\alpha^{\dagger}(u_*) = p$. 
To see this, first observe that for all $u \in h$, $\alpha^{\dagger}(u) \sqsubseteq p$, because $\langle p, u \rangle$ is a representative of $\alpha(u)$.
Therefore, if every $\alpha^{\dagger}(u)$ was a strict prefix of $p$, then this would contradict the minimality of $p$.
Thus, using the vertex $u_*$ from this claim, we observe the node $x = b^{-1}(\alpha^{+}(u_*)) \in T$ covers $h$.
Indeed, by the definition of $\chi$, $h \subseteq \chi(x)$.

To verify that $(T,\leq,\lambda,\chi)$ satisfies \ref{hd2}, suppose $v \in V$ and $t,t' \in T$ are such that $v \in \chi(t),\chi(t')$.
Since $T$ is in bijection with elements in the image of $\alpha^{+}$, there exists $u,u'$ such that $b(t) = \last(\alpha^{\dagger}(u))$ and $b(t') = \last(\alpha^{\dagger}(u'))$. 
By \ref{cond:sim3}, $v$ is in $\cup \Sf_j$ for every family of subsets $\Sf_j \in \im(\alpha^{+})$ linking $\last(\alpha^{\dagger}(u))$ to $\last(\alpha^{\dagger}(u'))$. 
Thus, the set $\{x \in T \mid v \in \chi(x)\}$ is connected.

Verifying that $(T,\leq,\lambda,\chi)$ satisfies \ref{hd3*} is easy because by definition $\chi(x) = \bigcup \lambda(x)$.

\end{proof}

\begin{remark}
We can modify the construction of $\LHk(H)$ so that the coalgebras correspond to generalised hypertree decompositions of $H$ of width $\leq k$ and thus obtain a coalgebraic definition of $\ghw(H)$. 
The modification involves encoding information about the vertex labels into the simulation traces. 
We define generalised trace 
\[ \GTr(H) := \{\apair{[(B_1,\Sf_1),\dots,(B_n,\Sf_n)]}{v} \mid B_i \subseteq \bigcup \Sf_i \subseteq E, \Sf_i \not= \varnothing, v \in B_n \subseteq V\} \]
Applying the same quotient rules \ref{cond:sim1}-\ref{cond:sim3} and bounding the size of $\Sf_i$ to $\leq k$ allows us to obtain a similar comonad to $\LHk$.
\end{remark}

Theorem~\ref{thm:lhk-coalgebra} is not surprising given the construction of $\LHk$. 
Indeed, a simulation trace $\apair{p}{v} \in 
\Tr(V)$ can be seen as a path $p$ in a decomposition whose leaf node contains the vertex $v$.
The quotient $\sim$ identifies all such paths in different decompositions, and finally the hyperedges $\LH E$ are chosen so that condition~\ref{hd1} holds. 
To further support this intuition, we demonstrate how strengthening the notion of generalised hypertree decomposition to complete generalised hypertree decomposition yields a corresponding modification to the hyperedge relation. 
\begin{definition}
\label{def:complete-hypertree-decomp}
A generalised hypertree decomposition is \textit{complete} if for all hyperedges $h \in E$, there is an $x\in T$ with $h \subseteq \chi(x)$ and $h\in\lambda(x)$ (i.e., $x$ \textit{strongly covers} $h$).
\end{definition}
Strong complete hypertree decompositions are complete hypertree decompositions which also satisfy \ref{hd3*}.
We can capture complete strong hypertree decompositions of width $\leq k$ coalgebrically by modifying the construction of $\LHk$.
Namely, we can construct a comonad $(\LHS^k,\varepsilon,(\cdot)^{*})$ with the same universe, counit and coextension as the comonad $\LHk$.
The only difference is that we modify the definition in equation~\eqref{eq:lh-hyperedge} of the hyperedges $\LH E$ so that every element $\bpair{p}{v}$ has a representative simulation trace which is strongly covered by the last element $\Sf_n$ of $p$ reflecting the completeness condition in Definition~\ref{def:complete-hypertree-decomp}, i.e.\ 
\begin{equation}
 \LHS E = \{\{\bpair{p}{a} \mid a \in h\} \mid \text{for some } p = [\Sf_1,\dots,\Sf_n], a \in h \in \Sf_n \}. 
\end{equation}
It is well known that a hypergraph $H$ has a hypertree decomposition iff it has complete one~\cite{gottlob2002}. 
This fact is witnessed in the comonadic formulation by the following proposition.
\begin{proposition}
\label{prop:lhk-retract}
There are comonad morphisms $i\colon \LHS^{k} \rightarrow \LHk$ and $r\colon \LHk \rightarrow \LHS^k$ such that $r \circ i = \id_{\LHS^k}$. 
That is, $\LHS^{k}$ is a retract of $\LHk$.
\end{proposition}
%\begin{proofsketch}
%Since $\LHS^k(H)$ is an induced sub-hypergraph of $\LHk(H)$ the identity function on their shared universe is an inclusion giving the components of $i\colon \LHS^k \rightarrow \LHk$. 
%The identity on the shared universe also gives components of a transformation $r \colon \LHk \rightarrow \LHS^k$ by observing that if $a \in h \in \Sf_n$, by definition of $\sim$, we have that $\apair{p}{a} \sim \apair{p[\{h\}]}{a}$.
%\end{proofsketch}
\begin{proof}
Suppose $H = (V,E)$ is a hypergraph, then by construction $\LH(H)$ and $\sharp\LH(H)$ have the same set of vertices $\LH(V)$. However, $\sharp\LH(E) \subseteq \LH(E)$, i.e. for every $h \in \Sf_n$, we have that $h \subseteq \cup \Sf_n$. Thus, the mapping $r_{H}(\bpair{p}{v}) = \bpair{p}{v}$ yields a retract removing the extra hyperedges in $\LH(H)$. The mapping $i_{H}(\bpair{p}{v}) = \bpair{p[\{h_1\},\dots,\{h_n\}]}{v}$ where $\{h_1,\dots,h_n\}$ are all hyperedges covered by the last element of $p$. 
\end{proof}
The comonad morphism $r$ embodies the precise argument used in~\cite[Lemma 4.4]{gottlob2002} to complete a hypertree decomposition. 
The advantage of witnessing this argument as a retraction from $\LHS^k$ to $\LHk$ is that $r$ gives normal forms in the games and thus sentences in the associated logics. 
As corollary of Theorem~\ref{thm:lhk-coalgebra} and Proposition~\ref{prop:lhk-retract}, we characterise strong hypertree-width via coalgebra number. 
\begin{corollary}
For all hypergraphs $H$, $\kappa^{\LH}(H)=\kappa^{\LHS}(H)=\shw(H)$. 
\end{corollary}

\subsection{(Iso)morphism power theorem}\label{sec:LH-morphism-power-theorem}
\begin{toappendix}
    \subsection{Proofs for section \ref{sec:LH-morphism-power-theorem}}
\end{toappendix}
We begin by defining the simulation game $\GS^{(l,k)}_d(H_1,H_1)$ and several variants on two hypergraphs $H_1$ and $H_2$.
These games are inspired by the $k$-conjunct guarded simulation game from~\cite{gottlob2003}.
\begin{definition}
\label{def:lk-conjunct-guarded-simulation}
For hypergraphs $H_1=(V_1,E_1)$ and $H_2=(V_2,E_2)$, we define the $d$-round $(l,k)$-conjunct guarded simulation from $H_1$ to $H_2$ inductively. 
The positions in the game are triples $(\mathcal X,\varphi,\mathcal Y)$ where $\mathcal X\subseteq\psk(E_1)$, $\mathcal Y\subseteq\psk(E_2)$, and $\varphi$ is a map of type $\bigcup\mathcal X\to\bigcup\mathcal Y$. 
The winning condition states that $\varphi$ must be a partial homomorphism, that is, a homomorphism on the induced sub-hypergraphs on $\bigcup\mathcal X$ of $H_1$ and on $\bigcup\mathcal Y$ of $H_2$. 
We denote by $\GS^{(l,k)}_d(H_1,H_2)[\mathcal X, \varphi,\mathcal Y]$ the game with starting position $(\mathcal X,\varphi,\mathcal Y)$, and write $\GS^{(l,k)}_d(H_1,H_2)$ when the starting position is $(\emptyset,\emptyset,\emptyset)$. 
A round of $\GS^{(l,k)}_d(H_1,H_2)[\mathcal X, \varphi,\mathcal Y]$ proceeds as follows. 
\begin{itemize}
        \item If the winning condition is not satisfied, the game ends and Spoiler wins. On the other hand, if $d=0$ then the game ends and Duplicator wins. 
        % \item Otherwise, the following choices are made. Spoiler chooses $\mathcal X'\in\psk(E_1)$ where $\mathcal X$ and $\mathcal X'$ differ on at most $l$ hyperedges, i.e.\ $|\mathcal X'\backslash \mathcal X|\le l$. 
        % Duplicator responds with some $\mathcal Y'\in\psk(E_2)$, similarly such that $|\mathcal Y' \backslash \mathcal Y|\le l$, and a map $\varphi'\colon \bigcup\mathcal X'\to\bigcup\mathcal Y'$ such that $\varphi'$ and $\varphi$ agree on $(\bigcup\mathcal X)\cap\bigcup(\mathcal X')$.
        \item Otherwise, the following choices are made. Spoiler chooses $\mathcal X'\in\psk(E_1)$ where $\mathcal X'$ has at most $l$ edges added, subtracted, or swapped from $\mathcal X$, i.e. $|\mathcal X'\backslash \mathcal X|\le l$ and $|\mathcal X\backslash\mathcal X'|\le l$. 
        Duplicator responds with some $\mathcal Y'\in\psk(E_2)$, similarly such that $|\mathcal Y' \backslash \mathcal Y|\le l$ and $|\mathcal Y\backslash\mathcal Y'|\le l$, and a map $\varphi'\colon \bigcup\mathcal X'\to\bigcup\mathcal Y'$ such that $\varphi'$ and $\varphi$ agree on $(\bigcup\mathcal X)\cap\bigcup(\mathcal X')$.
        \item Continue by playing $\GS^{(l,k)}_{d-1}(H_1,H_2)[\mathcal X',\varphi',\mathcal Y']$.
    \end{itemize}
    
\end{definition}
We will also consider a `strict' variant $\sharp\GS^{(l,k)}_d(H_1,H_2)$ of $\GS^{(l,k)}_d(H_1,H_2)$ where Duplicator's winning condition is changed so that $\varphi$ is required to be a homomorphism from the sub-hypergraph $(\bigcup\mathcal X,\mathcal X)$ to $(\bigcup\mathcal Y,\mathcal Y)$, rather than between the induced sub-hypergraphs on $\bigcup\mathcal X$ and $\bigcup\mathcal Y$; in over words, $\varphi$ preserves membership of hyperedges, in the sense that 
% preserve membership of hyperedges in $\mathcal X$ (but isn't necessarily a partial homomorphism), i.e.\ 
if $e_{1} \in \mathcal{X}$, then $\varphi(e_1) \in \mathcal{Y}$.
We will also consider the bijective variants. 
In the bijective variant $\BGS^{(l,k)}_d(H_1,H_2)$, rounds begin with Duplicator choosing a bijection $f\colon \psk(E_1)\to\psk(E_2)$, and after Spoiler chooses $\mathcal X'\in\psk(E_1)$, Duplicator's response $\mathcal Y'$ is predetermined to be $f(\mathcal X')$; the winning condition is also strengthened so that $\varphi$ is required to be a partial isomorphism on the induced substructures. 
Additionally, in the strict bijective game $\#\BGS^{(l,k)}_d(H_1,H_2)$, the map $\varphi$ must be an isomorphism of the hypergraphs $(\bigcup\mathcal X,\mathcal X)$ and $(\bigcup\mathcal Y,\mathcal Y)$, 
% simply preserve and reflect membership of hyperedges (but isn't necessarily a partial isomorphism), 
i.e.\ for all $e_1 \in E_1$, $e_1 \in \bigcup \mathcal{X} \Leftrightarrow \varphi(e_1) \in \bigcup \mathcal{Y}$.

For all these games $\mathbf{G} \in \{\GS,\sharp\GS,\BGS,\sharp\BGS\}$, we use the notation $\mathbf{G}^k(H_1,H_2)$ when $d=\infty$ and $l = k-1$.
A Duplicator winning strategy in such an infinite round game is a Duplicator strategy that prevents Spoiler from ever winning.    
As the notation suggests, Duplicator winning strategies in $\BGS^{k}(H_1,H_2)$ will be in bijective correspondence with coKleisli (iso)morphisms of $\LHk$ whereas Duplicator winning strategies in $\sharp\BGS^{k}(H_1,H_2)$ will be in bijective correspondence with coKleisli (iso)morphisms of $\LHS^k$. 
Interestingly, the strict games more closely reflect the semantics of the bounded-edge variable logic $\GC^k$ defined in section~\ref{sec:bounded-edge-variable-logics}, whereas the non-strict games more directly correspond to an extension $\EGC^k$ of $\GC^k$ which is defined below. Once defined, we have all the terminology to introduce the (iso)morphism power theorems.
\begin{definition}\label{def:EGC}
    $\EGC_d^k$ extends the vocabulary of $\GC_d^k$ with relation symbol $E^*$ of unrestricted arity, extends the syntax with atomic formulas $E^*(x_1,\dots,x_n)$ for any tuple $\vec{x}=(x_1,\dots,x_n)$ of variables, and extends the semantics with the rule:
        $(H,\alpha_e,\alpha_x)\models E^*(x_1,\dots,x_n)\quad\mathit{iff}\quad \{\alpha_x(x_1),\dots,\alpha_x(x_n)\}\in E$,
    for any hypergraph $H=(V,E)$ and assignments $\alpha_e$ and $\alpha_x$ with $\dom(\alpha_x)\supseteq[\vec{x}]$.
\end{definition}
We now have introduced all the terminology to introduce the (iso)morphism power theorems. 
\begin{theorem}
\label{thm:lhk-morphism-power}
For all~${H_1,H_2 \in \HGrph}$, TFAE:
\begin{enumerate}[label=(\arabic*)]
    \item $\LHk(H_1) \rightarrow H_2$
    \item Duplicator wins $\GS^k(H_1,H_2)$   \item $H_1 \Rrightarrow^{\exists^{+}_e\pos_x \EGC^k} H_2$
    \item $\LHS^k(H_1) \rightarrow H_2$
    \item Duplicator wins $\sharp\GS^k(H_1,H_2)$
    \item $H_1 \Rrightarrow^{\exists^{+}_e\pos_x\GC^k} H_2$
    \item $H_1 \rightarrow_{\SHW_k} H_2$
\end{enumerate}
\end{theorem}
The isomorphism power theorem shows that $\EGC^k$ and $\GC^k$ are the same.  
However, as will be discussed in section~\ref{sec:comonad-depth}, when restricting to bounded depth $d < \infty$, the logics $\EGC^{k}_{d}$ and $\GC^{k}_{d}$ differ.
We note that equivalence between~\ref{item:lhk-iso-power-strict-logic} and~\ref{item:lhk-iso-power-hom} in Theorem~\ref{thm:lhk-iso-power} recovers one of the main results of~\cite{scheidt2023}.
\begin{theorem}
\label{thm:lhk-iso-power}
For all finite $H_1,H_2 \in \HGrph$, TFAE:
\begin{enumerate}[label=(\arabic*)]
    \item $H_1 \cong_{\Kl(\LHk)} H_2$ 
    \item Duplicator wins $\BGS^k(H_1,H_2)$
    \item $H_1 \equiv^{\EGC^k} H_2$
    \item $H_1 \cong_{\Kl(\LHS^k)} H_2$ 
    \item Duplicator wins $\sharp\BGS^k(H_1,H_2)$
    \item \label{item:lhk-iso-power-strict-logic} $H_1 \equiv^{\GC^k} H_2$
    \item \label{item:lhk-iso-power-hom} $H_1 \cong_{\SHW_k} H_2$
\end{enumerate}
\end{theorem}

\begin{remark}\label{rmk:incidence}
    In \cite{scheidt2023} and \cite{scheidt2024}, much emphasis is placed on the distinction between counting homomorphisms between hypergraphs, in the sense that we have been using in this paper, and those between the incidence structures of hypergraphs. The incidence structure $I_H$ of a hypergraph $H=(V,E)$ may be represented as a triple $(V,E,\Inc)$, where $\Inc\subseteq E\times V$ is a binary incidence relation satisfying $(e,v)\in\Inc$ iff $v\in e$, for all $v\in V$ and $e\in E$. We call incidence structures of hypergraphs incidence hypergraphs for short. For two incidence hypergraphs $I_H=(V,E,\Inc)$ and $I_{H'}=(V',E',\Inc')$, a pair of maps $f_1:V\to V'$ and $f_2:E\to E'$ constitutes a homomorphism $f:I_H\to I_{H'}$ if they preserve incidence, that is, $(e,v)\in I$ implies $(f_2(e),f_1(v))\in \Inc'$. 
    
    One can define a comonad $\mathbb{LHI}^k$ (and its strict variant $\sharp\mathbb{LHI}^k$) on the category of incidence hypergraphs, with morphisms the homomorphisms of incidence structures just described, using essentially the same construction as that of $\LH^k$ except with reference to incidence hypergraphs instead of hypergraphs. For incidence hypergraphs $I_H$ and $I_{H'}$, the game $\GS^k(I_H,I_{H'})$ proceeds in the expected way, except with Duplicator's choices of the map $\varphi$ consisting of two parts, as in incidence structure homomorphisms. The morphism power theorem of $\mathbb{LHI}^k$ shows that the existence of a morphism $\mathbb{LHI}^kI_H\to I_{H'}$ is equivalent to Duplicator winning in $\GS^k(I_H,I_{H'})$, the relation $H\Rrightarrow^{\exists^+\GC^k}H'$ holding, and for all $G\in\text{SHW}_k$, if $\hom(I_G,I_H)\ne\emptyset$, then $\hom(I_G,I_{H'})\ne\emptyset$. Note that while a homomorphism of hypergraphs from $H$ to $H'$ implies the existence of a homomorphism of incidence hypergraphs from $I_H$ to $I_{H'}$, the converse fails, which partly explains the different morphism power theorems for $\mathbb{LH}^k$ and $\mathbb{LHI}^k$. On the other hand, the isomorphism power theorems for both $\mathbb{LH}^k$ and $\mathbb{LHI}^k$ are practically identical, which is explained in part by the homomorphism counting characterisations of their isomorphisms together with the fact that the class $\text{SHW}_k$ is closed under both pumping and local merging, as explained in \cite[Section 3]{scheidt2023}. 
\end{remark}

\begin{toappendix}

\begin{proposition}\label{prop:LH-homomorphism-counts}
    For finite hypergraphs $H_1$ and $H_2$, the following are equivalent. \begin{enumerate}
        \item There is a $\LH^k$-coKleisli isomorphism between $H_1$ and $H_2$.
        \item For all finite hypergraphs $K$ that admit a $\LH^k$-coalgebra, $|\hom(K,H_1)|=|\hom(K,H_2)|$.
    \end{enumerate}
\end{proposition}
\begin{proof}
    We derive this for the comonad $\LG^k$ in section \ref{sec:apdx-homomorphism-counts} below; the properties of $\LG^k$ that allow us to do this also hold for $\LH^k$.
\end{proof}

% Suppose $f:\LHk H_1\to H_2$ and $g:\LHk H_2\to H_1$ are coKleisli isomorphisms. By inspecting the Duplicator winning strategies in $\GS^k(H_1,H_2)$ described by $f$ and $g$, we see that they compose (in the obvious way) to give identity strategies, that is, where Duplicator simply copies Spoiler's choices and chooses the identity map each time. We call strategies `invertible' if they have the property that they can be composed with another strategy to obtain an identity strategy, in this way. Invertible Duplicator winning strategies in $\GS^k(H_1,H_2)$ can be precisely characterised as Duplicator winning strategies in a bijective variant $\BGS^k(H_1,H_2)$. 
% In the game $\BGS^k_d(H_1,H_2)[\mathcal X,\varphi,\mathcal Y]$, the winning condition is strengthened to requiring that the map $\varphi$ be a partial isomorphism. Moreover, the round begins with Duplicator choosing a bijection $f:\psk(E_1)\to\psk(E_2)$, and after Spoiler chooses $\mathcal X'\in\psk(E_1)$, Duplicator's response $\mathcal Y'$ is already determined to be $f(\mathcal X')$. As before, $\BGS^k(H_1,H_2)$ refers to the game with $d=\infty$ and the default starting position.

\begin{proposition}\label{prop:LH-games}\begin{enumerate}
    \item\label{prop-pt:LH-games-morphisms} There is an $\LH^k$-coKleisli map from $H_1$ to $H_2$ iff Duplicator has a winning strategy in $\GS^k(H_1,H_2)$.
    \item\label{prop-pt:LH-games-isomorphisms} There is an $\LH^k$-coKleisli isomorphism between $H_1$ and $H_2$ iff Duplicator has a winning strategy in $\BGS^k(H_1,H_2)$.
\end{enumerate}
\end{proposition}
\begin{proof}
\begin{enumerate}
    \item Part \ref{prop-pt:LH-games-morphisms} actually follows for free from the coalgebra characterisation theorem for $\LH^k$. It also can intuitively be seen quite easily by inspecting the structure of the game and of the comonad. For the sake of completeness, we give a full proof here.   
    
    $(\Rightarrow)$ Let $f:\LH^kH_1\to H_2$ be a homomorphism of hypergraphs. Consider the following Duplicator strategy. Suppose $i$ rounds of the game have been played, with $(\mathcal X_j,\varphi_j,\mathcal Y_j)$ denoting the starting position $(\emptyset,\emptyset,\emptyset)$, if $j=0$, or the position immediately following round $j$, for each $j=1,\dots,i$. If Spoiler chooses the edge the set $\mathcal X_{i+1}$, let Duplicator respond with the map $\varphi_{i+1}$ given by \[
        \varphi_{i+1}(v)\triangleq f(\llparenthesis[\mathcal X_1,\dots,\mathcal X_i,\mathcal X_{i+1}],v\rrparenthesis
    \] for each $v\in\bigcup\mathcal X_{i+1}$, and the set $\mathcal Y_{i+1}\triangleq\{\varphi_{i+1}(e')\mid e'\in\mathcal X_{i+1}\}$ (where $\varphi_{i+1}(e')=\{\varphi_{i+1}(v)\mid v\in e'\}$).

    Now, to see that this is a Duplicator winning strategy, suppose Duplicator has won $i$ rounds of the game.
    We must first show that $\varphi_{i+1}$ agrees with $\varphi_i$ on $\mathcal X_i$. This amounts to showing that $f(\llparenthesis[\mathcal X_1,\dots,\mathcal X_{i}],v\rrparenthesis)=f(\llparenthesis[\mathcal X_1,\dots,\mathcal X_i,\mathcal X_{i+1}],v\rrparenthesis$ for all $v\in\mathcal X_i$. But this simply follows from the fact that $\mathcal X_i\subseteq\mathcal X_{i+1}$, so $\llparenthesis[\mathcal X_1,\dots,\mathcal X_i],v\rrparenthesis=\llparenthesis[\mathcal X_1,\dots,\mathcal X_i,\mathcal X_{i+1}],v\rrparenthesis$, for all such $v$. To see that $\varphi_{i+1}$ is a partial homomorphism, let $e=\{v_1,\dots,v_n\}\subseteq\bigcup\mathcal X_{i+1}$, so $e'=\{\llparenthesis[\mathcal X_1,\dots,\mathcal X_i,\mathcal X_{i+1}],v_i\rrparenthesis\mid i=1,\dots,n\}\in\mathbb{LH}^kE$. Since $f$ is a homomorphism, $f(e')\in E(H_2)$, from which it follows that $\varphi_{i+1}(e)\in E(H_2)$.

    $(\Leftarrow)$ Consider some Duplicator winning strategy in the game $\GS^k(H_1,H_2)$. Define the map $f:\mathbb{LH}^kH_1\to H_2$ as follows. For each $\bpair{s}{v}\in\LH^kV(H_1)$, define $f(\bpair{s}{v})=u$ where: \begin{itemize}
        \item $s=[\mathcal X_1,\dots,\mathcal X_i,\mathcal X_{i+1}]$;
        \item $\varphi_{i+1}$ (and $\mathcal Y_{i+1}$) is Duplicator's response to Spoiler choosing $\mathcal X_{i+1}$ given the history $\mathcal X_1,\dots,\mathcal X_i$;
        \item $u=\varphi_{i+1}(v)$.
    \end{itemize}
    We now verify that $f$ is a well-defined map and is, in fact, a homomorphism from $\mathbb{LH}^kH_1$ to $H_2$. For well-definedness, we need to check that the value of $f(\bpair{s}{v})$ is equal to $f(\bpair{s'}{v})$ whenever $\langle s,v\rangle\sim\langle s',v\rangle$ (so $\bpair{s}{v}=\bpair{s'}{v}$). Recall that $\langle s,v\rangle\sim\langle s',v\rangle$ implies that $s$ and $s'$ have a common prefix, say $s=t::[\mathcal X,\mathcal X_1,\dots,\mathcal X_i]$ and $s'=t::[\mathcal X,\mathcal X_1',\dots,\mathcal X_{i'}']$, and the vertex $v$ appears in $\bigcup\mathcal X_j$ and $\bigcup\mathcal X'_{j'}$ for each $j=1,\dots,i$ and $j'=1,\dots,j'$, and $v\in\bigcup \mathcal X$. The maps Duplicator chooses in response to Spoiler choosing $\mathcal X_i$ given the associated history and in response to Spoiler choosing $\mathcal X_{i'}'$ given the associated history will agree on $v$, since both the map Duplicator would choose in response to $\mathcal X_{i}$ (given the corresponding history) and the map chosen in response to $\mathcal X_{i'}'$ (given the corresponding history) must each agree with the map chosen in response to $\mathcal X$ (given the corresponding history).

    Now, given that $f$ is well-defined, verifying that $f$ is a homomorphism is easy in view of the fact that each of the maps $\varphi_i$ chosen by Duplicator is a partial homomorphism.

    \item For part \ref{prop-pt:LH-games-isomorphisms}, we characterise Duplicator winning strategies in $\BGS^k(H_1,H_2)$ in terms of special types of Duplicator strategies in $\GS^k(H_1,H_2)$. Let $s$ refer to a Duplicator strategy in $\BGS^k(H_1,H_2)$. Then define the Duplicator strategy in $\GS^k(H_1,H_2)$ \textit{obtained from} $s$ to be the strategy $t$ given as follows (which is the obvious way):\begin{itemize}
        \item Given a position $(\mathcal X,\varphi,\mathcal Y)$, let $f$ be the bijection Duplicator would choose by following the strategy $s$. Then, if Spoiler chooses $\mathcal X'$, Duplicator's response according to $t$ would be $f(\mathcal X')$ and the bijection $\varphi'$ chosen according to $s$. The Duplicator strategy in $\GS^k(H_2,H_1)$ obtained from $s$ is given in much the same way, with the details swapped around.
    \end{itemize}
    Call a Duplicator strategy $t$ in $\GS^k(H_1,H_2)$ is \textit{invertible} if there is a Duplicator strategy $t'$ in $\GS^k(H_2,H_1)$ with the following property: \begin{itemize}
        \item Given a position $(\mathcal X,\varphi,\mathcal Y)$ of $\GS^k(H_1,H_2)$ where $\varphi$ is a bijection, if Spoiler chooses the family $\mathcal X'$ and Duplicator's response according to $t$ is $\mathcal Y'$ and the map $\varphi'$, then Duplicator's response to Spoiler choosing $\mathcal Y'$ in $\GS^k(H_2,H_1)$, given current position $(\mathcal Y,\psi,\mathcal X)$ where $\psi$ is the inverse of $\varphi$, would be $\mathcal X'$ and $\psi'$, where $\psi'$ is the inverse of $\varphi'$.
    \end{itemize} 
    In particular, an invertible strategy necessitates Duplicator choosing a bijection $\varphi'$ every time. By inspecting the definition of the bijective $k$-conjunct simulation, we see that a Duplicator winning strategy in $\GS^k(H_1,H_2)$ is invertible iff it is obtained from a Duplicator winning strategy in $\BGS^k(H_1,H_2)$. We can now proceed to prove part \ref{prop-pt:LH-games-isomorphisms} of this proposition.     
    
    $(\Rightarrow)$ Let $g:\LH^kH_1\to H_2$ be a homomorphism which is an isomorphism from $H_1$ to $H_2$ in the coKleisli category $\mathcal K(\LH^k)$, and let $h:\LH^kH_2\to H_1$ be the inverse. These each correspond to Duplicator winning strategies in $\GS^k(H_1,H_2)$, which we now argue are invertible (which, as outlined above, implies the existence of a Duplicator winning strategy in $\BGS^k(H_1,H_2)$). Indeed, the Duplicator strategies given by the maps $\epsilon_{H_1}:\LH^kH_1\to H_1$ and $\epsilon_{H_2}:\LH^kH_2\to H_2$ are the `identity strategies' on $H_1$ and $H_2$, respectively, and these are the morphisms that $g$ and $h$ compose to give, which is enough to conclude that the corresponding strategies are invertible.

    $(\Leftarrow)$ Let $s$ refer to a Duplicator winning strategy in $\BGS^k(H_1,H_2)$. Let $t$ refer to the Duplicator strategy in $\GS^k(H_1,H_2)$ obtained from $s$ and $u$ the Duplicator strategy in $\GS^k(H_2,H_1)$ obtained from $s$; let $f_t:\LH^kH_1\to H_2$ and $f_u:\LH^kH_2\to H_1$ be homomorphisms associated with these. We claim that these are inverses in the coKleisli category of $\LH^k$, thus are coKleisli isomorphisms between $H_1$ and $H_2$. Indeed, the composition of each of these strategies, which coincides with the composition of the corresponding morphisms, gives the identity strategies, which coincide with the counit morphisms. In particular, this implies that $f_t$ and $f_u$ are coKleisli isomorphisms.
\end{enumerate}
\end{proof}

We now prove the correspondence between the guarded simulation games and the variants of $\GC^k$ to which they correspond. We cover the hypergraph case only, noting that a similar proof gives the relational structures case. For the bijective games, we give the hypergraph case in Proposition \ref{prop:BGS-sigmaGC}, and remark that the hypergraph case of that also follows by a similar proof.

For the following proofs, we use an equivalent formulation of the guarded simulation games in terms of pebble games. These are defined, and the equivalences are proved, in section \ref{sec:apdx-guarded-pebble-games}.

\begin{proposition}\label{prop:GS-GC}\begin{enumerate}
    \item Duplicator has a winning strategy in $\GS^{(1,k)}_d(H_1,H_2)$ iff $H_1\Rrightarrow^{\exists^+_e\pos_x\EGC^k_d}H_2$.
    \item Duplicator has a winning strategy in $\sharp\GS^{(1,k)}_d(H_1,H_2)$ iff $H_1\Rrightarrow^{\exists^+\GC^k_d}H_2$.
\end{enumerate}
\end{proposition}
\begin{proof}
    % We prove the first part of the statement, and note that the second part follows by a very similar method. To carry out this proof, we appeal to the equivalence of the games $\GS^{(1,k)}_d$ and the pebble game $\GPeb_d^k$, as the latter is `closer' to the logic.
    We prove statement (2), and note that the proof of statement (1) is essentially the same argument except that it uses the fact that $\varphi$ must be a partial homomorphism to account for the presence of $E^*$.

    $(\Rightarrow)$ Let $\text S(d)$ be the statement: if Duplicator has a winning strategy in $\#\GS^{(1,k)}_d[\mathcal X,\varphi,\mathcal Y](H_1,H_2)$, where $(\mathcal X,\varphi,\mathcal Y)$, then $(H_1,\alpha_e,\alpha_x)\Rrightarrow^{\exists^+_e\pos_x\GC^k}(H_2,\beta_e,\beta_x)$, where $\dom(\alpha_e)=\dom(\beta_e)$, $\im(\alpha_e)=\mathcal X$, $\im(\beta_e)=\mathcal Y$ and $\beta_e(e_i)=\varphi(\alpha_e(e_i))$ for each $e_i\in\dom(\alpha_e)$, 
    % In particular, note that $(H_1,\alpha_e)\Rrightarrow^{\exists^+_e\pos_x\GC^k}(H_2,\beta_e)$ implies $(H_1,\alpha_e,\alpha_x)\Rrightarrow^{\exists^+_e\pos_x\GC^k}(H_2,\beta_e,\beta_x)$ 
    and $\alpha_x$ and $\beta_x$ are any assignments satisfying $\im(\alpha_x)\subseteq\bigcup\im(\alpha_e)$ and $\varphi(\alpha_x(x_i))=\beta_x(x_i)$ for each $x_i$ in the domain. In particular, note that the statement assumes $|\mathcal X|=|\mathcal Y|$ and $\mathcal Y=\{\varphi(s)\mid s\in\mathcal X\}$, so $\varphi$ is surjective. The default starting position $(\emptyset,\emptyset,\emptyset)$ satisfies these assumptions. 
    We prove that $\text S(d)$ holds for all $d\ge 0$.

    Say $(H_1,\alpha_e,\alpha_x)\models\phi$ for $\phi$ a $\exists^+_e\pos_x\GC^k_d$ formula. We perform structural induction on $\phi$, where $\phi$ has second-order quantifier depth $\le d$. We pass over the cases where $\phi$ is a boolean combination, since these are trivial. For the base case, say $d=0$ and let $\phi$ be quantifier-free, with free variables in $\dom(\alpha_e)$ and $\dom(\alpha_x)$. If $\phi\equiv x_i=x_j$ or $e_i=e_j$, then it is obvious that $(H_2,\beta_e,\beta_x)\models\phi$ by definition. If $\phi\equiv E(e_j,x_i)$, then $\alpha_x(x_i)\in\alpha_e(e_j)$, so $\beta_x(x_i)=\varphi(\alpha_x(x_i))\in\varphi(\alpha_e(e_j))=\beta_e(e_j)$, hence $(H_2,\beta_e,\beta_x)\models\phi$. 

    Next, let $d\ge 0$ and assume $\text S(d)$ holds when restricted to all strict sub-formulas of $\phi$. Say $\phi\equiv\exists x_i\,E(e_j,x_i)\land\theta$. Let $v_i\in V(H_1)$ satisfy $v_i\in\alpha_e(e_j)$ and $(H_1,\alpha_e,\alpha_x[v_i/x_i])\models\theta$. In particular $v_i\in\bigcup\mathcal X$, and let $u_i=\varphi(v_i)\in\mathcal Y$. By the inductive hypothesis, $(H_2,\beta_e,\beta_x[u_i/x_i])\models\theta$ and clearly $u_i\in\beta_e(e_j)$, hence $(H_2,\beta_e,\beta_x)\models\phi$. Now assume $\phi\equiv\forall x_i\, E(e_j,x_i)\to\theta$. Let $u_i$ be any element of $\beta_e(e_j)=\varphi(\alpha_e(e_j))$. Let $v_i\in\alpha_e(e_j)$ be such that $\varphi(v_i)=u_i$. In particular, $v_i\in\alpha_e(e_j)$. So, $(H_1,\alpha_e,\alpha_x[v_i/x_i])\models\theta$ and by the inductive hypothesis, $(H_2,\beta_e,\beta_x[v_i/x_i])\models\theta$. It follows that $(H_2,\beta_e,\beta_x)\models\phi$. 
    
    Finally, assume the statement holds for all $d'< d$. Assume $\phi\equiv\exists e_j\,\theta$ where $\gd(\theta)=d-1$. Let $s_j\in E(H_1)$ be such that $(H_1,\alpha_e[s_j/e_j],\alpha_x)\models\theta$. In the game $\#\GS^{(1,k)}_d[\mathcal X,\varphi,\mathcal Y](H_1,H_2)$, let Spoiler's choice be $(\mathcal X'\triangleq\mathcal X\backslash\{\alpha_e(e_j)\})\cup\{s_j\}$ and let $\mathcal Y'$ and $\varphi'$ be Duplicator's response. In particular (by the assumptions on $\mathcal X$, $\varphi$ and $\mathcal Y$), $\mathcal Y'$ will be of the form $\mathcal Y\backslash\{\beta_e(e_j)\}\cup\{\varphi'(s_j)\}$. Now, Duplicator continues to have a winning strategy in $\#\GS^{(1,k)}_{d-1}[\mathcal X',\varphi',\mathcal Y'](H_1,H_2)$, and $(\mathcal X',\varphi',\mathcal Y')$ clearly satisfy the assumptions of $S(d-1)$, so it follows by the inductive hypothesis that $(H_2,\beta_e[\varphi'(s_j)/e_j],\beta_x)\models\theta$, implying $(H_2,\beta_e,\beta_x)\models\phi$. 

    $(\Leftarrow)$ For the converse, let $S'(d)$ be the statement: if Spoiler has a winning strategy in $\#\GS^{(1,k)}_d[\mathcal X,\varphi,\mathcal Y](H_1,H_2)$ for all $\varphi:\bigcup\mathcal X\to\mathcal Y$, then there is a formula of $\exists^+_e\pos_x\GC^k_d$ satisfied by $(H_1,\alpha_e,\alpha_x)$ but not $(H_2,\beta_e,\beta_x)$ where $\dom(\alpha_e)=\dom(\beta_e)$, $\im(\alpha_e)=\mathcal X$, $\im(\beta_e)=\mathcal Y$, and $\alpha_x$ and $\beta_x$ are any assignments of vertex variables with $\dom(\alpha_x)=\dom(\beta_x)$, $\im(\alpha_x)\subseteq\bigcup\mathcal X$, $\im(\beta_x)\subseteq\bigcup \mathcal Y$, and $\beta_x(x_i)=\varphi(\alpha_x(x_i))$ for all $x_i\in\dom(\alpha_x)$. 

    If $d=0$, then there is no homomorphism $\varphi$ from $(\bigcup\mathcal X,\mathcal X)$ to $(\bigcup\mathcal Y,\mathcal Y)$. There is a formula $\phi$ in $\exists^+_e\pos_x\GC^k_0$ with free second order variables in $\dom(\alpha_e)=\dom(\beta_e)$ such that if  there is a homomorphism from $(\bigcup\mathcal X,\mathcal X)$ to $(\bigcup\mathcal Y,\mathcal Y)$, then $\phi$ is satisfied by $(H_2,\beta_e,\beta_x)$, from which $S'(0)$ follows. The formula is given as follows. Let $s_1,\dots,s_n$ enumerate all edges in $\mathcal X$, with $\alpha_e(e_j)=s_j$ for each $j$; let $v_1,\dots,v_m$ enumerate all vertices in $\bigcup \mathcal X$ and for each $s_j$, let $I_j=\{i\mid v_i\in s_j\}$.
    % for each $s_j$, write $s_j=\{v^j_1,\dots,v^j_{m_j}\}$.
    Then, $\phi$ is given by \[
        \exists x_1\dots x_m\,\bigwedge_{j=1}^n\bigwedge_{i\in I_j} E(e_j,x_i)\land\bigwedge_{j=1}^n\forall y\,E(e_j,y)\to\bigvee_{i\in I_j}y=x_i.
        % \exists x_1^1\dots x^1_{m_1}\dots x^j_1\dots x^j_{m_j}\,\bigwedge_{j=1}^n\bigwedge_{i=1}^{m_j} E(e_j,x_i^j)\land\bigwedge_{j=1}^n\forall y\,E(e_j,y)\to\bigvee_{i=1}^my=x_i^j.
    \] Clearly, $(H_1,\alpha_e,\alpha_x)\models\phi$ is witnessed by updating the assignment $\alpha_x$ to send $x_i$ to $v_i$ for each $i=1,\dots,m$. If an assignment $\beta_x'$ witnessed $(H_2,\beta_e,\beta_x)\models\phi$, then the map $\varphi(v_i)=\beta_x'(x_i)$ would necessarily be a homomorphism from $(\bigcup\mathcal X,\mathcal X)$ to $(\bigcup\mathcal Y,\mathcal Y)$, which is easy to check.

    Now, suppose $S(d')$ holds for all $d'< d$. Let $\alpha_e'$ be the assignment corresponding to Spoiler's choice in their winning strategy, so $\alpha_e'=\alpha_e[s/e_\ell]$ for some hyperedge $s$ of $H_1$ and some edge variable $e_\ell$, and $\mathcal X'=\im(\alpha_e')$. Then, by the winning strategy and inductive hypothesis, for every hyperedge $t$ of $H_2$, there is a formula $\phi_t$ of guard-depth $d-1$ satisfied by $(H_1,\alpha_e',\alpha_x)$ but not $(H_2,\beta_e^t,\beta_x)$ where $\beta_e^t=\beta_e[t/e_\ell]$. So, let $\phi$ be the formula $\exists e_\ell\,\bigwedge_{t\in E(H_2)}\phi_t$, and clearly this is satisfied by $(H_1,\alpha_e,\alpha_x)$ but not by $(H_2,\beta_e,\beta_x)$.

\end{proof}
\begin{remark}
    Note that, in the base case of the $(\Leftarrow)$ direction of the proof, the universal quantification in the construction of  $\phi$ is essential. Without it, $(H_2,\beta_e,\beta_x)$ would satisfy $\phi$ iff there is a map $\varphi$ from $(\bigcup\mathcal X,\mathcal X)$ to $(\bigcup\mathcal Y,\mathcal Y)$ such that for all $s\in\mathcal X$, there is a $t\in\mathcal Y$ such that $\varphi(s)\subseteq t$. Observe, however, that this would give rise to a homomorphism of the corresponding incidence hypergraphs. Similarly in the $(\Rightarrow)$ direction, if we were working with incidence hypergraphs then the case involving universal quantification of the vertex variables would fail, due to the nature of homomorphisms of incidence structures.
\end{remark}
\begin{corollary}
    TFAE:\begin{enumerate}
        \item Duplicator has a winning strategy in $\GS^k(H_1,H_2)$.
        \item Duplicator has a winning strategy in $\sharp\GS^k(H_1,H_2)$.
        \item $H_1\Rrightarrow^{\exists^+_e\pos_x\EGC^k}H_2$.
        \item $H_1\Rrightarrow^{\exists^+_e\pos_x\GC^k}H_2$.
    \end{enumerate}
\end{corollary}
\begin{proof}
    Follows from the fact that the parameter $l$ in the games becomes unimportant when $d=\infty$, and the relations $\Rrightarrow^{\exists^+_e\pos_x\EGC^k}$ and $\Rrightarrow^{\exists^+_e\pos_x\GC^k}$ coincide.
\end{proof}

\end{toappendix}

\subsection{Over Relational Structures}\label{sec:LG}
\begin{toappendix}
    \subsection{Proofs for section \ref{sec:LG}}
\end{toappendix}

We now define a comonad $\LGk$ over $\Rsig$ which is analogous to $\LHk$ over $\HGrph$.
The construction of the  universe for the $\sigma$-structure $\LG(\As)$ mirrors the steps used to construct $\LH(H)$.
That is, we first consider the set of simulation Spoiler plays paired with a focus:
\[ \Tr(\As) = \{\apair{[\Sf_1,\dots,\Sf_n]}{v} \mid \Sf_i \subseteq \Guarded(\As),\Sf_i \not= \varnothing, v \in \cup \Sf_n \} \]
recalling that $\Guarded(\As) := \{[\vec{a}] \mid \vec{a} \in R^{\As} \text{ for some } R \in \sigma\}$. 
Then, we quotient $\Tr(\As)$ by the equivalence relation $\sim$ where $\apair{p}{a} \sim \apair{q}{a'}$ satisfy the same conditions \ref{cond:sim1}-\ref{cond:sim3} used to define the vertices of $\LH(H)$.
As before, the equivalence class containing $\apair{p}{a}$ is denoted $\bpair{p}{a}$.
For an $m$-ary relation $R \in \sigma$, we define
\[ R^{\LG\As}(\bpair{p}{a_1},\dots,\bpair{p}{a_m}) \Leftrightarrow R^{\As}(a_1,\dots,a_m)\]
The counit and coextension have the same elementwise definition as for $\LH$. For each $k > 0$ we obtain the resource-bounded comonad $\LGk$ by restricting to families $\Sf$ of size $k$.
Since the definitions for counit $\varepsilon$ and coextension $(\cdot)^*$ can be adapted to these smaller universes, $(\LGk,\varepsilon,(\cdot)^{*})$ is a comonad in coKleisli form.

It is clear from the definitions, that $\LGk$ on structure $\As$ `is the same as' $\LHk$ on its underlying hypergraph $H(\As)$. 
This observation is formalised by noticing that the identity natural transformation (at the level of the underlying sets) yields an Eilenberg-Moore law relating $\LGk$, $\LHk$, and the Gaifman hypergraph functor $H\colon \Rsig \rightarrow \HGrph$.
\begin{theorem}
\label{thm:lh-lg-em-law}
For all $k > 0$, there is a natural isomorphism
$\lambda\colon H \circ \LG^k \cong \LH^k \circ H$
such that the following diagrams commute:
  \begin{center}\scriptsize
    \begin{tikzcd}
      H \circ \LG^k(\As)  \ar[r, "H\varepsilon_{\As}"] \ar[d, "\lambda_{\As}"']
      & H(\As) \ar[ld, "\varepsilon_{H\As}"] \\
      \LH^k \circ H (\As)
    \end{tikzcd}
    $\qquad\qquad$
    \begin{tikzcd}
    H \circ \LG^k(\As) \ar[r, "H\delta_{\As}"]  \ar[d, "\lambda_{\As}"]
    & H \circ \LG^k \circ \LG^k(\As) \ar[r,"\lambda_{\LG^k \As}"]
    & \LH^k \circ H \circ \LG^k(\As)  \ar[ld, "\LH^k \lambda_{\As}"] \\
    \LH^k \circ H(\As) \ar[r,"\delta_{H\As}"]
    & \LH^k \circ \LH^k \circ H(\As)
    \end{tikzcd}
  \end{center}
  Thus, $\lambda$ forms an Eilenberg-Moore law (see \cite{jacobs2016}).
\end{theorem}
From Theorem~\ref{thm:lh-lg-em-law} and~\cite[Theorem 5.10]{jakl2022bilinear}, we have that $H$ lifts to a functor on the coalgebra categories $\hat{H}\colon \EM(\LGk) \rightarrow \EM(\LHk)$.
The definitions for strong hypertree decomposition and strong hypertree-width on a $\sigma$-structure $\As$ coincide with these notions on the underlying hypergraph $H(\As)$.
Thus, we obtain from Theorem~\ref{thm:lh-lg-em-law} and Theorem~\ref{thm:lhk-coalgebra} the following corollary. 
\begin{corollary}
    For all $\sigma$-structures $\As$, $\kappa^{\LG}(\As) = \shw(\As)$.
\end{corollary}
We denote the class of $\sigma$-structures with strong hypertree-width and hypertree-width $\leq k$ by $\sigma \SHW_k$ and $\sigma \HW_k$, respectively. 
We can build on this coalgebra characterisation theorem for $\LGk$, and existing results relating hypertree-width with the single-sorted $k$-conjunct loosely-guarded logic $\GF^k$, to obtain a morphism power theorem for $\LGk$.
This contrasts the usual script for game comonads where the morphism power theorem is proved directly by demonstrating that a coKleisli morphism encodes a strategy in the one-sided game corresponding to the logic. 
To begin, we introduce the $k$-conjunct positive-existential loosely guarded logic $\exists^{+}\GF^k$ discussed in \cite{gottlob2003,andreka1998}.
\begin{definition}
\label{def:LGk-logic}
We define the \emph{$k$-conjunct loosely-guarded fragment} $\GF^k$ inductively: 
\begin{itemize}
 \item For all symbols $R \in \sigma$, and variables $x_1,\dots,x_m$, $R(x_1,\dots,x_m) \in \GF^k$.
 \item If $\phi_1(\vec{x}), \phi_{2}(\vec{x}) \in \GF^k$ with free variables among $\vec{x} = (x_1,\dots,x_n)$, then $\phi(\vec{x}) = \phi_1(\vec{x}) \wedge \phi_2(\vec{x}) \in \GF^k$, $\phi = \phi_1(\vec{x}) \vee \phi_2(\vec{x}) \in \GF^k$, and $\neg \phi(\vec{x}) \in \GF^k$.
 \item If $\alpha_{1}(\vec{x_1}),\dots,\alpha_{i}(\vec{x_n})$ with $1 \leq i \leq k$ are relational symbols and $\phi(\vec{x}) \in \Logick$ with $[\vec{x}] \subseteq [\vec{x_1}] \cup \dots \cup [\vec{x_n}]$, then for every tuple of variables $\vec{z},\vec{y}$ such that each pair of variables $z_j \in [\vec{z}],y_l \in [\vec{y}]$ must occur in one of the $[\vec{x_i}]$, then the formula $\phi'(\vec{z}) = \exists \vec{y} (\alpha_{1} \wedge \dots \wedge \alpha_{i} \wedge \phi) \in \GF^k$. 
 The conjunction subformula $\alpha_{1} \wedge \dots \wedge \alpha_{i}$ of $\phi'$ is the \textit{guard} of $\phi'$.
 Notice that every free variable of $\phi'$ must appear in one of the $\alpha_j$.
\end{itemize}
We use $\GF^k(C)$ to denote the extension of $\GF^k$ with counting quantifiers.
\end{definition}
\begin{theorem}
    For $\sigma$-structures $\As$ and $\Bs$, 
    \begin{enumerate*}[label=(\arabic*)]
    \item $\LG^k(\As) \to \Bs$ iff 
    \item $\As \rightarrow_{\sigma\SHW_k} \Bs$ iff 
    \item $\As \rightarrow_{\sigma\HW_k} \Bs$ iff 
    \item $\As \Rrightarrow^{\exists^+\GF^k}\Bs$.
    \end{enumerate*}
\end{theorem}
\begin{proofsketch}
By the so-called linking theorem, \text{\cite[Proposition 7.1]{abramskyResourcesExtended}} applied to $\LG^k$, we have the equivalence:
\[ \LGk \As \rightarrow \Bs \Leftrightarrow \forall \Cs, \kappa^{\LG}(\Cs) \leq k, \hom(\Cs,\As) \to \hom(\Cs,\Bs) \]
Thus via the coalgebra characterisation theorem for $\LG^k$, we have that
\[ \LGk \As \rightarrow \Bs \Leftrightarrow \forall \Cs \in\text{SHW}_k, \hom(\Cs,\As)\to\hom(\Cs,\Bs) \]
By \cite[Lemma 10]{gottlob2003}, every structure of hypertree-width $\leq k$ is homomorphically equivalent to a structure of strong hypertree width $\leq k$, so we obtain that:
\[ \LGk \As \rightarrow \Bs \Leftrightarrow \forall \Cs \in\text{HW}_k, \hom(\Cs,\As)\to\hom(\Cs,\Bs) \]
Finally, the logical charactersiation of hypertree-width~\cite[Theorem 2]{gottlob2003} is
\[ \forall \Cs \in\text{HW}_k, \hom(\Cs,\As)\to\hom(\Cs,\Bs) \Leftrightarrow \As \Rrightarrow^{\exists^+\GF^k}\Bs \]
\end{proofsketch}
Note that in this case, we did not need to use any game associated to $\exists^{+} \GF^k$ as an intermediate step for obtaining the morphism power theorem.
However, it is rather simple to see that, the simulation games introduced earlier have analogous formulations, where Spoiler and Duplicator play over a pair of $\sigma$-structures, rather than hypergraphs. The differences in these games is that we talk about guarded sets, rather than hyperedges, and homomorphisms or isomorphisms of $\sigma$-structures, rather than of hypergraphs.

As we are dealing with relational structures, the logics are extended to express information about relational atoms. 

\begin{definition}\label{def:sigmaGC}
    The logic $\sigma\GC^k$ extends $\GC^k$ with relational atoms from $\sigma$ together with the usual semantics for them.
\end{definition}
\begin{definition}\label{def:strict-sigmaGC}
    The logic $\sharp\sigma\GC^k_d$ extends the vocabulary of $\GC^k_d$ with a relation $E^R$ for each $R\in\sigma$, which relates a variable from $\Var_e$ with an $\text{ar}(R)$-tuple from $\Var_x$, extends the syntax with atomic formulas of the form $E^R(e,\vec{x})$, and extends the semantics with the rule: $(\As,\alpha_e,\alpha_x)\models E^R(e_i,\vec{x})$ if, and only if, $\alpha_x([\vec{x}])=\alpha_e(e_i)$ and $\alpha_x(\vec{x})\in R^\As$.
\end{definition}
% \begin{justify}
%\begin{minipage}{0.48\textwidth}
%\begin{theorem}
%For all $\As,\Bs \in \Rsig$, TFAE:
%\begin{enumerate}[label=(\arabic*)]
%    \item $\LGk(\As) \rightarrow \Bs$
%    \item Duplicator wins $\GS^k(\As,\Bs)$
%    \item $\As \Rrightarrow^{\exists^{+} \sigma\GC^k} \Bs$
%    \item $\LGS^k(\As) \rightarrow \Bs$
%    \item Duplicator wins $\sharp\GS^k(\As,\Bs)$
%    \item $\As \Rrightarrow^{\exists^{+} \sharp\sigma\GC^k} \Bs$
%    \item $\As \rightarrow_{\sigma\HW_k} \Bs$
%    \item $\As \Rrightarrow^{\exists^{+}\GF^k} \Bs$
%\end{enumerate}
%\end{theorem}
%\end{minipage}
%\begin{minipage}{0.48\textwidth}
%\begin{theorem}
%For all finite $\As,\Bs \in \Rsig$, TFAE:
%\begin{enumerate}[label=(\arabic*)]
%    \item $\As \cong_{\Kl(\LGk)} \Bs$ 
%    \item Duplicator wins $\BGS^k(\As,\Bs)$
%    \item $\As \equiv^{\sigma\GC^k} \Bs$
%    \item $\As \cong_{\Kl(\LGS^k)} \Bs$ 
%    \item Duplicator wins $\sharp\BGS^k(\As,\Bs)$
%    \item $\As \equiv^{\sharp\sigma\GC^k} \Bs$
%    \item $\As \cong_{\sigma\HW_k} \Bs$
%\end{enumerate}
%\end{theorem}
%\end{minipage}
%\end{justify}
Mirroring Theorem~\ref{thm:lhk-morphism-power} in the hypergraph case, we obtain a morphism theorem that demonstrates the equivalence between 
\begin{enumerate*}[label=(\arabic*)]
 \item coKleisli morphisms $\LGk(\As) \rightarrow \Bs$, $\LGS^k(\As) \rightarrow \Bs$;
 \item Duplicator winning strategies in $\GS^k(\As,\Bs)$, $
 \sharp\GS^k(\As,\Bs)$;
 \item logical preservation in  $\Rrightarrow^{\exists^{+}\sigma\GC^k}$, $\Rrightarrow^{\exists^{+}\sharp\sigma\GC^k}$; and
 \item $\rightarrow_{\sigma\SHW_k}$.
\end{enumerate*}
Intriguingly, via the comonad formalism, we were able to connect the single-sorted $k$-conjunct loosely-guarded logic $\exists^{+}\GF^k$ with the two-sorted logics $\exists^{+}\sigma\GC^k$ and $\exists^{+}\sharp\sigma\GC^k$.
Similarly, mirroring Theorem~\ref{thm:lhk-iso-power}, we also obtain an isomorphism power theorem that demonstrates the equivalence between 
\begin{enumerate*}[label=(\arabic*)]
 \item coKleisli isomorphisms $\cong_{\Kl(\LGk)}$,
 $\cong_{\Kl(\LGS^k)}$; 
 \item counting from structures of bounded strong hypertree-width $\cong_{\sigma\SHW_k}$; 
 \item Duplicator winning strategies in the bijective games $\BGS^k(\As,\Bs)$, $\sharp\BGS^k(\As,\Bs)$; and
 \item logical equivalences $\equiv^{\sigma\GC^k}$, $\equiv^{\sharp\sigma\GC^k}$.
\end{enumerate*}

\begin{remark}
    % (todo - remark on why we don't have universal quantification on the vertex-variables in the relational structures case, as we do in the hypergraph case, due to the presence of relational atoms and the nature of homomorphisms of relational structures as opposed to hypergraphs)
    Notably, the full picture of the comonad $\LG^k$ does not entirely mirror that of the hypergraph comonad $\LH^k$, since the coKleisli morphisms characterise the fragment $\exists^+\sigma\GC^k$ which forces all quantification, for both edge and vertex variables, to be existential, whereas the coKleisli morphisms of $\LH^k$ characterise $\exists_e^+\pos_v\GC^k$, which allows (guarded) universal quantification of the vertex variables. In fact, the morphism power theorem for $\LG^k$ more closely mirrors that of $\mathbb{LHI}^k$ described in Remark \ref{rmk:incidence}, whose coKleisli morphisms correspond to the logic $\exists^+\GC^k$. Indeed, this comes down to the nature of homomorphisms of structures, rather than of hypergraphs, and the fact that the logic $\sigma\GC^k$ includes the relational atoms according to the signature.
    % the reason for this is similar to the reason explained in remark \ref{rmk:incidence} that the coKleisli morphisms of the comonad on the category of incidence hypergraphs capture the logic $\exists^+\GC^k$. Similarly 
\end{remark}

\begin{toappendix}
    \begin{proposition}\label{prop:BGS-sigmaGC}\begin{enumerate}
    \item Duplicator has a winning strategy in $\BGS^{(1,k)}_d(\As,\Bs)$ iff $\As\equiv^{\sigma\GC^k_d}\Bs$.
    \item Duplicator has a winning strategy in $\sharp\BGS^{(1,k)}_d(\As,\Bs)$ iff $\As\equiv^{\sharp\sigma\GC^k_d}\Bs$.
\end{enumerate}
\end{proposition}
\begin{proof}
    We appeal the correspondence between the simulation games and the pebble games in the following proof.

    $(\Rightarrow)$ Let $\phi\in\sigma\GC^k_d$. Let $\alpha:[k]\rightharpoonup\Guarded(\As)$ and $\beta:[k]\rightharpoonup\Guarded(\Bs)$ be partial assignments of pebbles and let $\alpha_e$ and $\beta_e$ be second-order assignments such that $\alpha_e(e_i)=\alpha(i)$ and $\beta_e(e_i)=\beta(i)$ for each $i\in\dom(\alpha)=\dom(\beta)$. Let $\varphi:\bigcup\im(\alpha)\to\bigcup\im(\beta)$ be a bijection respecting $\alpha$ and $\beta$.
    % Then, Duplicator has a winning strategy in \[
    %     \BGPeb^k(\As,\Bs)[\alpha,\beta,\varphi,d]
    % \] if, and only if, \[
    %     (\As,\alpha_e,\alpha_x)\equiv^{\sigma\GC^k_d}(\Bs,\beta_e,\beta_x)
    % \] for all $\alpha_x$ and $\beta_x$ with $\im(\alpha_x)\subseteq\im(\alpha)$, $\im(\beta_x)\subseteq\im(\beta)$, and $\beta_x=\varphi\circ\alpha_x$.
    By induction on the guard-depth $d$, we show that if Duplicator has a winning strategy in the game $\BGPeb^k(\As,\Bs)[\alpha,\beta,\varphi,d]$, then $(\As,\alpha_e,\alpha_x)\models\phi$ if, and only if, $(\Bs,\beta_e,\beta_x)\models\phi$, for all $\alpha_x$ and $\beta_x$ with $\im(\alpha_x)\subseteq\im(\alpha)$, $\im(\beta_x)\subseteq\im(\beta)$, and $\beta_x=\varphi\circ\alpha_x$.. For $d=0$, assume $\phi$ is a boolean combination of atomic formulas. Since $\varphi$ must be a partial isomorphism, the desired result is immediate. Assume instead that $\phi\equiv\exists^{\ge n}\vec{x}\,\Delta\land\psi$ where $\Delta$ guards all variables in $[\vec{x}]$ and $\psi$, and $\text{gd}(\psi)=0$. Say $(\As,\alpha_e,\alpha_x)\models\phi$, so this is witnessed by $n$ distinct tuples $\vec{a}_1,\dots,\vec{a}_n$ of elements of $\As$. Since each of the variables must be guarded by the variables from $\dom(\alpha_e)$, the bijection $\varphi:\bigcup\im(\alpha_e)\to\bigcup\im\beta_e)$ gives $n$ distinct tuples $\varphi(\vec{a}_1),\dots,\varphi(\vec{a}_n)$ of $\Bs$, and since $\varphi$ is a partial isomorphism it follows that these witness $(\Bs,\beta_e,\beta_x)\models\phi$. Note that the symmetric argument shows that $(\As,\alpha_e,\alpha_x)\models\phi$ if $(\Bs,\beta_e,\beta_x)\models\phi$.

    For the induction, let $d\ge 1$ and suppose the claim holds for all $d'<d$. Assume $(\As,\alpha_e,\alpha_x)\models\phi$ and say $\phi\equiv\exists^{\ge m}e_i\,\psi$ where $\free_x(\psi)\subseteq\dom(\alpha_x)$, $\free_e(\psi)\subseteq\{e_i\}\cup\dom(\alpha_e)$, and $\gd(\psi)<d$. Let Spoiler choose pebble index $i$ and let $f:\Guarded(\As)\to\Guarded(\Bs)$ be the bijection Duplicator chooses in their winning strategy in $\BGPeb^k(\As,\Bs)[\alpha,\beta,\varphi,d]$. Let $X_1,\dots,X_m$ be $m$ distinct guarded sets that witness $(\As,\alpha_e,\alpha_x)\models\phi$. Let $Y_1\triangleq f(X_1),\dots, Y_m\triangleq f(X_m)$ and note that these are each distinct, because $f$ is a bijection. For each $j=1,\dots,m$, let $\alpha_j$ and $\beta_j$ be the pebble assignments $\alpha[X_j/i]$ and $\beta[Y_i/j]$ and let $\alpha_e^i$ and $\beta_e^i$ be the corresponding assignments of the variables of $\Var_e$, with $\alpha_e^i(e_j)=X_i$; by the winning strategy, Duplicator continues to have a winning strategy in $\BGPeb^k(\As,\Bs)[\alpha_i,\beta_i,\varphi_i,d-1]$ which, by the inductive hypothesis, implies $(\Bs,\beta_e^i,\beta_x)\models\psi$, since $(\As,\alpha_e^i,\alpha_x)\models\psi$ and $\gd(\psi)\le d-1$. In particular, each of the $Y_i$ witness $(\Bs,\beta_e,\beta_x)\models\phi$, as desired. The converse, starting with the assumption that $(\Bs,\beta_e,\beta_x)\models\phi$, is by the symmetric argument, and similarly with the case where $\varphi\equiv\neg\psi$. Moreover, if $\phi\equiv\exists^{\ge n}\vec{x}\,\Delta\land\psi$ with $\gd(\psi)\le d$, then the argument proceeds similarly to the one made in the base case, using the bijection $\varphi$ and the fact that all witnesses to the tuple $\vec{x}$ will necessarily be within $\bigcup\im(\alpha_e)$ or $\bigcup\im(\beta_e)$.

    $(\Leftarrow)$ By induction on $d$, we show that if $(\As,\alpha_e,\alpha_x)\equiv^{\GC^k_d}(\Bs,\beta_e,\beta_x)$ for all suitable $\alpha_x,\beta_x$, then Duplicator has a winning strategy in $\BGPeb^k(\As,\Bs)[\alpha,\beta,\varphi,d]$. For $d=0$, choose $\alpha_x$ and $\beta_x$ such that $\im(\alpha_x)=\bigcup\im(\alpha)$ and $\im(\beta_x)=\bigcup\im(\beta)$. Then, the fact that $(\As,\alpha_e,\alpha_x)$ and $(\Bs,\beta_e,\beta_x)$ agree on all $\GC^k_0$ formulas means that they agree on all atomic formulas, which implies that $\varphi$ is a partial isomorphism and thus Duplicator wins in $\BGPeb^k(\As,\Bs)[\alpha,\beta,\varphi,0]$. Note that this is the point where the logic needs $\sigma$ atoms - if not, satisfying all atomic formulas would not be sufficient to deduce that $\varphi$ is a partial isomorphism.

    For the induction, let $d\ge1$ and suppose the claim holds for all $d'<d$. As before, choose $\alpha_x,\beta_x$ such that $\im(\alpha_x)=\bigcup\im(\alpha)$ and $\im(\beta_x)=\bigcup\im(\beta)$. We may also assume, for the sake of simplicity, that these are injective. First, note that the existence of a bijection $f:\Guarded(\As)\to\Guarded(\Bs)$ and bijections $\varphi_X:\bigcup X\to\bigcup f(X)$ follows from the fact that we have guard depth 1 formulas of the form $\exists^{=m}e_i\,\exists^{=n}x_j\,E(e_i,x_j)$ (which says that there are $m$ guarded sets of size $n)$, on which $(\As,\alpha_e,\alpha_x)$ and $(\Bs,\beta_e,\beta_x)$ agree. Now, suppose Spoiler chooses pebble index $i\in[k]$. For each $X\in\Guarded(\As)$, let $[\vec{x}]\subseteq\dom(\alpha_x)$ be such that $\alpha_x([\vec{x}])\subseteq X$ and let $\vec{y}$ be $|X|-|[\vec{x}]|$ many variables (so, possibly $[\vec{y}]=\emptyset$) with $[\vec{y}]\cap\dom(\alpha_x)=\emptyset$. Define the formula \[
        \begin{aligned}
            \Delta_X(e_i,\vec{x},\vec{y})\equiv& \bigwedge_{x_j\in[\vec{x}]}E(e_i,x_j)\land\bigwedge_{y_j\in[\vec{y}]}E(e_i,y_j)\land\\&\bigwedge_{z_j,z_{j'}\in[\vec{x}]\cup[\vec{y}]}z_j\ne z_{j'}\land\exists^{=|X|}x_{j}\,E(e_i,x_j).
        \end{aligned}
    \] The formula $\Delta_X$ guards all of the variables in $[\vec{x}]\cup[\vec{y}]$ by the variable $e_i$, and forces the set which the variables $[\vec{x}]\cup[\vec{y}]$ are assigned to be of size $|X|$ (in particular, each variable must be assigned to a unique element). Next, let $\psi_1^{(\As,\alpha_e',\alpha_x')}(e_i,\vec{x},\vec{y}),\dots,\psi_{\ell}^{(\As,\alpha_e',\alpha_x')}(e_i,\vec{x},\vec{y})$ enumerate all formulas, up to logical equivalence over structures of size at most $N$ for some sufficiently large $N$ (greater than the sizes of $\As$ and $\Bs$), of $\GC_{d-1}^k$ satisfied by $(\As,\alpha_e',\alpha_x')$, where $\alpha_e'\triangleq\alpha_e[X/e_i]$ and $\alpha_x'$ has domain $[\vec{x}]\cup[\vec{y}]$ and bijects $X$, while satisfying $\alpha_x'|_{[\vec{y}]}=\alpha_x|_{[\vec{y}]}$. Finally, for each $m,n\in\mathbb N$, define the formula \[
        \phi^X_{m,n}(e_i,\vec{x},\vec{y})\equiv\exists^{=m}e_i\,\exists^{=n}\vec{x}\,\Delta_X(e_i,\vec{x},\vec{y})\land\bigwedge_{i=1}^\ell\psi_i^{(\As,\alpha_e',\alpha_x')}.
    \] Note that the free variables of $\phi^{X}_{m,n}$ are precisely $\{e_i\}\cup[\vec{x}]\cup[\vec{y}]$. Note also that the formula has guard depth $d$. Choose $m_X$ and $n_X$ such that $(\As,\alpha_e,\alpha_x)\models\phi^X_{m_X,n_X}$; the fact that $m>0$ is witnessed by $X$, and $n>0$ unless $\bigcup X\subseteq\im(a_x)$ already (in which case, the variables $\vec{x}$ do not even appear). Now, if $M=|\Guarded(\As)|$, then $(\As,\alpha_e,\alpha_x)$ must satisfy \[
        \exists^{\ge M}e_i\,\bigvee_{X\in\Guarded(\As)}\psi^X
    \] where $\psi^X$ is the subformula of $\phi^X_{m_X,n_X}$ that follows $\exists^{=m_X}e_i$. Since $(\As,\alpha_e,\alpha_x)$ and $(\Bs,\beta_e,\beta_x)$ agree on this formula, each $Y\in\Guarded(\Bs)$ witnesses $(\As,\alpha_e,\alpha_x)\models\phi^X_{m_X,n_X}$ for some $X\in\Guarded(\As)$. By a counting argument, we can acquire from this a bijection $f:\Guarded(\As)\to\Guarded(\Bs)$ such that, for each $X\in\Guarded(\As)$, $f(X)$ is a witness to $(\Bs,\beta_e,\beta_x)\models\phi^X_{m_X,n_X}$. Let Duplicator choose this bijection. Suppose Spoiler then chooses $X\in\Guarded(\As)$ and $Y\triangleq f(X)$. Let $\alpha_x'$ and $\beta_x'$ be assignments witnessing $(\As,\alpha_e',\alpha_x')\models\psi^X$ and $(\Bs,\beta_e',\beta_x')\models\psi^X$, respectively (where $\alpha_e'=\alpha_e[X/e_i]$ and $\beta_e'=\beta_e[X/e_i]$). Now, the fact that $(\Bs,\beta_e',\beta_x')\models\bigwedge_{i}\psi^{(\As,\alpha_e',\alpha_x')}_i$ implies \[
        (\As,\alpha_e',\alpha_x')\equiv^{\GC^k_{d-1}}(\Bs,\beta_e',\beta_x').
    \] In particular, this equivalence holds for any pair $\alpha_x''$ and $\beta_x''$ respecting $\varphi'$, where is the bijection induced by $\alpha_x'$ and $\beta_x'$, and note that $\varphi'|_{\im(\alpha)}=\varphi$. Thus, by the inductive hypothesis, Duplicator has a winning strategy in $\BGPeb^k(\As,\Bs)[\alpha',\beta',\varphi',d-1]$, where $\alpha'$ and $\beta'$ are the pebble assignments corresponding to $\alpha_e'$ and $\beta_e'$. It follows that the Duplicator choices described above give rise to a winning strategy in $\BGPeb^k(\As,\Bs)[\alpha,\beta,\varphi,d]$.
\end{proof}
\begin{corollary}
    TFAE:
    \begin{enumerate}
        \item Duplicator has a winning strategy in $\BGS^k(\As,\Bs)$.
        \item Duplicator has a winning strategy in $\sharp\BGS^k(\As,\Bs)$.
        \item $\As\equiv^{\sigma\GC^k}\Bs$.
        \item $\As\equiv^{\sharp\sigma\GC^k}\Bs$.
    \end{enumerate}
\end{corollary}
\begin{proof}
    Follows from the fact that the relations $\equiv^{\sigma\GC^k}$ and $\equiv^{\sharp\sigma\GC^k}$ coincide, and the parameter $l$ does not matter in the games when $d=\infty$.
\end{proof}

The essential difference between the proof of the first part of Proposition \ref{prop:BGS-sigmaGC} and that of the second lies in the difference between the atomic formulas of the logics $\sigma\GC_d^k$ an $\sharp\sigma\GC_d^k$, in a way redolent to the discussion following Proposition \ref{prop:GS-GC}. The atomic formulas of $\sigma\GC^k_d$ allow one to talk about relations over elements to which variables guarded by distinct guarded sets are assigned, whereas the atomic formulas of $\sharp\sigma\GC^k_d$, similarly to $\GC^k_d$ in the case of hypergraphs, only allow one to talk about related tuples consisting of elements contained within a single guarded set to which one of the second-order variables has been assigned. 
Nonetheless, we can now finalise the Isomorphism Power Theorem for $\LG^k$.
\end{toappendix}

\subsection{Paths and non-arboreality}\label{sec:non-arboreality}
\begin{toappendix}
    \subsection{Proofs for section \ref{sec:non-arboreality}}
\end{toappendix}

% (Just remark most of these arguments also apply to hypertree-depth comonad)
The abstract framework of arboreal categories from~\cite{Abramsky2023} axiomatises the notion of category of `tree-shaped' objects. 
The motivation for this axiomatisation was to extract the commonalities shared amongst the coalgebra categories for game comonads.
In the section, we demonstrate how $\EM(\LGk)$ fails to satisfy the arboreal category axioms given in the original paper~\cite{Abramsky2023} and its revised form~\cite{jakl2026}.
Though we only state the result for $\LGk$, the counterexample can be easily adapted to the other comonads introduced in this paper. 
%After defining what path objects are in the Eilenberg-Moore category of $\LG^k$, we show that this category does not satisfy all of the axioms of arboreal categories, even in their most recently revised form \cite{jakl2026}. 

It's easy to check that $\LG^k$ preserves embeddings and sends pullbacks to weak pullbacks, which by \cite[Lemma 1]{jakl2026} means that the standard stable factorisation system from the category $\Rsig$ lifts to the Eilenberg-Moore category of $\LG^k$. 
\begin{proposition}    
    $\EM(\LG^k)$ has a stable factorisation system $(\quo,\emb)$, where $\quo$ consists of all maps in $\EM(\LG^k)$ which are surjections in $\Rsig$ and $\emb$ consists of those maps which are reflective injections.  
\end{proposition}
\begin{proof}
    To apply \cite[Lemma 1]{jakl2026}, we show that $\LGk$ preserves embeddings and sends pullbacks to weak pullbacks. 

    Let $f:A\to B$ be an embedding. To see that $\LG^kf:\LG^kA\to\LG^kB$ is injective, suppose $\langle[(f(S_1),\dots,f(S_n)],f(u)\rangle=\langle[f(T_1),\dots,f(T_n)],f(v)\rangle$. Injectivity of $f$ means that $f(u)=f(v)$ implies $u=v$, and likewise $f(S_i)=f(T_i)$ must mean $S_i=T_i$; in particular, $\mathbb{LG}^kf$ is injective. To see that $\mathbb{LG}^kf$ reflects relations, say $R^{\LG^kB}(\LG^kf(\langle s_1,u_1\rangle),\dots,\LG^kf(\langle s_n,u_n\rangle))$. So, $R^B(f(u_1),\dots,f(u_n))$ which by reflectivity of $f$ means $R^A(u_1,\dots,u_n)$; the rest is easy to argue. 

    Next, let $f:A\to B$ and $g:C\to B$ have a pullback $D$ with maps $f':D\to A$ and $g':D\to C$. Suppose $Z$ comes with maps $h:Z\to\mathbb{LG}^kA$ and $l:Z\to\mathbb{LG}^kC$ such that $(\mathbb{LG}^kf)\circ h=(\mathbb{LG}^k g)\circ l$. We define the map $d:Z\to\mathbb{LG}^kD$ as follows. Say $h(z)=\langle[S_1,\dots,S_n],a\rangle$ and $l(z)=\langle[T_1,\dots,T_m],c\rangle$. Note that by assumption \[
        \langle [f(S_1),\dots,f(S_n)],f(a)\rangle=\langle[g(T_1),\dots,g(T_m)], c\rangle
    \] so $n=m$ and $f(a)=g(c)$. Define $d(z)$ to be \[
        \langle [\{s\times t\mid s\in S_1,t\in T_1\},\dots,\{s\times t\mid s\in S_n,t\in T_n\}],(a,c)\rangle.
    \] It's simple to check that this makes the required diagram commute, and $d$ is a homomorphism because both $h$ and $l$ are.
\end{proof}
Echoing the proof of Theorem \ref{thm:lhk-coalgebra}, given a coalgebra $\alpha:\As\to\LG^k\As$ we let $\alpha^\dagger$ be the map $\alpha^\dagger(a)=p$ where $\langle p,a\rangle$ is the least element in the in the tree-order $(\alpha(a),\sqsubseteq)$. Abusing notation slightly and writing $(\alpha^\dagger,\sqsubseteq)$ for the prefix order on the lists appearing in $\text{im}(\alpha^\dagger)$, we may observe that $(\alpha^\dagger,\sqsubseteq)$ is also a tree-order, which effectively corresponds to the width $\le k$ hypertree decomposition of $\As$. 
% Given a coalgebra $\alpha:\As\to\LG^k\As$, the definition of the map $\alpha^\dagger$, and that the forest order $(\alpha^\dagger,\sqsubseteq)$ corresponds to the hypertree decomposition of $\As$ that is witnessed by the coalgebra. 
By analysing the embeddings, we can characterise the path objects, as in \cite[Definition 4]{jakl2026}, of $\EM(\LG^k)$ entirely in terms of these orders, in the expected way. %Note that we refer to paths in the sense of \cite[Definition 4]{jakl2026}. 
\begin{proposition}
    An $\LG^k$-coalgebra $\alpha$ is a path iff $(\alpha^\dagger,\sqsubseteq)$ is a linear order.
\end{proposition}
\begin{proof}
    $(\Rightarrow)$ Let $s=[S_1,\dots,S_n]$ and $t=[T_1,\dots,T_m]$ both be lists appearing in $(\alpha^\dagger,\sqsubseteq)$. It's easy to see that $(\alpha^\dagger,\sqsubseteq)$ must be a tree order whose root is a singleton list; thus $s$ and $t$ must have a common prefix. If $s\sqsubseteq t$ or $t\sqsubseteq s$, we are done, so suppose this is not the case. Wlog, say $t=[S_1,\dots,S_{n-1},T]$ for $T\ne S_n$. Let $a\in A$ be such that $\alpha^\dagger(a)=[S_1,\dots,S_n]$; in particular, $a\notin\bigcup  T$. Consider the induced substructures $B$ and $C$ of $A$ on the sets of elements appearing in $s$ and $t$ respectively. We have obvious coalgebras $\beta:B\to\LG^k$ and $\gamma:C\to\LG^kC$ given by $\beta(b)=\alpha(b)$ for all $b\in B$ and $\gamma(c)=\alpha(c)$ for all $c\in C$. Moreover, the inclusion maps $f:B\to A$ and $g:C\to A$ are obvious embeddings, which clearly give embeddings of the corresponding coalgebras. Since $\alpha$ is a path, we have a morphism of coalgebras $h:\beta\to\gamma$ (or one in the other direction) such that $f=g\circ h$. But then we have $f(a)=g(h(a))$, and since $f$ and $g$ are just inclusions, this says $a=h(a)$; however, $a\notin C$, a contradiction. 

    $(\Leftarrow)$ Let $\beta:B\to\LG^kB$ and $\gamma:C\to\LG^kC$ be two $\overline{\mathscr M}$-subobjects of $\alpha$, witnessed by injective-reflective homomorphisms $f:B\rightarrowtail A$ and $g:C\rightarrowtail A$. Associate $B$ and $C$ with the induced substructures of $A$ to which they are isomorphic, thus viewing $f$ and $g$ as inclusion homomorphisms. By one of the above lemmas, we thus have that $\beta(b)=\alpha(b)$ for all $b\in B$ and $\gamma(c)=\alpha(c)$ for all $c\in C$. If $B\subseteq C$, then the inclusion map $h:B\hookrightarrow C$ makes the required diagram commute, and likewise if $C\subseteq B$, so suppose there is some $b\in B\backslash C$ and $c\in C\backslash B$. Now, since $(\alpha^\dagger,\sqsubseteq)$ is a linear order, we have either $\beta^\dagger(b)=\alpha^\dagger(b)\sqsubseteq\alpha^\dagger(c)=\gamma^\dagger(c)$ or the converse; suppose the former, so $\beta^\dagger(b)\sqsubseteq\gamma^\dagger(c)$. So, write $\beta^\dagger(b)=[S_1,\dots,S_n]$ and $\gamma^\dagger(c)=[S_1,\dots,S_n,\dots,S_{n+i}]$. But then $b\in\bigcup S_n$, and in particular we must have $\bigcup S_n\subseteq C$, so $b\in C$, a contradiction.    
\end{proof}

We now see that $\EM(\LG^k)$ does not satisfy the crucial 2-out-of-3 axiom \cite[Definitions 5 and 11]{jakl2026} of arboreal categories. An essential part of the counter-examples that demonstrate this is the presence of the quotient in the definition of $\LG^k$. A key aspect of arboreal categories is that typically their subcategory of paths is thin, that is, there is only one morphism between each path. This usually manifests through each morphism from one path to another being an injection, and there being a unique such injection that preserves the root and predecessor relation, when considering the tree-order on the paths. Such a map also being a quotient implies that the two paths involved are of the same height. Since the elements of $\LG^k(\As)$ are equivalence classes (of arbitrary size), the same can be said about the points in the paths of $\EM(\LG^k)$, so one can `expand' the individual points on a path, enabling surjective maps %(i.e., quotients)
to paths from strictly taller paths. 
This leads to the break-down of the 2-out-of-3 condition in $\EM(\LG^k)$. 

% Each element in the paths, from the perspective of $\LG^k$, being an equivalence class allows one to effectively `expand' the path at each point, which permits non-injective maps between paths.  

%[...important to elaborate on this] 

\begin{theorem}
    The 2-out-of-3 axiom of arboreal categories is not satisfied by $\EM(\LG^k)$.
\end{theorem}
%\begin{proofsketch}
%    % We give a general counter-example, that works for any $k$ and signature $\sigma$. Choose any $R\in\sigma$ and Define a pair of structures $\As$ and $\Bs$
%    It suffices to give a counter-example for the $k=1$ case, where our signature $\sigma$ consists of a single unary relation $R$; this can be embedded into every other case. Define the $\sigma$-structures $\As$ with universe $A=\{a\}$ and $R^\As=\{(a)\}$, $\Bs$ with universe $B=\{b_1,b_2\}$ and $R^\Bs=\{(b_1),(b_2)\}$.
%    Define the map %s
%    % \begin{itemize}
%    %     \item $\alpha:\As\to\LG^1\As$, $a\mapsto\llparenthesis[\{a\}],a\rrparenthesis$,
%    %     \item $\beta:\Bs\to\LG^1\Bs$, $b_1\mapsto\llparenthesis[\{b_1\}],b_1\rrparenthesis$ and $b_2\mapsto\llparenthesis[\{b_1\},\{b_2\}],b_2\rrparenthesis$. 
%    % \end{itemize}
%    $\alpha:\As\to\LG^1\As$ by $a\mapsto\llparenthesis[\{a\}],a\rrparenthesis$, and the map $\beta:\Bs\to\LG^1\Bs$ by $b_1\mapsto\llparenthesis[\{b_1\}],b_1\rrparenthesis$ and $b_2\mapsto\llparenthesis[\{b_1\},\{b_2\}],b_2\rrparenthesis$.
%    It is obvious that these both are coalgebras, and in fact are paths. Consider the homomorphisms $f:A\to B$ given by $a\mapsto b_1$, and $g:B\to A$ given by $b_1\mapsto a$ and $b_2\mapsto a$. These 
%    % \begin{itemize}
%    %     \item $f:A\to B$, $a\mapsto b_1$,
%    %     \item $g:B\to A$, $b_1\mapsto a$ and $b_2\mapsto a$,
%    % \end{itemize}
%    % which 
%    clearly lift to coalgebra morphisms. Observe that $g$ and $g\circ f$ are clearly quotients, but $f$ clearly is not.    
%\end{proofsketch}
\begin{proof}
     It suffices to give a counter-example for the $k=1$ case. Define the structures over the singleton signature $\sigma=\{R\}$ where $R$ is unary, \begin{itemize}
        \item $A$ with universe $\{a\}$ and $R^A=\{(a)\}$,
        \item $B$ with universe $\{b_1,b_2\}$ and $R^B=\{(b_1),(b_2)\}$.
    \end{itemize}
    Define the maps \begin{itemize}
        \item $\alpha:A\to\LG^1A$, $a\mapsto\llparenthesis[\{a\}],a\rrparenthesis$,
        \item $\beta:B\to\LG^1B$, $b_1\mapsto\llparenthesis[\{b_1\}],b_1\rrparenthesis$ and $b_2\mapsto\llparenthesis[\{b_1\},\{b_2\}],b_2\rrparenthesis$. 
    \end{itemize}
    It is obvious that these are both coalgebras (they are obviously homomorphisms, and the criterion from Lemma \ref{lem:coalgebras} makes it very easy to check that they are coalgebras), and they are both paths (it's obvious that $(\alpha^\dagger,\sqsubseteq)$ and $(\beta^\dagger,\sqsubseteq)$ are linear orders). Now, consider the obvious homomorphisms \begin{itemize}
        \item $f:A\to B$, $a\mapsto b_1$,
        \item $g:B\to A$, $b_1\mapsto a$ and $b_2\mapsto a$.
    \end{itemize}
    It's obvious that these are indeed homomorphisms. They also lift to coalgebra morphisms $f:\alpha\to\beta$ and $g:\beta\to\alpha$. That is, the diagram \[
        \begin{tikzcd}
            \LG^1A\arrow[r,"\LG^1f"]&\LG^1B\arrow[r,"\LG^1g"]&\LG^1A\\
            A\arrow[u,"\alpha"]\arrow[r,"f"']&B\arrow[u,"\beta"]\arrow[r,"g"']&A\arrow[u,"\alpha"]
        \end{tikzcd}
    \] commutes. This is easy to verify; for the first square: \begin{itemize}
        \item $\LG^1f(\alpha(a))=\LG^1f(\llparenthesis[\{a\},a\rrparenthesis=\llparenthesis[\{f(a)\},f(a)\rrparenthesis=\llparenthesis[\{b_1\}],b_1\rrparenthesis=\beta(b_1)=\beta(f(a))$,
    \end{itemize}
    and for the second: \begin{itemize}
        \item $\LG^1g(\beta(b_1))=\LG^1g(\llparenthesis[\{b_1\}],b_1\rrparenthesis)=\llparenthesis[\{g(b_1)\}],g(b_1)\rrparenthesis=\bpair{a}{a}=\alpha(a)=\alpha(g(b_1))$,
        \item $\LG^1g(\beta(b_2))=\LG^1g(\bpair{[\{b_1\},\{b_2\}]}{b_2}=\bpair{[\{g(b_1)\},\{g(b_2)\}]}{g(b_2)}=\bpair{[\{a\},\{a\}]}{a}=\bpair{[\{a\}]}{a}=\alpha(a)=\alpha(g(b_2))$.
    \end{itemize}
    Hence, we have morphisms of paths $f:\alpha\to\beta$ and $g:\beta\to\alpha$, where $g$ and $g\circ f$ are clearly quotients (i.e., surjective as maps $A\to B$ and $A\to A$, respectively), but $f$ clearly isn't. 
\end{proof}
\begin{remark}
    That $\EM(\LG^1)$ in particular is not arboreal implies, by the isomorphism $\LG^1\cong\mathbb G^\mathfrak a$, the guarded comonad also does not fit into the current arboreal categories framework. 
This corrects a remark from~\cite[Example VI.7]{catFVM}.
\end{remark}
% While the above result is the most significant take-away from this analysis of the paths in $\EM(\LG^k)$, we can still use the properties of paths that we uncovered to obtain a positive result by applying the FVM game comonad metatheorem \cite[Theorem 8.6]{jakl2022}, allowing us to deduce properties of the logics captured by $\LG^k$. 
% In particular, by showing that paths are closed under quotients, we can apply this theorem and deduce that $\equiv^L$, where $L$ is either $\GF(C)$ or $\sigma\GC^k$ for any $k$, is invariant under taking products. 
% That is, if $\As\equiv^L \Bs$ and $\As'\equiv^L \Bs'$, then $\As\times \As'\equiv^L \Bs\times \Bs'$. That this holds for $L=\GF(C)$ already follows from the results of \cite{scheidt2026}, though the proof given here is entirely different; for $L=\sigma\GC^k$, this result is novel.

\begin{toappendix}
Let $f:\alpha\to\beta$ be a morphism of coalgebras. While it's not the case in general that $\alpha^\dagger(a)\sqsubseteq\alpha^\dagger(a')$ implies $\beta^\dagger(f(a))\sqsubseteq\beta^\dagger(f(a'))$, 
we do have the following weaker property.
\begin{proposition}
    Let $f:\alpha\to\beta$ be a morphism of coalgebras. Then, $\beta^\dagger(f(a))\sqsubseteq f(\alpha^\dagger(a))$ for every $a$.
\end{proposition}
\begin{proof}
    By the commuting diagram for coalgebra morphisms, we know that \[
        \LG^kf(\alpha(a))=\beta(f(a))
    \] where $\LG^kf(\alpha(a))=\bpair{f(\alpha^\dagger(a))}{a}$ and $\beta(f(a))=\bpair{\beta^\dagger(f(a))}{f(a)}$. It follows immediately that $\beta^\dagger(f(a))\sqsubseteq f(\alpha^\dagger(a))$. 
\end{proof}
From this it's easy to see that paths are closed under quotients. 
\begin{proposition}
    If $f:\alpha\to\beta$ is a quotient and $\alpha$ is a path, then $\beta$ is also a path.
\end{proposition}
\begin{proof}
    Let $f:\alpha\to\beta$ be a quotient with $\alpha$ a path. Let $b,b'\in B$ and let $a,a'\in A$ be such that $f(a)=b$ and $f(a')=b'$. Say $\alpha^\dagger(a)\sqsubseteq\alpha^\dagger(a')$. Clearly, $f(\alpha^\dagger(a))\sqsubseteq f(\alpha^\dagger(a'))$. By the above lemma, it follows that we have $\beta^\dagger(b)\sqsubseteq f(\alpha^\dagger(a'))$ and $\beta^\dagger(b')\sqsubseteq f(\alpha^\dagger(a'))$. In particular, $\beta^\dagger(b)$ and $\beta^\dagger(b')$ must be comparable. It follows that $(\beta^\dagger,\sqsubseteq)$ is a linear order. 
\end{proof}
This is sufficient to apply the FVM Theorem \cite[Theorem 8.6]{jakl2022} allowing us to deduce that $\equiv^L$, where $L$ is either $\GF(C)$ or $\sigma\GC^k$ for any $k$, is invariant under taking products. That is, if $\As\equiv^L \Bs$ and $\As'\equiv^L \Bs'$, then $\As\times \As'\equiv^L \Bs\times \Bs'$. That this holds for $L=\GF(C)$ already follows from the results of \cite{scheidt2026}, though the proof given here is entirely different; for $L=\sigma\GC^k$, this result is novel.
\end{toappendix}

% \subsection{Comonad morphisms}\label{sec:comonad-morphisms}
% \begin{toappendix}
%     \subsection{Proofs for section \ref{sec:comonad-morphisms}}
% \end{toappendix}

Abramsky and Marsden in \cite{abramsky2020} uniformly constructed comonads $\Gg$, for $\g = \textsf{atom},\textsf{loosely}$ or $\textsf{clique}$, capturing the $\g$-guarded fragments of first-order logic.
The construction of $\LG$ mirrors that of $\Gg$ nearly exactly, with the only difference being that the sequences $p$ in $\bpair{p}{a}$ consist of families of \textsf{atom}-guarded subsets, whereas for $\Gg$ the sequence $p$ consists of single $\g$-guarded subsets.
We will denote $\Ga$ for the \textsf{atom}-guarded comonad and $\Gl$ for the $\textsf{loosely}$-guarded comonad.
Although $\Gl$ also captures the loosely-guarded fragment of logic, i.e.\ where quantifiers are guarded by conjunctions of atoms, the construction of $\Gl$ flattens the conjuncts into a single \textsf{loosely}-guarded subset.
By contrast, $\LGk$ captures the loosely-guarded fragment, but it does not flatten the conjuncts. 
That is, the sequences in the simulation trace used to construct $\LGk$ are families of \textsf{atom}-guarded sets.
This enables us to grade by the cardinality $\leq k$ of a family of \textsf{atom}-guarded sets producing $\LGk$. 
We therefore are able to capture the more natural grading of the loosely-guarded fragment: the number of conjuncts $k$ in a guarded quantifier.

As articulated in~\cite[Section 4]{catFVM}, comonad morphisms between game comonads witness the subset/extension relations between the corresponding logics.
Since the $1$-conjunct guarded logic is the same as \textsf{atom}-guarded logic, there ought to be comonad isomorphism between $\LG^1$ and $\Ga$, which is indeed the case.
\begin{proposition}
\label{prop:comonad-morphism-loose-to-atom}
There is a comonad isomorphism $\lambda\colon \LG^{1} \cong \Ga$.
\end{proposition}
\begin{proof}
We need to define components $\lambda_{\As}:\LG_1\As \rightarrow \Ga\As$ for $\sigma$-structure $\As$. Suppose $\bpair{[\Sf_1,\dots,\Sf_n]}{a} \in \LG_1\As$. By the construction of $\LG_1$, for every $i$, $|\Sf_i| = 1$. Hence, $\Sf_i = \{U_i\}$ for some atom-guarded set $U_i$.
Define $\lambda_{\As}:\bpair{[\Sf_1,\dots,\Sf_n]}{a} =\bpair{[\{U_1\},\dots,\{U_n\}]}{a} \mapsto \bpair{[U_1,\dots,U_n]}{a}$. There is a clear inverse $\lambda^{-1}_{\As}:\bpair{[U_1,\dots,U_n]}{a} \mapsto \bpair{[\{U_1\},\dots,\{U_n\}]}{a}$. Naturality is easy to check.
\end{proof}
Similarly, for every $k$, $k$-conjunct guarded logic is a fragment of loosely-guarded logic, so we expect a comonad morphisms witnessing this subset relation.
\begin{proposition}
\label{prop:comonad-mophism-loose-to-loose}
For all $k \geq 1$, there is a comonad morphism $\mu\colon \LG^k \rightarrow \Gl$.
\end{proposition}
\begin{proof}
We need to define components $\mu_{\As}\colon \LG^k \As \rightarrow \Gl(\As)$.
Suppose $\bpair{[\Sf_1,\dots,\Sf_n]}{a}$, then $\cup\Sf_i$ is a loosely-guarded subset as it is a union of atom-guarded subsets.
This allows us to define $\mu_{\As}:\bpair{[\Sf_1,\dots,\Sf_n]}{a} \mapsto \bpair{[\cup \Sf_1,\dots,\cup \Sf_n]}{a}$.
\end{proof}

\begin{toappendix}

\section{Additional details for section \ref{sec:comonad-width}}

\subsection{Homomorphism counts for $\LH^k$ and $\LG^k$}\label{sec:apdx-homomorphism-counts}

In the following, we focus the Lovasz-type theorem for the comonad $\LG^k$. However, most of this discussion also applies to the comonad $\LH^k$, and also the comonads for hypertree-depth. This is because the factorisation system given in \cite{dawar2021} to show that $\EM_f(\mathbb C)$ is combinatorial for any comonad over $\mathfrak R(\sigma)$ can easily be adapted to the case of comonads over $\HGrph$. For the comonads for hypertree-depth, we remark that these are already finitary, in that they send finite structures to finite structures, and the sets of hypergraphs of hypertree-depth or strict hypertree-depth bounded by some $d$ are both closed under identification of vertices, which implies the left adjoint $H$ described below restricts in the necessary way.

We now show that $\As$ and $\Bs$ being $\LG^k$-coKleisli isomorphic, when $\As$ and $\Bs$ are finite structures, corresponds to indistinguishability (with respect to homomorphism counts) of $\As$ and $\Bs$ over the class of finite $\sigma$-structures that admit $\LG^k$-coalgebras.
% In particular, using results from \cite{scheidt2023}, this gives a logical characterisation of $\LG^k$-Kleisli isomorphisms between finite structures $\As$ and $\Bs$ in terms of equivalence of $H(\As)$ and $H(\Bs)$ with respect to the two-sorted logic $\textsf{HGC}^k$, defined below.
There are some technicalities involved here - for instance, when we talked about $\LG^k$-coKleisli isomorphisms between $\As$ and $\Bs$ just now, we really mean such isomorphisms between the corresponding \textit{$I$-structures} $J(\As)$ and $J(\Bs)$, which are structures over the signature $\Re(\sigma)^+=\Re(\sigma\cup\{I\})$, where $I$ is a binary relation interpreted such that it relates every element to itself and nothing more. The universe of, say, $J(\As)$ is the same as that of $\As$, and every relation from $\sigma$ in $J(\As)$ matches that of $\As$.

% A key fact that we use is that the category $\text{EM}_f(\mathbb C)$ of finite coalgebras of a comonad $\mathbb C$ is \textit{combinatorial}.

To show that the desired Lovasz-type theorems hold, we begin by constructing a subcomonad of $\LG^k_n$ with the key property that it sends finite structures to finite structures.

\begin{definition}[$\mathbb{LG}^k_n$]\label{def:LG_n^k}
    For a $\sigma$-structure $\As$, define \[
        \text{Tr}_n^k\As\triangleq\{([S_1,\dots,S_m],a)\mid m\le n, S_i\in \mathcal P_k(\text{Guarded}(\As)),a\in\bigcup S_m\}.
    \] Define the equivalence relation $\sim$ on $\text{Tr}_n^k\As$ exactly as in the definition of $\mathbb{LG}^k$. Define the functor $\mathbb{LG}^k_n$ exactly as in the definition of $\mathbb{LG}^k$, except using $\text{Tr}^k_nA/\sim$ instead of $\text{Tr}^k\As/\sim$.
\end{definition}
\begin{lemma}
    $\mathbb{LG}^k_n$ is a comonad over $\Re(\sigma)$, using (essentially) the same definition of counit and comultiplication as in $\mathbb{LG}^k$.
\end{lemma}
\begin{lemma}
    If $\As$ is a finite structure, then $\mathbb{LG}_n^k\As$ is also finite. In particular, $\mathbb{LG}^k_n$ restricts to a functor over $\Re(\sigma)_f$, the category of finite $\sigma$-structures, and this remains a comonad with the corresponding restrictions of the counit and comultiplcation.
\end{lemma}

It's easy to check that for any pair $\langle s,a\rangle$ with $|s|\le n$, the equivalence class containing $\langle s,a\rangle$ in $\text{Tr}_n^kA/\sim$ is exactly the subset of the equivalence class containing $\langle s,a\rangle$ in $\text{Tr}^k\As/\sim$ consisting of the pairs $\langle s',a\rangle$ with $|s'|\le n$. Formally, we have the following fact. %That is,
\begin{lemma}\label{lem:eq-classes}
    For each $\llparenthesis s,a\rrparenthesis\in\text{Tr}^kA/\sim$ with $|s|\le n$, the equivalence class $\llparenthesis s,a\rrparenthesis'\in\text{Tr}^k_n\As/\sim$ is precisely the subset of $\llparenthesis s,a\rrparenthesis$ consisting of all pairs $\langle s',a\rangle$ with $|s'|\le n$.
\end{lemma}
\begin{proof}
    Let $\langle s',a\rangle\in \llparenthesis s,a\rrparenthesis$ with $|s'|\le n$. Then, $\langle s',n\rangle\in \text{Tr}^k_nA$ and $\langle s',n\rangle\sim\langle s,n\rangle$, so $\langle s',n\rangle\in\llparenthesis s,n\rrparenthesis'$. Moreover, these must be all the elements of $\llparenthesis s,a\rrparenthesis$, for $\llparenthesis s,a\rrparenthesis'\subseteq\llparenthesis s,a\rrparenthesis$ and none of the other elements of $\llparenthesis s,a\rrparenthesis$ are in $\text{Tr}^k_nA$.
\end{proof}
\begin{lemma}\label{lem:eq-classes-2}
    For all $\langle s_1,a_1\rangle,\dots,\langle s_m,a_m\rangle$ in $\text{Tr}^kA$ with $|s_i|\le n$ and $(\llparenthesis s_1,a_1\rrparenthesis,\dots,\llparenthesis s_m,a_m\rrparenthesis)\in R^{\mathbb{LG}^kA}$, we have $(\llparenthesis s_1,a_1\rrparenthesis,\dots,\llparenthesis s_m,a_m\rrparenthesis)\in R^{\mathbb{LG}^k_nA}$.
\end{lemma}

\begin{proposition}
    If $\As\in\Re(\sigma)_f$ has a $\mathbb{LG}^k$-coalgebra, then there is some $n\in\mathbb N$ for which it has a $\mathbb{LG}^k_n$-coalgebra.
\end{proposition}
\begin{proof}
    Let $\alpha:\As\to\mathbb{LG}^k\As$ be a coalgebra. Let $n\in\mathbb N$ be such that each equivalence class in $\text{im}(\alpha)\subseteq\text{Tr}^k\As/\sim$ contains some pair $\langle s,a\rangle$ with $|s|\le n$. We claim that the map $\alpha':\As\to\mathbb{LG}_n^k\As$, which we will proceed to define, is a coalgebra. For each $a\in A$, let $\langle s,a\rangle\in\alpha(a)$ be such that $|s|\le n$ (by the counit law, $\epsilon_\As(\alpha(a))=a$, hence the second element of the pair must be $a$), and define $\alpha'(a)$ to be the equivalence class in $\text{Tr}^k_n\As/\sim$ containing $\langle s,a)$. This is well-defined due to Lemma \ref{lem:eq-classes}, so it remains to verify that it is a coalgebra. The fact that it is a homomorphism follows from Lemma \ref{lem:eq-classes-2}. It's clear that the counit law is satisfied. The fact that the comultiplication law is satisfied essentially follows from the fact that it is satisfied for $\alpha$.
\end{proof}

Using the notation from \cite{dawar2021}, let $(\LG_n^k)^+$ be the comonad on $\Re(\sigma)^+$, the category of $\sigma\cup\{I\}$ structures. It is obvious that the above arguments also apply to $(\LG^k_n)^+$, namely that it sends finite structures to finite structures. $J:\Re(\sigma)\to\Re(\sigma)^+$ is the embedding sending structures $\As$ to their corresponding $I$-structure $J(\As)$. This is a functor and has a right adjoint\footnote{In \cite{dawar2021}, this is denoted by $H$.} $K:\Re(\sigma)^+\to\Re(\sigma)$ which sends a $\sigma^+$ structure $\As$ to the $\sigma$-structure obtained by equating any two elements $a,b\in A$ where $I^\As(a,b)$.

Let $\sigma\text{SHW}_k$ and $\sigma\text{SHW}_k^+$ denote the collections of $\sigma$-structures and $\sigma^+$-structures, respectively, of strong hypertree width at most $k$. That is, $\As\in\sigma\text{HW}_k$ if $H(\As)$ has hypertree width $k$, and likewise for $H_k^+$. It is easy to see that the embedding $J$ restricts to $\Re(\sigma)_f\cap\sigma\text{SHW}_k\to\Re(\sigma)_f^+\cap\sigma\text{SHW}_k^+$, since $H(J(\As))$ is the same as $H(\As)$ except it has a singleton hyperedge on each vertex, which does not increase strong hypertree width. 
We can also see that the right adjoint $K$ also restricts to $\Re(\sigma)_f^+\cap\sigma\text{SHW}_k^+\to\Re(\sigma)_f\cap\sigma\text{SHW}_k$. This essentially follows from the fact that hypertree width cannot be increased by contracting hyperedges.

By \cite[Theorem 16]{dawar2021}, this is sufficient to conclude the following fact.

\begin{proposition}\label{prop:LG-lovasz}
    For finite $\As$ and $\Bs$, the following are equivalent. \begin{enumerate}
        \item There is a $\LG^k$-Kleisli isomorphism between $J(\As)$ and $J(\Bs)$.
        \item $|\hom(\Cs,\As)|=|\hom(\Cs,\Bs)|$ for all finite $\Cs\in\sigma\text{HW}_k$.
    \end{enumerate}
\end{proposition}

\begin{remark}
    Because \cite[Theorem 16]{dawar2021} is stated in terms of a fixed relational singature $\sigma$, whereas hyperedges have unbounded arity, we cannot use it as a black box for comonads, such as $\LH^k$, on the category \textbf{Hyp} of hypergraphs, as we have done for $\LG^k$ above. Nevertheless, every step of its underlying categorical proof can be seen to carry over directly. For instance, we may define $\textbf{Hyp}^+$ to be the category of pairs $(H,I)$, where $H=(V,E)$ is a hypergraph (an object of $\textbf{Hyp}$) and $I\subseteq V\times V$ is a binary vertex relation. The functor $J:\textbf{Hyp}\to\textbf{Hyp}^+$ is, as expected, takes a hypergraph $H=(V,E)$ to $H^+=(H,I)$ where $I=\{(v,v)\mid v\in V\}$, and given some $H^+=(H,I)$ in $\textbf{Hyp}^+$, the quotient $H^+/\sim_I$ has vertices $V/\sim_I$ and hyperedges $\{q(e)\mid e\in E\}$, where $q:V\to V/\sim_I$ is the quotient map. One can verify that we have an adjunction between $J$ and the $I$-quotient functor, as in the relational structures case, and that the analogue of condition 3 of \cite[Theorem 16]{dawar2021} for $\LH^k$ and $\textbf{Hyp}^+$ holds due to $\HW_k$ being closed under hyperedge contraction. Hence, we deduce the analogue of Proposition \ref{prop:LG-lovasz} for $\LH^k$. 
\end{remark}

\end{toappendix}
\begin{toappendix}

\subsection{Guarded pebble games}\label{sec:apdx-guarded-pebble-games}

\begin{definition}
    The \textit{$k$-conjunct guarded pebble game} is the following Spoiler-Duplicator game, played over hypergraphs $H_1$ and $H_2$. The positions are 4-tuples $(\alpha,\beta,\varphi,d)$ where $\alpha:[k]\rightharpoonup E_1$ and $\beta:[k]\rightharpoonup E_2$ are partial assignments of $k$ pebbles (represented by indices in $[k]=\{1,\dots,k\}$) with $\dom(\alpha)=\dom(\beta)$; $\varphi$ is a function $\bigcup\im(\alpha)\to\bigcup\im(\beta)$; and $d\in\mathbb N$ (representing the number of rounds remaining). We denote by $\GPeb^k(H_1,H_2)[\alpha,\beta,\varphi,d]$ the game with starting position $(\alpha,\beta,\varphi,d)$, which proceeds as follows.\begin{itemize}
        \item Winning condition: if $\varphi$ is not a partial homomorphism from $H_1$ to $H_2$, the game ends and Spoiler wins.
        \item Otherwise, if $d=0$, the game ends and Duplicator wins.
        \item Otherwise, the following Spoiler-Duplicator choices are made. \begin{enumerate}
            \item Spoiler chooses a pebble index $i\in[k]$ and a hyperedge $X\in E_1$. We set $\alpha'\triangleq\alpha[X/i]$.
            \item Duplicator chooses a hyperedge $Y\in E_2$. We set $\beta'\triangleq\beta[Y/i]$. Duplicator then chooses a function $\varphi':\bigcup\im(\alpha')\to\bigcup\im(\beta')$ which agrees with $\varphi$ on domain $(\bigcup\im(\alpha))\cap(\bigcup\im(\alpha'))$.
        \end{enumerate}
        \item Continue with the game $\GPeb^k(\As,\Bs)[\alpha',\beta',\varphi',d-1]$.
    \end{itemize}
    In the \textit{bijective} variant of the game, the positions are still $4$-tuples $(\alpha,\beta,\varphi,d)$, except now we require that $|\im(\alpha)|=|\im(\beta)|$ and that $\varphi$ be a bijection. We denote by $\BGPeb^k(H_1,H_2)[\alpha,\beta,\varphi,d]$ the game with starting position $(\alpha,\beta,\varphi,d)$, which proceeds as follows. \begin{itemize}
        \item Winning condition: if $\varphi$ is not a partial isomorphism between $H_1$ and $H_2$, then the game ends with Spoiler winning.
        \item Otherwise, if $d=0$, then the game ends with Duplicator winning.
        \item Otherwise, the following Spoiler-Duplicator choices are made. \begin{enumerate}
            \item Spoiler chooses a pebble index $i\in[k]$.
            \item Duplicator chooses a bijection $f:E_1\to E_2$.
            \item Spoiler chooses some pair $X\in E_1$ and $Y\triangleq f(X)\in E_2$. The assignments are updated as $\alpha'\triangleq\alpha[X/i]$ and $\beta'\triangleq\beta[Y/i]$.
            \item Duplicator chooses a bijection $\varphi':\bigcup\im(\alpha')\to\bigcup\im(\beta')$ which agrees with $\varphi$ on $\im(\alpha')\cap\im(\alpha)$.
        \end{enumerate}
        \item Continue with the game $\BGPeb^k(H_1,H_2)[\alpha',\beta',\varphi',d-1]$.
    \end{itemize}
\end{definition}

We write $\GPeb_d^k(H_1,H_2)$ and $\BGPeb^k_d(H_1,H_2)$ for $\GPeb^k(H_1,H_2)[\emptyset,\emptyset,\emptyset,d]$ and $\BGPeb^k(H_1,H_2)[\emptyset,\emptyset,\emptyset,d]$, respectively. We say that Duplicator has a winning strategy in $\GPeb^k(H_1,H_2)$ if Duplicator has a winning strategy in $\GPeb^k_d(H_1,H_2)$ for all $d\in\mathbb N$, and likewise for $\BGPeb^k(H_1,H_2)$.

\begin{proposition}\label{prop:BGS-BGPeb}
    Duplicator has a winning strategy $\BGS^k(\As,\Bs)$ if, and only if, Duplicator has a winning strategy in $\BGPeb^k(\As,\Bs)$.
\end{proposition}
\begin{proof}
    The $(\Rightarrow)$ direction is very easy to see. To prove the $(\Leftarrow)$ direction, it suffices to show that the winning strategy in $\BGPeb^k(\As,\Bs)$ can be used to win any round of the bisimulation. So, suppose the current position is $(\mathcal X,\varphi,\mathcal Y)$. First, note that it is possible for Duplicator to choose a bijection $f:\Guarded(\As)\to\Guarded(\Bs)$ and the corresponding bijections for each pair so that for any two guarded sets $X,X'\in\Guarded(\As)$, with bijections $\varphi_X:\bigcup X\to\bigcup f(X)$ and $\varphi_{X'}:\bigcup X'\to\bigcup f(X')$, these satisfy $\varphi_X|_{X\cap X'}=\varphi_{X'}|_{X\cap X'}$.
    This is because Spoiler could choose $X$ in one round, then $X'$ in the next, or vice versa, and either way the bijection Duplicator would choose in the winning strategy needs to agree on the points where these two sets overlap. This argument extends to any set of $k$ guarded sets.
    Thus, letting $f$ have this property, we let Duplicator's choice of bijection in the bijective simulation be the lift $f^*:\mathcal P_k(\Guarded(\As))\to\mathcal P_k(\Guarded(\Bs))$. The choice of bijections $\varphi':\bigcup\mathcal X\to\bigcup f(\mathcal X)$ then just correspond to the bijection that would have been obtained by playing enough rounds to cover each of the new sets in $\mathcal X$. It follows from the properties of a winning strategy in $\BGPeb^k(\As,\Bs)$ that this choice gives a winning strategy in the bijective simulation, as desired.
    % we perform induction on $d$ to show that if $d$ is the number of rounds in the $k$-conjunct guarded bisimulation which Duplicator is guaranteed to win, with starting position $(\im(\alpha),\im(\beta),\varphi)$, then Duplicator has a winning strategy in $\BGPeb^k(\As,\Bs)[\alpha,\beta,\varphi,d]$. For $d=0$, Duplicator winning in $\BGPeb^k(\As,\Bs)[\alpha,\beta,\varphi,0]$ simply means that $\varphi$ is a partial homomorphism, which is enough to conclude that Duplicator wins in round $0$ of the bisimulation.
    % % $\varphi$ will be a partial isomorphism, so Duplicator has a winning strategy in $\BGPeb^k(\As,\Bs)[\alpha,\beta,\varphi,0]$.
    % Suppose $d\ge1$ and that the claim holds for all $d'\le d$. First note that it's possible for
\end{proof}
\begin{remark}
    A more fine-grained analysis shows that Duplicator winning strategies in $\BGS^{(1,k)}_d(\As,\Bs)$ and $\BPeb^k_d(\As,\Bs)$ are equivalent. 
\end{remark}

A similar proof to that of Proposition \ref{prop:BGS-BGPeb} shows that $\GPeb^k(\As,\Bs)$ is equivalent to the original $k$-conjunct guarded simulation from $\As$ to $\Bs$, i.e. $\GS^k(\As,\Bs)$. The more fine-grained result for each finite number $d$ of rounds also holds, also with $l=1$. 

\end{toappendix}

\section{Comonads for hypertree-depth}
\label{sec:comonad-depth}
A natural first attempt at capturing hypertree-depth comonadically, in view of the relationship between the pebbling comonad and the Ehrenfeucht-Fraïssé comonad, is to look at the coalgebras of $\LH^k_d$ for $k=\infty$ but finite $d$. However, we can see straight away that this fails since any hypergraph $H=(V,E)$ admits a coalgebra $\alpha:H\to\LH^m_1H$, where $m\ge|E|$, given by $v\mapsto\llparenthesis[E],v\rrparenthesis$.

Fixing a hypergraph $H=(V,E)$, to define our new comonads we start with a subset $\text{DTr}_d(V)$ of the simulation traces $\text{Tr}_d(V)$ consisting precisely of all pairs $\langle[S_1,\dots,S_n],u\rangle\in\Tr_d(V)$ satisfying the following properties. \begin{enumerate}[label=(\arabic*)]
    \item $|S_1|=1$.
    \item For each $i\in[n-1]$, $S_{i+1}=S_i\cup\{e\}$ for some $e\in E$ (possibly $e\in S_i$ already).
    \item $n\le d$.
\end{enumerate}
We then define the $\DHc_d$-cover of $V$ to be the set $\text{DTr}_d(V)/\sim$, where the equivalence relation $\sim$ is defined to satisfy the same conditions \ref{cond:sim1}-\ref{cond:sim3} used to define the vertices of the $\LH$-cover hypergraph. As before, we indicate the equivalence class containing $\apair{p}{a}$ using the notation $\bpair{p}{a}$.
We define the $\DHc_d$-cover of $E$, denoted by $\DHc_dE$, and the strong $\DHc_d$-cover of $E$, denoted by $\sharp\DHc_d E$, to be the sets satisfying 
    $\{\bpair{p}{u_1},\dots,\bpair{p}{u_n}\}\in\DHc_dE\iff\{u_1,\dots,u_n\}\in E$,
and 
    $\{\bpair{p}{u_1},\dots,\bpair{p}{u_n}\}\in\sharp\DHc_dE\iff\{u_1,\dots,u_n\}\in E\cap\textsf{last}(p)$
for all $u_1,\dots,u_n\in V$ and lists $p$ with $\{u_1,\dots,u_n\}\subseteq\textsf{last}(p)$.
The \textit{$\DHc_d$-cover hypergraph} of $H=(V,E)$ is the hypergraph $\DHc_dH:=(\DHc_dV,\DHc_dE)$,
and the \textit{strong $\DHc_d$-cover hypergraph} of $H$ is $\sharp\DHc_dH:=(\DHc_dV,\sharp\DHc_dE)$.

For any pair $\langle p,v\rangle\in\text{DTr}_d(V)$, the $\sim$-equivalence class of $\langle p,v\rangle$ with respect to $\text{DTr}_d(V)$ is a subset of the $\sim$-equivalence class of $\langle p,v\rangle$ with respect to $\text{Tr}_d(V)$. 
It is easy to check $\DHc_d$ and $\sharp\DHc_d$ are functorial when equipped with the same morphism map as $\LH^k$. The same definitions of counit and coextention as before turn $\DHc_d$ and $\sharp\DHc_d$ into comonads over ${\HGrph}$. Verifying the comonad laws is essentially the same process as for $\LH^k_d$. 
\begin{proposition}
    $(\DHc_d,\epsilon,(\cdot)^*)$ and $(\sharp\DHc_d,\epsilon,(\cdot)^*)$ are comonads over $\HGrph$.
\end{proposition}
\begin{proof}
    We prove that $\DHc_d$ and $\sharp\DHc_d$ are functors. Then, verifying the comonad laws is essentially the same process as for $\LH^k_d$. Let $\delta$ be the comultiplication, defined in the usual way in terms of the coextension. 

    For any homomorphism $f:H_1\to H_2$, where $H_1=(V_1,E_1)$ and $H_2=(V_2,V_2)$, for any $\langle [S_1,\dots,S_n],v\rangle\in\text{DTr}_d(V)$, the list $[f(S_1),\dots,f(S_n)]$ (where $f(S_i)$ is applied point-wise) satisfies the conditions in the definition of $\text{DTr}_d(V)$, hence $\langle [f(S_1),\dots,f(S_n)],f(u)\rangle\in\text{DTr}_d(H_2)$. That is, if $\llparenthesis[S_1,\dots,S_n],u\rrparenthesis\in \mathbb{DH}_dV_1$, then $|f(S_1)|=1$, $f(S_i)\subseteq f(S_{i+1})$, $|f(S_{i+1})\backslash f(S_i)|\le 1$
    for all $i=1,\dots,n-1$ (each of these relations is easy to check). Therefore, the maps $H\mapsto\DHc_dH$ and $H\mapsto\sharp\DHc_dH$ are functorial when paired with the morphism maps $f\mapsto\DHc_df$ and $f\mapsto\sharp\DHc_df$ defined analogously to those for the comonads $\LH_d$ and $\sharp\LH_d$.
\end{proof}

Many of the basic properties of the comonads $\LH^k$ and $\sharp\LH^k$ are also found in $\DHc_d$ and $\sharp\DHc_d$, usually for obvious reasons. For instance, $(\bpair{p}{u},\sqsubseteq)$, where $\langle q,v\rangle\sqsubseteq\langle q',v'\rangle$ iff $q\sqsubseteq q'$, is a tree-order. %Facts such as this will be made use of several times in the remainder of this section.
However, recall that the comonad $\sharp\LH^k$ is a retract of $\LH^k$. It is not the case that $\sharp\mathbb{DH}_d$ is a retract of $\mathbb{DH}_d$, to which there are counter-examples. Nevertheless, $\sharp\mathbb{DH}_{d+1}$ is, in a sense, \textit{almost} a retract of $\mathbb{DH}_d$, due to the existence of the following pair of natural transformations.

\begin{toappendix}

\begin{proposition}
    $\sharp\DHc_d$ is not a retract of $\DHc_d$.
\end{proposition}
\begin{proof}
    This follows from the fact, shown in \cite{scheidt2023}, that there exist hypergraphs that admit elimination forests of height $d$ but do not admit strict elimination forests of height $d$. For instance, the hypergraph $H=(V,E)$ with $V=\{1,2,3\}$ and $E=\{\{1,2\},\{1,2,3\}\}$ has an obvious elimination forest of height $1$, in which the single node is labelled by $\{1,2,3\}$, however any strict elimination forest necessarily has height $2$ as it must cover both hyperedges. If $\sharp\mathbb{DH}_d$ were a retract of $\mathbb{DH}_d$, this would imply that a hypergraph having an elimination forest of height at most $d$ is equivalent to it having a strict elimination forest of height $d$, which is contradicted by this example.
\end{proof}
\end{toappendix}

\begin{proposition}
    There are natural transformations $i:\sharp\mathbb{DH}_{d}\to\mathbb{DH}_{d}$ and $r:\mathbb{DH}_d\to\sharp\mathbb{DH}_{d+1}$ such that $r\circ i$ is the `inclusion' natural transformation $\sharp\mathbb{DH}_d\to\sharp\mathbb{DH}_{d+1}$, given by the maps $\bpair{p}{u}\mapsto\bpair{p}{u}$.
\end{proposition}
\begin{proof}
    Let $H=(V,E)$ be a hypergraph. For each $\llparenthesis p,v\rrparenthesis\in\sharp\mathbb{DH}_dH$, define $i_H(\llparenthesis p,v\rrparenthesis)\triangleq\llparenthesis p,v\rrparenthesis\in\mathbb{DH}_dH$; this is clearly a homomorphism, since $\sharp\mathbb{DH}_dE\subseteq\mathbb{DH}_dE$, and it is easy to verify that this is a natural transformation.

    Next, for each $\llparenthesis p,v\rrparenthesis\in\mathbb{DH}_dH$, define $r_H(\llparenthesis p,v\rrparenthesis)\triangleq\llparenthesis p,v\rrparenthesis\in\sharp\mathbb{DH}_{d+1}$. We check that this is a homomorphism. Let $\{\llparenthesis p,v_1\rrparenthesis,\dots,\llparenthesis p_n,v\rrparenthesis\}\in\mathbb{DH}_dE$, which means $e=\{v_1,\dots,v_n\}\subseteq\bigcup S_m$ where $p=[S_1,\dots,S_m]$. Since $m\le d$, we have $\langle [S_1,\dots,S_m,S_m\cup\{e\}],v_i\rangle\in\llparenthesis p,v_i\rrparenthesis\in V(\sharp\mathbb{DH}_{d+1}H)$ for each $i=1,\dots,n$. It follows that $\{\llparenthesis p,v_1\rrparenthesis,\dots,\llparenthesis p,v_n\rrparenthesis\}\in\sharp\mathbb{DH}_{d+1}E$. Verifying that this makes $r$ a natural transformation is simply a matter of diagram chasing.
\end{proof}

\begin{remark}
    These natural transformations, together with the coalgebra characterisations for $\DHc_d$ and $\sharp\DHc_d$ outlined in the following section, give an alternative proof of the fact, originally shown in \cite{scheidt2023}, that $\text{hd}(H)\le\text{shd}(H)\le\text{hd}(H)+1$.
\end{remark}

\subsection{Coalgebra characterisation theorems}\label{sec:DH-coalgebra-characterisation}
\begin{toappendix}
\subsection{Proofs for section \ref{sec:DH-coalgebra-characterisation} and additional lemmas}\label{sec:DH-coalgebra-lemmas}

In the following few lemmas, we let $\mathbb C$ range over the set of comonads $\{\LH^k,\sharp\LH^k,\DHc_d,\sharp\DHc_d\}$, noting that the coalgebra laws are essentially the same with respect to each of these comonads.

\begin{lemma}\label{lem:coalgebras}
    Let $\alpha:H\to\mathbb CH$ be a homomorphism. Then, $\alpha$ is a coalgebra if, and only if, for every $v\in V(H)$, $\alpha(v)=\llparenthesis p,v\rrparenthesis$ where $p=[S_1,\dots,S_n]$ satisfies, for each $i$ and each $u\in\bigcup S_i$, \[
        \alpha(u)=\llparenthesis[S_1,\dots,S_i],u\rrparenthesis
    \]
\end{lemma}
\begin{proof}
    The comultiplication law for the each of the mentioned comonads is equivalent to, for each $v\in V(H)$ with $\alpha(v)=\llparenthesis p,v\rrparenthesis$ and $p=[S_1,\dots,S_n]$, the equality \[
        \{\{\alpha(u)\mid u\in e\}\mid e\in S_i\}=\{\{\llparenthesis[S_1,\dots,S_i],u\rrparenthesis\mid u\in e\}\mid e\in S_i\}
    \] holding for each $i=1,\dots,n$. This follows because we require $\delta_H(\alpha(v))=\mathbb C\alpha(\alpha(v))$ for every $v$, and \[
        \begin{aligned}
            \delta_H(\alpha(v))&=\delta_H(\llparenthesis p,v\rrparenthesis)=\llparenthesis[\hat S_1,\dots,\hat S_n],\llparenthesis p,v\rrparenthesis\rrparenthesis
        \end{aligned}
    \] where $\hat S_i=\{\{\llparenthesis [S_1,\dots, S_i],u\rrparenthesis\mid u\in e\}\mid e\in S_i\}$, and \[
        \begin{aligned}
            \mathbb C\alpha(\alpha(v))&=\mathbb C\alpha(\llparenthesis p,v\rrparenthesis)=\llparenthesis[\alpha(S_1),\dots,\alpha(S_n)],\llparenthesis p,v\rrparenthesis\rrparenthesis
        \end{aligned}
    \] where $\alpha(S_i)=\{\{\alpha(u)\mid u\in e\}\mid e\in S_i\}$.

    For one direction, we need to show that this implies $\alpha(u)=\llparenthesis [S_1,\dots,S_i],u\rrparenthesis$ for every $u\in \bigcup S_i$. Indeed, we know that $\alpha(u)$ is of the form $\llparenthesis q,u\rrparenthesis$ and for the above to be satisfied we require $q=[S_1,\dots,S_i]$. The other direction is immediate.
\end{proof}

\begin{lemma}\label{lem:coalgebras-root}
    Let $\alpha:H\to\mathbb CH$ be a coalgebra. There is some $v\in V(H)$ such that $\alpha(v)=\llparenthesis p,v\rrparenthesis$ where $p$ is a list of length $1$.
\end{lemma}
\begin{proof}
    Suppose not, say $n+1$, for $n\ge 1$, is the minimal length of such a list. Let $\alpha(v)=\llparenthesis[S_1,\dots,S_n,S_{n+1}],v\rrparenthesis$. By Lemma \ref{lem:coalgebras}, there is some $u\in\bigcup S_n$ such that $\alpha(u)=\llparenthesis[S_1,\dots,S_n],u\rrparenthesis$, a contradiction.
\end{proof}

\begin{lemma}
    Let $\alpha:H\to\mathbb CH$ be a coalgebra with $H$ connected. Let $\alpha^\dagger(u)=p$ where $\langle p,u\rangle\in\alpha(u)$ is the least element in the tree order $(\alpha(u),\sqsubseteq)$. Then, $(\im(\alpha^\dagger),\sqsubseteq)$ is a tree order.
\end{lemma}
\begin{proof}
    By the previous lemma, let $u\in V(H)$ be such that $\alpha^\dagger(u)$ is a list of length $1$. We claim that $\alpha^\dagger(u)\sqsubseteq\alpha^\dagger(v)$ for all $v\in V(H)$. Since $H$ is connected, there is some sequence $e_1,\dots,e_{n+1}$ of edges such that $u\in e_1$ and $v\in e_{n+1}$. If $n=0$, then $v\in e_1$, so for $\alpha$ to be a homomorphism, it must be the case that $\alpha(u)=\llparenthesis p,u\rrparenthesis$ and $\alpha(v)=\llparenthesis p,v\rrparenthesis$ for some $p$; since $\alpha^\dagger(u)\sqsubseteq p$ and $(\llparenthesis p,v\rrparenthesis,\sqsubseteq)$ is a tree order, it follows that $\alpha^\dagger(u)\sqsubseteq\alpha^\dagger(v)$. Next, let $n\ge 1$ and assume the claim holds for sequences of length $n'\le n$. By the inductive hypothesis, we have that for any $u'\in e_n\cap e_{n+1}$, $\alpha^\dagger(u)\sqsubseteq\alpha^\dagger(u')$. Since $\{v,u'\}\subseteq e_{n+1}$ and $\alpha$ is a homomorphism, there is some $p$ such that $\langle p,u\rangle\in\alpha(u')$ and $\langle p,u'\rangle\in\alpha(v)$. In particular, $\alpha^\dagger(u)\sqsubseteq p$, thus $\alpha^\dagger(u)\sqsubseteq\alpha^\dagger(v)$.

    Now, if there are some $\alpha^\dagger(u)$ and $\alpha^\dagger(v)$ unrelated in the prefix order, then by the proof of the previous lemma there must be two distinct vertices $u'$ and $v'$ such that $\alpha^\dagger(u')$ and $\alpha^\dagger(v')$ are distinct length $1$ lists, which is contradicted by the above.
\end{proof}

\begin{lemma}\label{lem:strict-dh-coalgebras}
    Let $\alpha:H\to\sharp\mathbb{DH}_dH$ be a coalgebra. For every $v\in V(H)$ and every $e\in E(H)$ with $v\in e$, there is some $\langle[S_1,\dots,S_n],v\rangle\in\alpha(v)$ such that $e\in S_n$.
\end{lemma}
\begin{proof}
    Let $v\in V(H)$ and $e\in E(H)$ with $v\in e$. By the counit law, $\alpha(v)$ has the form $\llparenthesis p,v\rrparenthesis$. Let $e=\{v_1,\dots,v_m\}$ (so $v=v_i$ for some $i$). Because $\alpha$ is a homomorphism, $\{\alpha(v_1),\dots,\alpha(v_m)\}\in\sharp\mathbb{DH}_dE(H)$, thus there is some $p=[S_1,\dots,S_n]$ with $\alpha(v_i)=\llparenthesis p,v_i\rrparenthesis$ for each $i$ and $e\in S_n$.
\end{proof}
\end{toappendix}

The notion of hypertree-depth was initially explored in \cite{adler2012}, where the definition is given in terms of \textit{elimination forests}, a term used in \cite{scheidt2024} to emphasise a conceptual link with the notion of elimination forests for graphs, used to define tree-depth. Also in \cite{scheidt2024}, a notion of \textit{strict} hypertree-depth %, defined in terms of \textit{strict} elimination forests, 
is given.

\begin{definition}
    Let $H=(V,E)$ be a hypergraph. An \textit{elimination forest} for $H$ is a $3$-tuple $(F,\le,\Gamma)$ where $(F,\le)$ is a rooted forest (i.e., a disjoint union of rooted trees) and $\Gamma:F\to E$ is an injective map satisfying the following conditions: \begin{enumerate}[label=(EF\arabic*)]
    \item For every vertex $v\in V$, there exists a node $x \in F$ such that $v \in \Gamma(x)$; \label{ef1}
    \item For every hyperedge $e \in E$, there exist nodes $x,y\in F$ with $x\le y$ such that $e\subseteq\bigcup\Gamma(P(x,y))$, where $P(x,y)$ denotes the unique path from $x$ to $y$ in $F$ - in other words, every edge is fully contained in some branch of $F$; \label{ef2}
    \item For every $x,y\in F$, if $\Gamma(x)\cap\Gamma(y)\ne\emptyset$, then for each $v\in \Gamma(x)\cap\Gamma(y)$, there is some $z\in F$ with $z\le x$ and $z\le y$ such that $v\in\Gamma(z)$. \label{ef3}
    \end{enumerate}
    An elimination forest $(F,\le,\Gamma)$ is \textit{strict} if $\Gamma$ is a bijection.

    $H$ has \textit{(strict) hypertree-depth} at most $k$ if, and only if, $H$ has a (strict) elimination forest of height $k$. The (strict) hypertree-depth of a $\sigma$-structure $\As$ is the (strict) hypertree-depth of the hypergraph $H(\As)$.
\end{definition}

% Note that we can define a strict elimination forest of $H=(V,E)$ more simply as a rooted forest $(F,\le)$ paired with a bijection $\Gamma:F\to V$ satisfying condition \ref{ef3}, since $\Gamma$ being a bijection implies \ref{ef1} and \ref{ef2} are satisfied. 
Let $\text{HD}_d$ and $\sigma\text{HD}_d$ denote the sets of all hypergraphs, respectively $\sigma$-structures, of hypertree-depth $\le d$, and let $\text{SHD}_d$ and $\sigma\text{SHD}_d$ denote the sets of all hypergraphs, respectively $\sigma$-structures, of strict hypertree-depth $\le d$.

\begin{theoremrrep}    
\label{thm:DH-coalgebra-characterisation}
    Let $H$ be a hypergraph. 
    There is a coalgebra $\alpha:H\to\DHc H$, respectively $\alpha:H\to\sharp\DHc H$, iff $H$ admits an elimination forest, respectively a strict elimination forest, $(F,\le,\Gamma)$ of height $\le d$. 
    % \begin{enumerate}
    %     \item\label{thm-pt:DH-coalgebras} There is a coalgebra $\alpha:H\to\DHc_dH$ iff $H$ admits an elimination forest $(F,\le,\Gamma)$ of height $\le d$.
    %     \item\label{thm-pt:sharp-DH-coalgebras} There is a coalgebra $\alpha:H\to\sharp\DHc_dH$ iff $H$ admits a strict elimination forest $(F,\le,\Gamma)$ of height $\le d$.
    % \end{enumerate}
\end{theoremrrep}
\begin{proof}
The $\Leftarrow$ direction for each of these theorems is given in Proposition \ref{prop:ef-to-coalgebra}, and the other directions are given in Proposition \ref{prop:coalgebras-to-ef}. 
In the following, we take $H$ to be connected and remark that the corresponding results for arbitrary graphs follow from the fact that existence of $\mathbb{DH}_d$-coalgebras and existence of height $d$ elimination forests are both preserved under disjoint unions.
\end{proof}
\begin{proofsketch}
    For the $\Rightarrow$ directions we can construct $(F,\le,\Gamma)$ given $\alpha$ and, in the case of $\sharp\DHc_d$, observe that $(F,\le,\Gamma)$ is strict. This uses the inherent tree-order of $\im(\alpha^\dagger)$, where $\alpha$ is a coalgebra and $\alpha^\dagger$ takes $v$ to the last element of the list $s$, where $\langle s,v\rangle$ is least in $\alpha(v)$.    
    For the $\Leftarrow$ directions, we identify the vertices of $F$ with their image in $E$ under $\Gamma$. For each $v\in V$, we choose an edge $e$ containing $v$ that appears in $F$ - such an edge must exist by \ref{ef1} - and define $\alpha(v)$ to be $\bpair{[\{r\},\{r,e_2\},\dots,\{r,e_2,\dots,e\}]}{v}$, where $re_2\dots e$ is the unique path from the root of $F$ to $e$. That this map is well-defined and satisfies the counit law is obvious, and the comultiplication law holds because the image of $\alpha$ is, in a certain sense, prefix closed. Moreover, if $F$ was assumed to be a strict elimination forest, every edge of $H$ appearing somewhere in $F$ implies the map constructed is in fact a $\sharp\DHc_d$-coalgebra.
\end{proofsketch}

\begin{toappendix}

\begin{proposition}\label{prop:ef-to-coalgebra}
    Let $H=(V,E)$ be a hypergraph. If there exists an elimination forest $(F,\le,\Gamma)$ of height $d$, then there is a $\DHc_d$-coalgebra for $H$. Moreover, if $(F,\le,\Gamma)$ is strict, then there is a $\sharp\DHc_d$-coalgebra for $H$.
\end{proposition}
\begin{proof}
    Let $(F,\le,\Gamma)$ be an elimination forest for $H$. Define the map $\alpha:H\to\DHc_dH$ as follows. Note that, since $\Gamma$ is an injection, we can take $V(F)=E(H)$ by identifying the vertices of $F$ with their image under $\Gamma$.
    For each $v\in V$, define \[
        \alpha(v)\triangleq\llparenthesis [\{e_1\},\{e_1,e_2\},\dots,\{e_1,e_2,\dots,e_n\}],v\rrparenthesis,
    \] where $e_1=r$ is the root of $F$, $e_n$ is an edge of $H$ with $v\in e_n$, and $e_1e_2\dots e_n$ is the unique path in $F$ from the root to $e_n$. The fact that we can always choose such a hyperedge $e_n$ of which $v$ is a member follows from \ref{ef1} in the definition of elimination forests.

    To see that $\alpha$ is well-defined, it suffices to show that whenever $e_n$ and $e_m'$ are edges of $H$ containing $v$, and $e_1\dots e_n$ and $e_1'\dots e_m'$ are the unique paths from the root $r=e_1=e_1'$ to $e_n$ and to $e_m'$, then \[
        \langle[\{e_1\},\dots,\{e_1,\dots,e_n\}],v\rangle\sim\langle[\{e_1'\},\dots,\{e_1',\dots,e_m'\}],v\rangle.
    \] Indeed, by \ref{ef3}, there is a common prefix $e_1\dots e_i$ of $e_1\dots e_n$ and $e_1'\dots e_m'$ with $v\in e_j$ for some $j\in\{1,\dots,i\}$.

    We next verify that $\alpha$ is a homomorphism $H\to\DHc_dH$. The fact that $\alpha(v)\in\DHc_dV$, for each $v\in V$, follows from the height of the tree $F$ being at most $d$, as the unique path from the root to any hyperedge containing $v$ must be of length $d$. For each hyperedge $e=\{v_1,\dots,v_n\}\in E(H)$, the condition \ref{ef2} means that there is some branch $e_1e_2\dots e_n$ of $\Gamma$ where $e\subseteq\bigcup_ie_i$. In particular, if $p=[\{e_1\},\dots,\{e_1,\dots,e_n\}]$, by construction we have $\alpha(v_i)=\bpair{p}{v_i}$ for each $i=1,\dots,n$, and the image \[
        \alpha(e)=\{\llparenthesis p,v_i\rrparenthesis\}\mid i=1,\dots,n\}
    \] is a hyperedge of $\DHc_dH$, by definition.

    Next, we verify that $\alpha$ is a $\LH^d$-coalgebra, which we do by using Lemma \ref{lem:coalgebras}. The counit law being satisfied is immediate. For each $v\in V$, we have $\alpha(v)=\bpair{[\{e_1\},\{e_1,e_2\},\dots,\{e_1,\dots,e_n\}]}{v}$ as defined above, that is, where $e_1\dots e_n$ is the unique path from the root of $\Gamma$ to $e_n$, which is an edge of which $v$ is a member. Then, for any $u\in\bigcup\{e_1,\dots,e_i\}$, say $u\in e_j$, we have $\alpha(u)=\bpair{[\{e_1\},\dots,\{e_1,\dots,e_j\}]}{u}$ by definition, and clearly \[
        \bpair{[\{e_1\},\dots,\{e_1,\dots,e_j\}]}{u}=\bpair{[\{e_1\},\dots,\{e_1,\dots,e_i\}]}{u}.
    \] Thus, by Lemma \ref{lem:coalgebras}, $\alpha$ is a coalgebra.

    Finally, if the elimination forest is strict, then the homomorphism constructed will, in fact, be a $\sharp\DHc_d$-coalgebra. To see this, we only need to check that $\alpha$ is a homomorphism $H\to\sharp\DHc_dH$, as the arguments for $\alpha$ being well-defined and being a coalgebra carry over. Indeed, for each $e=\{v_1,\dots,v_n\}\in E$, $e$ necessarily appears in the image of the bijection $\Gamma$, thus $\alpha(v)=\bpair{[\{r\},\dots,\{r,\dots,e\}]}{v_i}$ for each $i=1,\dots,n$, by definition, and \[
        \alpha(e)=\{\llparenthesis [\{r\},\dots,\{r,\dots,e\}],v_i\rrparenthesis\}\mid i=1,\dots,n\}
    \] is a hyperedge of $\sharp\DHc_dH$.
\end{proof}

\end{toappendix}
\begin{toappendix}
By inspecting the above proof, we can see that the constructions also give coalgebras of $\LH_d^d$. In particular, as a corollary we get (the already known fact) that the hypertree-width of a hypergraph $H$ is at most its hypertree-depth.
The converse, that $\LH_d^d$-coalgebras imply the existence of height $d$ (strict) elimination forests, does not hold. For example, the hypergraph $H=(V,E)$ with $V=\{a,b,c,d,e,f\}$ and \[
    E=\{\{a,b,c\},\{a,d,f\},\{c,e\},\{f,e\}\}
\] has an $\LH^2_2$-coalgebra, but all elimination forests of $H$ have height at least $3$. The coalgebra $\alpha:H\to\LH^2_2H$ can be given by $\alpha(x)=\llparenthesis[S_1],x\rrparenthesis$ for each $x\in V(H)\backslash\{e\}$ and $\alpha(e)=\llparenthesis[S_1,S_2],e\rrparenthesis$, where $S_1=\{\{a,b,c\},\{a,d,f\}\}$ and $S_2=\{\{a,b,c\},\{f,e\}\}$.
\end{toappendix}
% The constructions of coalgebras outlined above also work for $\LH_d^d$. The converse, that $\LH^d_d$-coalgebras give (strict) elimination forests, does not hold.
% as described in this following example. 
% \begin{example}
% For example, the hypergraph $H=(V,E)$ with $V=\{a,b,c,d,e,f\}$ and 
%     $E=\{\{a,b,c\},\{a,d,f\},\{c,e\},\{f,e\}\}$
% has an $\LH^2_2$-coalgebra, but all elimination forests of $H$ have height at least $3$. The coalgebra $\alpha:H\to\LH^2_2H$ can be given by $\alpha(x)=\llparenthesis[S_1],x\rrparenthesis$ for each $x\in V(H)\backslash\{e\}$ and $\alpha(e)=\llparenthesis[S_1,S_2],e\rrparenthesis$, where $S_1=\{\{a,b,c\},\{a,d,f\}\}$ and $S_2=\{\{a,b,c\},\{f,e\}\}$.
% \end{example}

\begin{toappendix}
The converses of Proposition \ref{prop:ef-to-coalgebra}, for each of the comonads, entail constructing an elimination forest given a coalgebra and, in the case of $\sharp\DHc_d$, modifying this construction so that the elimination forest constructed is strict. We make use of the inherent tree-order of $\im(\alpha^\dagger)$, where $\alpha$ is a coalgebra and $\alpha^\dagger$ takes $v$ to the last element of the list $s$, where $\langle s,v\rangle$ is least in $\alpha(v)$.
    
\begin{proposition}\label{prop:coalgebras-to-ef}\begin{enumerate}
    \item If there is a coalgebra $\alpha:H\to\mathbb{DH}_dH$, then $H$ has an elimination forest $(F,\le,\Gamma)$ of height $d$.
    \item If there is a coalgebra $\alpha:H\to\sharp\mathbb{DH}_dH$, then $H$ has a strict elimination forest $(F,\le,\Gamma)$ of height $d$.
\end{enumerate}
\end{proposition}
\begin{proof}
    $(1)$ We define the elimination tree $(F,\le,\Gamma)$ based on the tree-order $T=(\text{im}(\alpha^\dagger),\sqsubseteq)$. We let $V(F)=\text{im}(\alpha^\dagger)$ and $\le$ is just $\sqsubseteq$. Note that each element of $p\in V(F)$ has the form $[S_1,\dots,S_n]$ and any child of $p$ according to $\le$ has the form $[S_1,\dots,S_n,S_{n+1}]$ where $S_{n+1}\backslash S_n=\{e\}$ for some hyperedge $e$ of $H$. We define $\Gamma$ as follows. If $r\in V(F)$ is the root, then $\Gamma(r)=e_r$, where $r=[S_1]$ and $S_1=\{e_r\}$ (the root has this form by Lemma \ref{lem:coalgebras-root}). Next, for each $p=[S_1,\dots,S_n,S_{n+1}]\in V(F)$, let $\Gamma(p)=e$ where $S_{n+1}\backslash S_n=\{e\}$.

    The fact that for every $u\in V(H)$ there is some $p\in V(F)$ such that $u\in\Gamma(p)$ follows from the fact that, if $\alpha^\dagger(u)=[S_1,\dots,S_n,S_{n+1}]$, it's necessarily the case that $v\in e\in S_{n+1}\backslash S_n$. Next, let $e=\{v_1,\dots,v_n\}\in E(H)$. Since $\alpha$ is a homomorphism, we must have $\{\alpha(v_1),\dots,\alpha(v_n)\}=\{\llparenthesis p,v_1\rrparenthesis,\dots,\llparenthesis p,v_n\rrparenthesis\}$ for some $p$. In particular, this implies that $\alpha^\dagger(v_i)\sqsubseteq p$ for each $i$, which means that each of the $\alpha^\dagger(v_i)$ are along the same branch in $(\text{im}(\alpha^\dagger),\sqsubseteq)$ and thus $e\subseteq\bigcup\Gamma(P(\alpha^\dagger(v_i),\alpha^\dagger(v_j))$ for some $i,j$. Finally, if there is some $w\in \Gamma(\alpha^\dagger(u))\cap\Gamma(\alpha^\dagger(v))$, then $\alpha^\dagger(w)\sqsubseteq\alpha^\dagger(u)$ and $\alpha^\dagger(w)\sqsubseteq\alpha(u)$, and $w\in\Gamma(\alpha^\dagger(w))$. In particular, this implies the third condition in the definition of elimination forests is satisfied.

    Finally, the fact that this is a height $d$ elimination forest follows from the fact that the branches of $T$ are clearly bounded in length by $d$, since each of the lists $[S_1,\dots,S_n]$ can have length at most $d$ and $S_{i+1}$ is $S_i$ extended by at most one edge.

    $(2)$ We can see that via the same process as in the above proof we can get an elimination forest $(F,\le,\Gamma)$ of $H$ of height $d$ from a coalgebra $\alpha:H\to\sharp\mathbb{DH}_dH$. We now show, using the above lemma, that we can convert this into a strict elimination forest of height $d$. Suppose $e\in E(H)\backslash\text{im}(\Gamma)$. Consider the branch in $F$ along which all vertices of $e$ appear, and consider the vertex $v$ which is maximal amongst these vertices in the branch. Note that $\alpha^\dagger(v)=[S_1,\dots,S_i]$ where $v\in\bigcup S_i$. By Lemma \ref{lem:strict-dh-coalgebras}, $\langle[S_1,\dots,S_i],v\rangle\sim\langle p,v\rangle$ for some $p$ where $e\in\textsf{last}(p)$. Since $\langle[S_1,\dots,S_i],v\rangle$ is least in $(\alpha(v),\sqsubseteq)$, we must have $[S_1,\dots,S_i]\sqsubset p$. In particular, we can take $p=[S_1,\dots,S_i,S_i\cup\{e\}]$, and note that the length of this list must still be at most $d$. We add the node $p$ as a child of $\alpha^\dagger(V)$ in $F$, and let $\Gamma(p)=e$. Clearly, the new forest order $(F',\le,\Gamma')$ obtained after doing this for all $e\in E(H)\backslash F$ remains of height at most $d$, and $\Gamma'$ will now be a bijection, thus the forest order is strict.
\end{proof}
\end{toappendix}

\subsection{(Iso)morphism power theorems}\label{sec:DH-morphism-power-theorems}
% show that DHd is a retract of LH^(1,d)_d here...

% To study the coKleisli morphisms and isomorphisms of the comonads $\DHc_d$ and $\sharp\DHc_d$, with the aim of giving a logical characterisation of them, we capture them in terms of `bounded-depth' simulation games. 
% By proving that these games arise as special cases of the guarded simulation games studied earlier, we can simply use the logical characterisations of those to present the Morphism and Isomorphism Power Theorems of $\DHc_d$ and $\sharp\DHc_d$. 

Fixing a pair of hypergraphs $H_1$ and $H_2$, the coKleisli morphisms of $\DHc_d$ and $\sharp\DHc_d$ precisely describe Duplicator winning strategies in $\GS^{(1,d)}_d(H_1,H_2)$ and $\sharp\GS^{(1,d)}_d(H_1,H_2)$, respectively. More specifically, the strategies described assume Spoiler's choices are always of the form $\mathcal X'=\mathcal X\cup\{e\}$ for some hyperedge $e$, given previous position $(\mathcal X,\varphi,\mathcal Y)$, but we can always assume Spoiler plays in this way. By a similar analysis, we can see that the coKleisli isomorphisms precisely correspond to Duplicator winning in $\BGS^{(1,d)}_d(H_1,H_2)$ and $\sharp\BGS^{(1,d)}_d(H_1,H_2)$. 

% The coKleisl morphisms and isomorphisms of the comonads $\DHc_d$ and $\sharp\DHc_d$ correspond to Duplicator winning strategies in certain `bounded-depth' simulation games. 
% These games, denoted by $\DGS_d(H_1,H_2)$ and $\BDGS_d(H_1,H_2)$, are restrictions of the games $\GS^{(1,d)}_d(H_1,H_2)$ and $\GS^{(1,d)}_d(H_1,H_2)$ where, given that the position is $(\mathcal X,\varphi,\mathcal Y)$, Spoiler's choice must be of the form $\mathcal X'=\mathcal X\cup\{e\}$ for some hyperedge $e$, and similarly Duplicator's choice must be of the form $\mathcal Y'=\mathcal Y\cup\{e'\}$. 
% It is intuitive to see that Duplicator winning strategies in these games precisely correspond to the coKleisli morphisms of $\DHc_d$ and $\sharp\DHc_d$. %simply by inspecting the structure of these comoands. 
% By looking at the `invertible' strategies in these games, that is, those strategies corresponding to coKleisli isomorphisms, we arrive at the obvious definitions of the bijective variants of these games, denoted $\BDGS_d(H_1,H_2)$ and $\sharp\BDGS_d(H_1,H_2)$; Duplicator winning strategies in these precisely correspond to $\DHc_d$- and $\sharp\DHc_d$-coKleisli isomorphisms, respectively. 

\begin{toappendix}
\subsection{Depth-$d$ guarded pebble games}

In the following, we define the pebble variants of the games we use to study the morphisms of the comonads $\DHc_d$ and $\sharp\DHc_d$, as well as their $\Rsig$ counterparts $\DGc_d$ and $\sharp\DGc_d$.
  
\begin{definition}
    The \textit{depth-$d$ guarded pebble game} is played over hypergraphs $H_1$ and $H_2$ in the following way. The positions are 4-tuples $(\alpha,\beta,\varphi,d)$ where $\dom(\alpha)=\dom(\beta)=[k]$ for some $k\in\mathbb N$, $\im(\alpha)\subseteq\Guarded(\As)$, $\im(\beta)\subseteq\Guarded(\Bs)$, and $\varphi$ is a function $\bigcup\im(\alpha)\to\bigcup\im(\beta)$. We denote by $\DPeb(H_1,H_2)[\alpha,\beta,\varphi,d]$ the game with starting position $(\alpha,\beta,\varphi,d)$ On starting position $(\alpha,\beta,\varphi,d)$, the game proceeds as follows. \begin{itemize}
        \item Winning condition: if $\varphi$ is not a partial homomorphism from $H_1$ to $H_2$, then the game ends with Spoiler winning.
        \item Otherwise, if $d=0$, then the game ends with Duplicator winning.
        \item Otherwise, the following Spoiler-Duplicator choices are made. \begin{enumerate}
            \item Spoiler chooses some $X\in\Guarded(\As)$ and makes the following assignment update, $\alpha'\triangleq\alpha\cup\{(k+1,X)\}$.
            \item Duplicator chooses some $Y\in\Guarded(\Bs)$, makes the assignment update $\beta'\triangleq\beta\cup\{(k+1,X)\}$, and chooses a function $\varphi':\bigcup\im(\alpha')\to\bigcup\im(\beta')$ such that $\varphi'|_{\bigcup\im(\alpha)}=\varphi$.
        \end{enumerate}
        \item Continue with the game $\DPeb(\As,\Bs)[\alpha',\beta',\varphi',d-1]$.
    \end{itemize}
    The strict variant of this game, denoted by $\sharp\DPeb(H_1,H_2)[\alpha,\beta,\varphi,d]$ proceeds in the same way, except that the winning condition is replaced by the following `strict winning condition': $\varphi$ is a homomorphism from the sub-hypergraph $H_1'<H_1$ to $H_2'<H_2$, where $H_1'=(\bigcup\im(\alpha),\im(\alpha))$ and $H_2'=(\bigcup\im(\beta),\im(\beta))$.

    The \textit{bijective depth-$d$ guarded pebble game} is played over hypergraphs $H_1$ and $H_2$ in the following way. The positions are 4-tuples $(\alpha,\beta,\varphi,d)$ where $\dom(\alpha)=\dom(\beta)=[k]$ for some $k\in\mathbb N$, $\im(\alpha)\subseteq\Guarded(\As)$, $\im(\beta)\subseteq\Guarded(\Bs)$ with $|\im(\alpha)|=|\im(\beta)|$, and $\varphi$ is a bijection $\bigcup\im(\alpha)\to\bigcup\im(\beta)$. We denote by $\BDPeb(H_1,H_2)[\alpha,\beta,\varphi,d]$ the game with starting position $(\alpha,\beta,\varphi,d)$, and it proceeds as follows. \begin{itemize}
        \item Winning condition: if $\varphi$ is not a partial isomomorphism between $H_1$ and $H_2$, then the game ends with Spoiler winning.
        \item Otherwise, if $d=0$, then the game ends with Duplicator winning.
        \item Otherwise, the following Spoiler-Duplicator choices are made. \begin{enumerate}
            \item Duplicator chooses a bijection $f:\Guarded(\As)\to\Guarded(\Bs)$.
            \item Spoiler chooses some $X\in\Guarded(\As)$ and $Y\triangleq f(X)$. The assignments are updated by $\alpha'\triangleq\alpha\cup\{(i,X)\}$ and $\beta'\triangleq\beta\cup\{(i,Y)\}$.
            \item Duplicator chooses a bijection $\varphi':\bigcup\im(\alpha')\to\bigcup\im(\beta')$ such that $\varphi'|_{\im(\alpha)}=\varphi$.
        \end{enumerate}
        \item Continue with the game $\BDPeb(\As,\Bs)[\alpha',\beta',\varphi',d-1]$.
    \end{itemize}
    As before, the {strict} variant of this game, denoted by $\sharp\BDPeb(H_1,H_2)[\alpha,\beta,\varphi,d]$, proceeds in the same way, except that the winning condition is replaced by the following `strict winning condition': $\varphi$ is an isomorphism of the sub-hypergraphs $H_1'<H_1$ and $H_2'<H_2$, where $H_1'=(\bigcup\im(\alpha),\im(\alpha))$ and $H_2'=(\bigcup\im(\beta),\im(\beta))$.
\end{definition}

We write $\DPeb_d(H_1,H_2)$ and $\sharp\DPeb_d(H_1,H_2)$ to refer to the games $\DPeb(H_1,H_2)[\emptyset,\emptyset,\emptyset,d]$ and $\sharp\DPeb(H_1,H_2)[\emptyset,\emptyset,\emptyset,d]$, respectively. Similarly, we write $\BDPeb_d(H_1,H_2)$ and $\sharp\BDPeb_d(H_1,H_2)$ for the games $\BDPeb(H_1,H_2)[\emptyset,\emptyset,\emptyset,d]$ and $\sharp\BDPeb(H_1,H_2)[\emptyset,\emptyset,\emptyset,d]$, respectively.

\subsection{Summary of results from sections \ref{sec:DH-morphism-power-theorems} and \ref{sec:DG}}

For the sake of clarity, we now provide a summary of all of the theorems alluded to in section \ref{sec:comonad-depth} about the depth-comonads. 

\begin{proposition}\label{prop:DH-games-1}
    Let $H_1,H_2$ be hypergraphs. \begin{enumerate}
        \item There is a homomorphism $\DHc_d H_1\to H_2$ if, and only if, Duplicator has a winning strategy in $\DPeb_d(H_1,H_2)$.
        \item There is a homomorphism $\sharp\DHc_d H_1\to H_2$ if, and only if, Duplicator has a winning strategy in $\sharp\DPeb_d(H_1,H_2)$.
    \end{enumerate}
\end{proposition}

\begin{proposition}\label{prop:DH-games-2}
    Let $H_1,H_2$ be hypergraphs. \begin{enumerate}
        \item There is a $\DHc_d$-coKleisli isomorphism between $H_1$ and $H_2$ if, and only if, Duplicator has a winning strategy in $\BDPeb_d(H_1,H_2)$.
        \item There is a $\sharp\DHc_d$-coKleisli isomorphism between $H_1$ and $H_2$ if, and only if, Duplicator has a winning strategy in $\sharp\BDPeb_d(H_1,H_2)$.
    \end{enumerate}
\end{proposition}
\end{toappendix}

% To arrive at the morphism and isomorphism power theorems, we observe that the games just introduced can be interpreted as `normal forms' of the bounded-round guarded simulation games. For example, the existence of a Duplicator winning strategy in $\DGS_d(H_1,H_2)$ is equivalent to the existence of one in $\GS^{(1,d)}_d(H_1,H_2)$. The latter implying the former is immediate; for the other direction, it is sufficient to see that when playing the guarded simulation game with the same number $d$ of rounds as the size of sets of hyperedges that can be chosen, we can always assume in a Spoiler winning strategy that Spoiler expands their set of selected hyperedges each round, rather than ever removing any. 
% This argument generalises to show such correspondences between $\BDGS_d(H_1,H_2)$ and $\BGS_d^{(1,d)}(H_1,H_2)$, as well as between the associated strict variants. %The `bounded-depth' games provide simplified forms of these special cases of the guarded simulation games. 

% \begin{toappendix}
\begin{remark}
    Importantly, we never showed above that winning strategies in, say, $\GS^{(1,k)}_d(H_1,H_2)$ correspond to $\LH^k_d$-coKleisli morphisms, only that this holds when $d=\infty$ (in fact, it can be shown that $\LH^k_d$-coKleisli morphisms from $H_1$ to $H_2$ correspond to the Duplicator strategies in the game $\GS^{(k,k)}_d(H_1,H_2)$). Indeed, this cannot be true, as this would lead to a contradiction of the fact that classes of bounded hypertree-depth are homomorphism distinguishing closed, since the class of structures with $\LH^d_d$-coalgebras is larger than the class with $\mathbb{DH}_d$-coalgebras, as demonstrated by the counter-example given earlier.
\end{remark}
% \end{toappendix}

We can now put together the morphism and isomorphism power theorems for $\DHc_d$ and $\sharp\DHc_d$.
For instance, recalling that we write $\GC_d$ for $\GC^d_d$, by observing that $\sharp\GS^{(1,d)}_d(H_1,H_2)$ captures the logical relation $\Rrightarrow^{\exists^+_e\pos_x\GC_d}$, we see that the existence of a coKleisli morphism of type $\sharp\DHc_dH_1\to H_2$ is equivalent to $H_1\Rrightarrow^{\exists^+_e\pos_x\GC_d}H_2$ holding. 
% Similarly, our isomorphism power theorem for $\sharp\DHc_d$ involves the relation $\equiv^{\GC_d}$.
Similarly, $\cong_{\mathcal K(\sharp\DHc_d)}$ coincides with $\equiv^{\GC_d}$, which can be seen via $\BGS^{(1,d)}_d(H_1,H_2)$. Since \cite[Theorem 16]{dawar2021} is satisfied by $\sharp\DHc_d$, we can extend our isomorphism power theorem to cover homomorphism counts over $\SHD_d$, giving an alternative proof of the homomorphism counting theorem for strict hypertree-depth of \cite{scheidt2024}. %, relating this to the logic $\GC_d$. 
Our approach involves the game comonad meta-theorem from \cite{dawar2021} together with the game characterisation of $\GC_d$, which are distinct from techniques used in \cite{scheidt2024}. The game characterisation itself is novel. 

The Isomorphism Power Theorem for $\DHc_d$, on the other hand, provides an entirely new homomorphism counting result, by characterising the homomorphism indistinguishability relation for the class $\HD_d$ as the logical relation $\equiv^{\EGC_d}$.

\begin{toappendix}

% \begin{proposition}\label{prop:equivalences-of-games}
%     In each of the following pairs of games, there is a Duplicator winning strategiy in one of them if, and only if, there is one in the other. \begin{enumerate}
%         \item $\DPeb_d(H_1,H_2)$ and $\GPeb_d^d(H_1,H_2)$.
%         \item $\BDPeb_d(H_1,H_2)$ and $\BGPeb_d^d(H_1,H_2)$.
%         \item $\sharp\DPeb_d(H_1,H_2)$ and $\sharp\GPeb_d^d(H_1,H_2)$.
%         \item $\sharp\BDPeb_d(H_1,H_2)$ and $\sharp\BGPeb_d^d(H_1,H_2)$.
%     \end{enumerate}
% \end{proposition}
\begin{proposition}\label{prop:equivalences-of-games}
    In each of the following pairs of games, there is a Duplicator winning strategiy in one of them if, and only if, there is one in the other. \begin{enumerate}
        \item $\DPeb_d(H_1,H_2)$ and $\GS_d^{(1,d)}(H_1,H_2)$.
        \item $\BDPeb_d(H_1,H_2)$ and $\BGS_d^{(1,d)}(H_1,H_2)$.
        \item $\sharp\DPeb_d(H_1,H_2)$ and $\sharp\GS_d^{(1,d)}(H_1,H_2)$.
        \item $\sharp\BDPeb_d(H_1,H_2)$ and $\sharp\BGS_d^{(1,d)}(H_1,H_2)$.
    \end{enumerate}
\end{proposition}

The following are the logical characterisations obtained for the depth-$d$ guarded pebble games from Proposition \ref{prop:equivalences-of-games}.

\begin{proposition}
    \begin{enumerate}
        \item Duplicator has a winning strategy in the game $\DPeb_d(H_1,H_2)$ if, and only if, $H_1\Rrightarrow^{\exists^+\EGC_d}H_2$.
        \item Duplicator has a winning strategy in the game $\BDPeb_d(H_1,H_2)$ if, and only if, $H_1\equiv^{\EGC_d}H_2$.
        \item Duplicator has a winning strategy in $\sharp\DPeb_d(H_1,H_2)$ if, and only if, $H_1\Rrightarrow^{\exists^+\GC_d}H_2$.
        \item Duplicator has a winning strategy in $\sharp\BDPeb_d(H_1,H_2)$ if, and only if, $H_1\equiv^{\GC_d}H_2$.
    \end{enumerate}
\end{proposition}

\end{toappendix}

\subsection{Over Relational Structures}\label{sec:DG}
For this section, we fix %a relational signature $\sigma$ and 
$\sigma$-structures $\As$ and $\Bs$. 
% In essentially the same way that the comonads $\LG^k$ and $\sharp\LG^k$ relate to $\LH^k$ and $\sharp\LH^k$, 
We define the comonads $\DGc_d$ and $\sharp\DGc_d$ to be the $\Rsig$ analogues of $\DHc_d$ and $\sharp\DHc_d$. 
% Many of the properties of the latter pair of comonads carry over to the former. 
% Analogously with $\LG^k$, the $\DGc_d$-coKleisli morphisms correspond to a one-sorted logic. 
% However, all of the other logics in this section, including the logic for the $\DGc_d$-coKleisli isomomorphisms, are two-sorted, and are extensions or fragments of the two-sorted logics we studied earlier.
% Firstly, b
Like in the hypergraph case, the $\DGc_d$- and $\sharp\DGc_d$-coalgebras describe (strict) elimination forests for the Gaifman hypergraphs. That is, $\As\in\sigma\text{HD}_d$ iff there is a coalgebra $\alpha:\As\to\DGc_d\As$, and $\As\in\sigma\text{SHD}_d$ iff there is a coalgebra $\alpha:\As\to\sharp\DGc\As$.
% \begin{theorem}
%     \begin{enumerate}
%         \item $\As\in\sigma\text{HD}_d$ iff there is a coalgebra $\alpha:\As\to\DGc_d\As$.
%         \item $\As\in\sigma\text{SHD}_d$ iff there is a coalgebra $\alpha:\As\to\sharp\DGc\As$.
%     \end{enumerate}
% \end{theorem}
Furthermore, the expected \Lovasz-type meta-theorems hold for $\DGc_d$ and $\sharp\DGc_d$, i.e. we may characterise the coKleisli morphisms and isomorphisms of $\DGc_d$ and $\sharp\DHc_d$ in terms of homomorphism counts over the classes $\sigma\text{HD}_d$ and $\sigma\text{SHD}_d$, respectively.

The bounded depth guarded simulation games $\GS^{(1,d)}_d$, $\BGS^{(1,d)}_d$, and their strict variants, may also be played on relational structures, rather than hypergraphs, by using guarded sets rather than hyperedges. %The same equivalences as in the hypergraph case still hold, for instance a Duplicator winning strategy in $\DGS_d(\As,\Bs)$ is equivalent to one in $\GS^{(1,d)}_d(\As,\Bs)$. 
We can thus state the morphism and isomorphism power theorems for these comonads. %First, for the morphism power theorems, fix a pair $\As,\Bs\in\Rsig$.
\begin{theorem}
TFAE:
\begin{enumerate}[label=(\arabic*)]
   \item $\DGc_d(\As) \rightarrow \Bs$
   \item Duplicator wins $\GS^{(1,d)}_d(\As,\Bs)$
   \item $\As \Rrightarrow^{\exists^{+} \sigma\GC_d} \Bs$
   \item $\As \rightarrow_{\sigma\HD_d} \Bs$
\end{enumerate}
\end{theorem}
\begin{theorem}
TFAE:
\begin{enumerate}[label=(\arabic*)]   
 \item $\sharp\DGc_d(\As) \rightarrow \Bs$
   \item Duplicator wins $\sharp\GS_d^{(1,d)}(\As,\Bs)$
   \item $\As \Rrightarrow^{\exists^{+}\sharp\sigma\GC_d} \Bs$
   \item $\As \rightarrow_{\sigma\SHD_d} \Bs$
\end{enumerate}
\end{theorem}
Next, for the isomorphism power theorems, assume $\As$ and $\Bs$ are finite.
\begin{theorem}
TFAE:
\begin{enumerate}[label=(\arabic*)]
   \item $\As \cong_{\Kl(\DGc_d)} \Bs$ 
   \item Duplicator wins $\BGS^{(1,d)}_d(\As,\Bs)$
   \item $\As \equiv^{\sigma\GC_d} \Bs$
   \item $\As \cong_{\sigma\HD_d} \Bs$
\end{enumerate}
\end{theorem}

\begin{theorem}
TFAE:
\begin{enumerate}[label=(\arabic*)]
   \item $\As \cong_{\Kl(\sharp\DGc)} \Bs$ 
   \item Duplicator wins $\sharp\BGS^{(1,d)}_d(\As,\Bs)$
   \item $\As \equiv^{\sharp\sigma\GC_d} \Bs$
   \item $\As \cong_{\sigma\SHD_d} \Bs$
\end{enumerate}
\end{theorem}

% For $\DGc_d$, the coKleisli morphisms capture the relations $\Rrightarrow^{\exists^+\sigma\GC_d}$ and $\Rrightarrow^{\exists^+\GF_d}$, where $\GF_d$ is the fragment of $\GF$ with guard-depth bounded by $d$; the coKleisli isomorphisms capture the relation $\equiv^{\sigma\GC_d}$, as well as the homomorphism indistinguishability relation for the class $\sigma\HD_d$. Finally, for the comonad $\sharp\DHc_d$, the coKleisli morphisms capture $\Rrightarrow^{\exists^+\sharp\sigma\GC_d}$, while the isomorphisms capture $\equiv^{\sharp\sigma\GC_d}$ and the homomorphism indistinguishability relation for $\sigma\SHD_d$. 

\begin{toappendix}

The analogous results all apply to the relational structures case. For instance, we still have the following set of equivalences, which allows us to derive the morphism and isomorphism power theorems for $\DGc_d$ and $\sharp\DGc_d$ from what we have seen earlier in the paper.

% \begin{proposition}\label{prop:equivalences-of-games-structures}
%     In each of the following pairs of games, there is a Duplicator winning strategiy in one of them if, and only if, there is one in the other. \begin{enumerate}
%         \item $\DPeb_d(\As,\Bs)$ and $\GPeb_d^d(\As,\Bs)$.
%         \item $\BDPeb_d(\As,\Bs)$ and $\BGPeb_d^d(\As,\Bs)$.
%         \item $\sharp\DPeb_d(\As,\Bs)$ and $\sharp\GPeb_d^d(\As,\Bs)$.
%         \item $\sharp\BDPeb_d(\As,\Bs)$ and $\sharp\BGPeb_d^d(\As,\Bs)$.
%     \end{enumerate}
% \end{proposition}
\begin{proposition}\label{prop:equivalences-of-games-structures}
    In each of the following pairs of games, there is a Duplicator winning strategiy in one of them if, and only if, there is one in the other. \begin{enumerate}
        \item $\DPeb_d(\As,\Bs)$ and $\GS_d^{(1,d)}(\As,\Bs)$.
        \item $\BDPeb_d(\As,\Bs)$ and $\BGS_d^{(1,d)}(\As,\Bs)$.
        \item $\sharp\DPeb_d(\As,\Bs)$ and $\sharp\GS_d^{(1,d)}(\As,\Bs)$.
        \item $\sharp\BDPeb_d(\As,\Bs)$ and $\sharp\BGS_d^{(1,d)}(\As,\Bs)$.
    \end{enumerate}
\end{proposition}

The following are the logical characterisations obtained for the depth-$d$ guarded pebble games over $\sigma$-structures, from Proposition \ref{prop:equivalences-of-games-structures}.

\begin{proposition}
    \begin{enumerate}
        \item Duplicator has a winning strategy in the game $\DPeb_d(\As,\Bs)$ if, and only if, $H_1\Rrightarrow^{\exists^+\sigma\GC_d}H_2$.
        \item Duplicator has a winning strategy in the game $\BDPeb_d(\As,\Bs)$ if, and only if, $H_1\equiv^{\sigma\GC_d}H_2$.
        \item Duplicator has a winning strategy in $\sharp\DPeb_d(\As,\Bs)$ if, and only if, $\As\Rrightarrow^{\exists^+\sharp\sigma\GC_d}H_2$.
        \item Duplicator has a winning strategy in $\sharp\BDPeb_d(\As,\Bs)$ if, and only if, $H_1\equiv^{\sharp\sigma\GC_d}H_2$.
    \end{enumerate}
\end{proposition}

\end{toappendix}

\section{Conclusion}

% In this paper, we defined comonads $\LHk,\LGk$ whose coalgebras correspond to hypertree decompositions of width $\leq k$ yielding a coalgebraic definition of hypertree-width for relational structures and hypergraphs, and $\DHc_d,\DGc_d,\sharp\DHc_d,\sharp\DGc_d$ whose coalgebras correspond to (strict) elimination forests of height $\leq d$ yielding a coalgebraic definition of (strict) hypertree-depth. We showed that the coKleisli categories of these comonads capture equivalence in fragments and extensions of bounded-conjunct loosely-guarded logic, bounded-edge variable two-sorted logic, and their bounded depth variants. 

% Via the comonads we introduced in this paper, 
We have obtained new results relevant to the broader game comonads program and to the logical study of hypertree parameters. As for game comonads, we:
\begin{enumerate*}[label=(\arabic*)]
    \item resolved a gap in~\cite{abramsky2020} by proving an isomorphism power theorem for the atom-guarded comonad via the isomorphism $\Ga \cong \LG^{1}$, and
    \item tested the robustness of the arboreal framework by exhibiting $\LGk$ as a game comonad where $\EM(\LGk)$ is not arboreal in the sense of~\cite{Abramsky2023} or~\cite{jakl2026}.
\end{enumerate*}
As for hypertree parameters and logic, we 
\begin{enumerate*}[label=(\arabic*)]
    \item proved new homomorphism counting results for hypertree-width and strict hypertree-depth over relational structures, as well as for hypertree-depth over hypergraphs, extending~\cite{scheidt2023,scheidt2024}, and
    \item obtained new Spoiler-Duplicator games capturing the expressive power of guarded counting and bounded edge-variable logic resolving an open problem posed in~\cite{scheidt2023}.
\end{enumerate*} 

Many directions for future work arise out of these results: \begin{enumerate*}[label=(\arabic*)]
    \item Finding a linear variant of $\LGk$ that captures hyperpath-width~\cite{adler2012}, analogous to the way the pebbling comonad is modified to obtain the pebble-relation comonad to capture path-width~\cite{montacute2024}. This should lead to the discovery of non-branching fragments of $\GC^k$ and $\sigma \GC^k$.
    \item Examining the consequences of $\EM(\LG^k)$ failing to be arboreal; to motivate this further, replacing guarded sets simply by elements in the construction of $\LG^k$ gives another `non-arboreal' comonad $\mathbb{TD}^k$ whose coalgebras precisely describe width $<k$ tree decompositions - is there a relaxation of the arboreal framework in which $\mathbb{TD}^k$, along with the comonads from this paper, fit?
    % \item Separating the relations $\equiv^{\sigma\GC^k}$ and $\equiv^{\GF^k(C)}$; the latter is a candidate for capturing $\equiv_{\sigma\HW_k}$, since they coincide when $k=1$. Since we showed that $\equiv^{\sigma\GC^k}$ coincides with $\equiv_{\sigma\HW_k}$ for all $k$, by comparing $\equiv^{\sigma\GC^k}$ and $\equiv^{\GF^k(C)}$ (perhaps via the game characterisation we gave for $\equiv^{\sigma\GC^k}$) may resolve this problem.
    \item The relation $\equiv^{\GF^k(C)}$ is a candidate for capturing $\cong_{\sigma\HW_k}$, as they coincide when $k=1$ \cite{scheidt2026}; we showed that $\equiv^{\sigma\GC^k}$ captures $\cong_{\sigma\HW_k}$ for all $k$, so comparing $\equiv^{\sigma\GC^k}$ and $\equiv^{\GF^k(C)}$ (perhaps via $\BGS^k$) may resolve this question.
\end{enumerate*}

\bibliographystyle{plain}
\bibliography{main}
\end{document}